\documentclass[10pt,twocolumn]{article}
\usepackage[letterpaper,textwidth=17.8cm,textheight=23.4cm,columnsep=0.45cm,centering]{geometry}
\usepackage[T1]{fontenc}
\usepackage[utf8]{inputenc}
\usepackage{lmodern}
\usepackage[scaled]{helvet}
\usepackage{amsmath,amssymb,amsfonts}
\usepackage{graphicx,xcolor}
\usepackage{booktabs}
\usepackage{float}
\usepackage[numbers,sort&compress]{natbib}
\usepackage{jabbrv}
\usepackage{microtype}
\usepackage{authblk}

\usepackage{caption}
\usepackage{siunitx}
\usepackage{mathrsfs}
\usepackage{xr}
\newcommand{\design}{\rho}
\newcommand{\pf}{v}
\newcommand{\lscale}{\ell}
\newcommand{\sts}{s_{\text{ts}}}
\newcommand{\scs}{s_{\text{cs}}}
\newcommand{\Gc}{G_{\text{c}}}
\newcommand{\umax}{u_{\text{max}}}
\newcommand{\uc}{u_{\text{c}}}
\newcommand{\Wmin}{W_{\text{min}}}
\newcommand{\pat}[1]{\ensuremath{P^{#1}}}
\newcommand{\panel}[2]{\begin{tabular}[t]{@{}l@{}}{\sffamily\small\itshape #1}\\[-0.3ex]\includegraphics{#2}\end{tabular}}

\newcommand{\panelt}[3]{\begin{tabular}[t]{@{}l@{}}\makebox[0pt][l]{{\sffamily\small\itshape #1}\enspace{\sffamily\footnotesize #2}}\\[-0.3ex]\includegraphics{#3}\end{tabular}}

\usepackage[colorlinks=true,allcolors=blue]{hyperref}

\newcommand{\matmethods}[1]{\section*{Materials and Methods}#1}
\newcommand{\acknow}[1]{\section*{Acknowledgments}#1}
\makeatletter
\renewcommand\section{\@startsection{section}{1}{\z@}{-2.5ex \@plus -1ex \@minus -.2ex}{1.2ex \@plus .2ex}{\normalfont\large\sffamily\bfseries}}
\renewcommand\subsection{\@startsection{subsection}{2}{\z@}{1.5ex \@plus .5ex \@minus .2ex}{-1em}{\normalfont\normalsize\sffamily\bfseries}}
\makeatother
\title{Memory-aware gradient enhancement for fracture-resistant topology optimization}
\author[a,b,c]{Igor Kuszczak}
\author[c]{Gawe\l{} Ku\'s}
\author[a,b,*]{Federico Bosi}
\author[c,*]{Miguel A. Bessa}
\affil[a]{Department of Innovative Technologies, University of Applied Sciences and Arts of Southern Switzerland, 6962 Lugano, Switzerland}
\affil[b]{Department of Mechanical Engineering, University College London, London WC1E 7JE, United Kingdom}
\affil[c]{School of Engineering, Brown University, Providence, RI 02912, USA}
\affil[*]{Corresponding authors: f.bosi@ucl.ac.uk; miguel\_bessa@brown.edu}
\date{}

\begin{document}
\twocolumn[
\begin{@twocolumnfalse}
\maketitle
\begin{abstract}
Many natural materials resist the nucleation and growth of cracks and keep carrying load once cracks have formed. Designing engineered structures that do the same is a perilous game, because their fracture response is sensitive to small changes in geometry and material. Unfortunately, the adjoint gradients that guide computational design are blind to competing crack patterns, so improving a design to resist one pattern can cause another to emerge. Nor do they account for the work gained by delaying the sudden force drops that cracks cause. We introduce \textbf{M}emory-\textbf{A}ware \textbf{G}radient \textbf{E}nhancement (MAGE), which addresses both without additional simulations or surrogate objectives. MAGE remembers the gradients of recently simulated crack patterns, so that a design update does not trade one pattern for another, and adds to the gradient an estimate of the work gained by delaying each force drop. Across three benchmarks, MAGE designs improve the worst-case work of fracture by 31 to 72\% over designs optimized with adjoint gradients alone, under up to one hundred random strength fields on body-fitted meshes. All three delay force drops, by postponing the first crack, arresting a crack in a void or carrying load through a second path. In one benchmark, the MAGE design delays its first crack until the material strength is reached at five sites rather than one, and the strength fields then select among the resulting crack patterns.
\end{abstract}
\vspace{2em}
\end{@twocolumnfalse}
]

Topology optimization distributes a limited amount of material within a domain to maximize a measure of performance \cite{bendsoe1989optimal}. While it is an established tool for tailoring structural strength and stiffness, designing for fracture resistance remains an open problem \cite{yvonnet2024topology}. A structure that absorbs much energy before it collapses must keep carrying load after its first crack, which depends on where cracks nucleate, the paths they take and whether the structure reloads after each. We measure that energy by the work of fracture of the structure \cite{jia2023controlling}: the work done by the applied displacement up to a final displacement well beyond the peak force, which is the area under the curve of reaction force against applied displacement.

\begin{figure*}[t!]
\centering
\panelt{A}{Iterations 519 and 520}{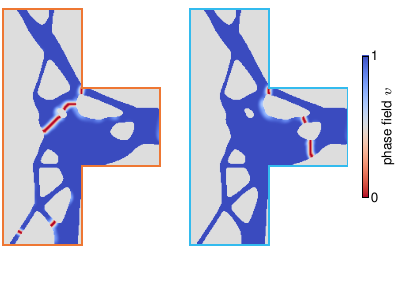}\hspace{12mm}\panelt{B}{Force--displacement}{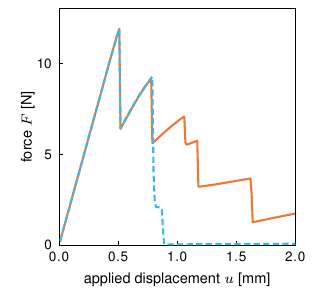}
\caption{Two nearly identical designs fail by different crack patterns, and one has 1.7 times the work of fracture of the other. Iterations 519 (orange) and 520 (cyan) of the plain-adjoint run on the corbel. (\textit{A}) The two designs on the fixed mesh, colored by the phase field at the end of loading, which is 1 in intact and 0 in broken material. Their projected densities, which run from 0 in void to 1 in solid, differ by \num{4.6e-4} on average. (\textit{B}) Reaction force as a function of the applied displacement. The designs share their first force drop. At the second, the design of iteration 520 breaks apart, whereas that of iteration 519 still bears load. The work of fracture is \SI{9.77}{N\,mm} at iteration 519 and \SI{5.61}{N\,mm} at iteration 520.}
\label{fig:intro}
\end{figure*}

The fracture response is neither smooth nor unique. Under a prescribed displacement, each unstable nucleation or growth of a crack causes a sudden drop of the reaction force at a critical displacement, and the critical displacements move with the design. One design can also fail by any of several competing crack patterns, and a small perturbation of the mesh, the material or the design decides which \cite{gerasimov2020stochastic}. Two consecutive designs from one optimization run of a corbel, a bracket that projects from a wall, show what a switch of pattern can cost. The two designs differ only slightly, along their boundaries, yet they crack differently (Fig.~\ref{fig:intro}\textit{A}), and one absorbs 1.7 times the energy of the other (Fig.~\ref{fig:intro}\textit{B}).

Gradient-free optimizers avoid the force drops altogether, since they compare the simulated work of fracture of trial designs rather than its derivatives. Ku\'s and Bessa obtained about 30\% more work of fracture in this way than with a gradient-based optimizer by searching the low-dimensional latent space of a generative model trained on compliance-optimized designs \cite{kus2025gradientfreea}. However, a gradient-free optimizer simulates a population of designs at every iteration, which becomes impractical when the search runs directly over thousands of variables, whereas a gradient obtained with the adjoint method costs one simulation and one backward pass regardless of that number.

Most studies therefore follow gradients. Many recent ones simulate fracture with a phase-field model \cite{francfort1998revisiting,bourdin2000numerical} on a fixed mesh \cite{xia2018topology,da2020topology,wu2020levelset,li2021simpphase,jia2023controlling,zhang2024adaptive,qu2026topology}, and nearly all couple a gradient-based optimizer to one simulation per design. Their objective histories often oscillate, which authors attribute to discontinuities of the objective \cite{russ2020novel}, to cracks that appear or shift \cite{desai2022topology,qu2026topology}, or to the sharpening of the design during the run \cite{jia2023controlling}. Our baseline is of this kind, and we call it the plain adjoint: each design is simulated once up to the final displacement, and the adjoint gradient of its work of fracture, computed along that simulation with automatic differentiation of its residuals, drives the design update unchanged.

The force drops and the competing crack patterns both mislead the plain adjoint. Its gradient is computed at fixed displacement increments, so it misses how a design change moves the force drops. One simulation returns one crack pattern, which need not have the lowest work of fracture, and its gradient describes that pattern only. Li and coworkers sample random defects at every iteration \cite{li2027topology}, but no study has examined how a density-based topology optimization can account for both (Supplementary Information, section~\ref{SI-sec:related}).

We introduce MAGE, \textbf{M}emory-\textbf{A}ware \textbf{G}radient \textbf{E}nhancement, which corrects the plain adjoint in two ways without additional simulations. The enhanced gradient adds one term per force drop: the height of the drop times an estimate of how its critical displacement moves with the design. The gradient memory keeps the gradients of the crack patterns that recent simulations returned, and a design update must be predicted to raise the work of fracture of all of them, so that an update does not trade one pattern for another. Singh and coworkers identified both effects in delamination along predefined crack paths \cite{singh2021material,singh2023robust}; here the paths are not known in advance.

Our results show why the memory matters. In the corbel example, MAGE delays the first force drop by rounding off the corner at which the plain-adjoint design cracks. On the body-fitted mesh, before that drop, the plain-adjoint design reaches the material strength at one site and the MAGE design at five, and the strength fields select among several crack patterns. For such a design, the gradient of one crack pattern does not suffice, and neither does one simulation: we evaluate each final design by its lowest work of fracture under random fields of the material strength.

\section*{Results}

\subsection*{A four-bar network shows both failures of the plain adjoint}
\begin{figure*}[t!]
\centering
\begin{tabular}[t]{@{}l@{}}{\sffamily\small\itshape A}\\[-0.3ex]\parbox[b][50.9mm][c]{116.2mm}{\centering\includegraphics{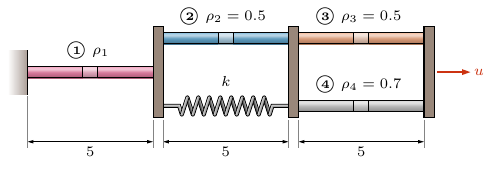}}\end{tabular}\hfill\panel{B}{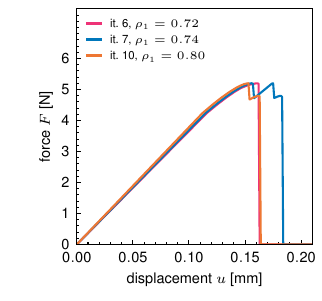}\\[1mm]
\panel{C}{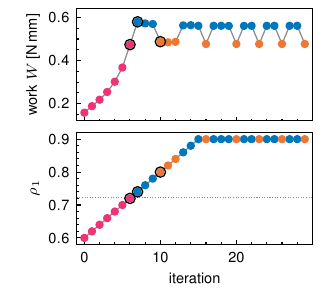}\hfill\panel{D}{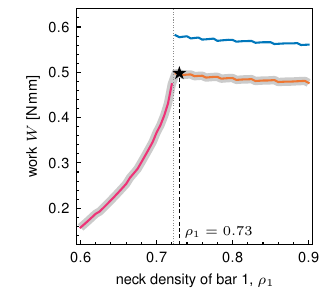}\hfill\panel{E}{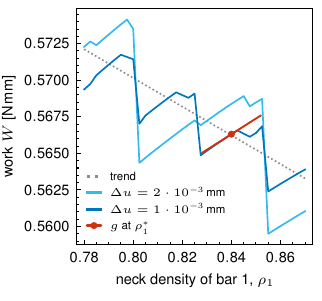}\\[1mm]
\includegraphics{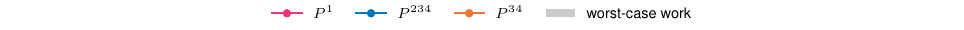}
\caption{On a four-bar network, the plain adjoint passes the design of highest worst-case work of fracture, and its gradient is positive while the work of fracture falls. (\textit{A}) Rigid couplings (brown) join, from left to right, bar 1, the pair of bar 2 and the spring $k$, and the pair of bars 3 and 4; the right coupling is displaced by $u$. Each bar is solid except for its neck, the paler band at its middle, labeled with its density; the design variable is $\rho_1$. The spring matches the elastic response of bar 4, so bars 2 and 3 bear the same force. Lengths are in mm; the vertical spacing is not to scale. (\textit{B}) Three force--displacement responses: at the last iterate with crack pattern \pat{1}, at the iterate of highest computed work of fracture, with \pat{234}, and at the first iterate with \pat{34}. (\textit{C}) The plain-adjoint run: work of fracture $W$ (\textit{Top}) and design $\rho_1$ (\textit{Bottom}) at each iteration, each iterate colored by the crack pattern of its simulation; circled, the iterates of \textit{B}; dotted, $\rho_1=0.72$, above which bar 1 no longer breaks first. (\textit{D}) Work of fracture of each pattern as a function of $\rho_1$, each traced by weakening one neck, and the worst-case work of fracture (gray band), which peaks at the star. (\textit{E}) Computed work of fracture on \pat{234} at two displacement increments, its trend (dotted), and the tangent whose slope is the adjoint gradient $g$ at $\rho_1^*=0.84$: each segment rises with $g$, and each move of the force drop of bar 4 lowers $W$.}
\label{fig:network}
\end{figure*}

Both failures can be seen in a network of four bars with one design variable, whose crack patterns are all known (Fig.~\ref{fig:network}\textit{A}; Supplementary Information, section~\ref{SI-sec:network}). Each bar can break only at a weakened section, its neck, whose density $\rho$ scales the stiffness, the strength and the critical energy release rate $\Gc$ there by $\rho^3$. We vary the neck density $\rho_1$ of bar 1 between 0.6 and 0.9 to maximize the work of fracture
\begin{equation}
  W=\int_0^{\umax}F(u)\,\mathrm{d}u ,
  \label{eq:work}
\end{equation}
where $F$ is the reaction force and $\umax$ is the final displacement.

The network fails by one of three crack patterns, each a sequence of bars that break (Fig.~\ref{fig:network}\textit{B}). Up to $\rho_1=0.72$, bar 1 breaks first and severs the network (pattern \pat{1}). Above $\rho_1=0.72$, bars 2 and 3 reach their strength before bar 1 does. We gave these two bars the same force and equal necks, so a random perturbation of the strength of relative size $10^{-9}$ decides which breaks. If bar 2 breaks, bars 3 and 4 share the load up to a second peak (\pat{234}). If bar 3 breaks, bar 4 is left alone (\pat{34}), and the network has a lower work of fracture.

We call the lowest work of fracture that a design can show, over all its crack patterns, its worst-case work of fracture (gray band in Fig.~\ref{fig:network}\textit{D}). While bar 1 breaks first, the worst-case work of fracture rises steeply with $\rho_1$, because a stronger neck delays that break. Just above $\rho_1=0.72$, where \pat{1} ends, it peaks, at $\rho_1=0.73$, and then falls slowly. The peak lies next to the design at which the necks of bars 1, 2 and 3 reach their strength together (bars 2 and 3 do so by construction). There the crack pattern switches, and no single pattern has a zero gradient, as at a multiple eigenvalue in buckling optimization \cite{seyranian1994multiple,rodrigues1995necessary}.

The plain adjoint passes this peak and does not return (Fig.~\ref{fig:network}\textit{C}). From $\rho_1=0.6$, the run climbs \pat{1}, passes the peak at iteration 7 and continues to the upper bound, while the work of fracture of \pat{234} and of \pat{34} falls. At the bound, consecutive iterations return \pat{234} or \pat{34} as the perturbation decides, and the reported work of fracture differs by 16 to 18\% between the two. The gradient is positive on patterns whose work of fracture falls as $\rho_1$ grows, for a reason given in the next section, and it describes only the pattern of the current simulation.

\subsection*{The adjoint gradient omits the motion of the force drops}
The first failure shows in the computed work of fracture of a single crack pattern (Fig.~\ref{fig:network}\textit{E}). The simulation evaluates the force at increments $\Delta u$ of the displacement, so a force drop of height $\Delta F$ appears at the first increment after its critical displacement $\uc$, and the work of fracture is computed as the trapezoidal sum of the force over the increments. As $\rho_1$ grows, $\uc$ moves. Each time it passes an increment, the drop moves by one increment and the computed work of fracture shifts by about $\Delta F\,\Delta u$. Along \pat{234} the computed work of fracture is therefore a sawtooth. Within a tooth it rises with the adjoint gradient $g$, whose median over 65 designs between $\rho_1=0.74$ and $0.90$ is $+0.115$~N\,mm. From tooth to tooth it falls: the least-squares line through the same 65 designs, which we call the trend, has the slope $-0.098$~N\,mm. The optimizer follows $g$ up each tooth, and the small falls between the teeth, which $g$ does not contain, take away more than it gains.

Refining the increment does not correct the gradient. Down to a tenth of the increment used above, the median of $g$ stays positive (Supplementary Information, Fig.~\ref{SI-fig:bar_drop}). The adjoint gradient converges, but to an incomplete derivative. Splitting Eq.~\ref{eq:work} at the critical displacements $u_{\text{c},m}$ of the force drops and differentiating gives, for continuous loading,
\begin{equation}
  \frac{\mathrm{d}W}{\mathrm{d}\design}
  =\int_0^{\umax}\frac{\partial F}{\partial\design}\,\mathrm{d}u
  +\sum_m\Delta F_m\,\frac{\mathrm{d}u_{\text{c},m}}{\mathrm{d}\design} .
  \label{eq:leibniz}
\end{equation}
The adjoint gradient converges to the first term, the derivative of the force with every drop held in place. The second term is the work gained or lost because the drops move; the sawtooth contains it only as the falls between the teeth (Supplementary Information, section~\ref{SI-app:term:sawtooth}). This term is the event-time sensitivity of systems with discontinuities \cite{galan1999parametric}, and gradients taken through a time-stepped simulation are known to be biased without it \cite{suh2022differentiable}.

Estimating this term does not require locating each drop exactly. A force drop starts at a limit point, where the structure can follow the applied displacement no further and snaps to a lower force. The simulation steps over the point, so we extrapolate its displacement from the last two converged increments before the drop and differentiate that estimate, as buckling optimization differentiates a critical load \cite{wu1988design} or an estimate of one \cite{lindgaard2010nonlineara}. The backward pass that yields the adjoint gradient also yields this derivative (Supplementary Information, section~\ref{SI-sec:remedies:term}). The enhanced gradient thus estimates the slope of the envelope of the sawtooth, which the trend approximates.

On the network, the enhanced gradient has the sign of the trend at 61 of the 65 designs on \pat{234}, where the adjoint gradient has it at 2, and its median, $-0.045$~N\,mm, is about half the slope of the trend. The estimate holds for a drop that starts at a limit point with a single unstable mode. Where two modes become unstable nearly together, as when one of two identical members fails, the estimate for that drop is weighted down, to zero when the modes coincide, and the other drops keep theirs (Supplementary Information, section~\ref{SI-app:term:weight}).

\subsection*{A gradient memory keeps an update from trading one crack pattern for another}
The second failure is that each simulation supplies the gradient of one crack pattern, whereas the design can fail by several. Because material is limited, an update made for the current pattern alone takes material from the regions that other patterns load, and their work of fracture falls. The gradient memory keeps one record per crack pattern $p$, the gradient $g_p$ from the latest iteration at which a simulation returned $p$. With $\mathcal{P}$ the set of patterns on record, the current one included, the design update $\Delta\design$ maximizes the smallest gain predicted for them,
\begin{equation}
  \max_{\Delta\design}\;\min_{p\in\mathcal{P}}\;g_p\cdot\Delta\design ,
  \label{eq:memory}
\end{equation}
within a bound on the step of each variable and the limit on material. If that smallest gain is positive, the update is predicted to raise every recorded pattern; otherwise the update is zero and the design stays where it is (Supplementary Information, section~\ref{SI-sec:remedies:memory}).

Eq.~\ref{eq:memory} has the form of the bound formulation of structural optimization, which, where several eigenvalues coincide, raises a common lower bound on all of them \cite{bendsoe1983variationala,olhoff1989multicriterion}; here the bound is on the gains predicted for the recorded patterns. A recorded pattern has a gradient from an earlier design, and its work of fracture at the current design is unknown, so Eq.~\ref{eq:memory} treats all recorded patterns as if they had the same work of fracture. The memory therefore allows only updates predicted to raise every recorded pattern, rather than maximizing the worst-case work of fracture. It identifies a pattern by where the structure cracks and discards a record once the design has moved away from the one at which the record was taken (Supplementary Information, section~\ref{SI-app:memory}).

\subsection*{On the network, only both remedies stop the design next to the peak}
\begin{figure*}[t!]
\centering
\panelt{A}{Plain adjoint}{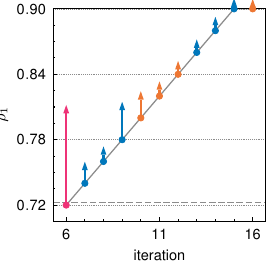}\panelt{B}{Enhanced gradient alone}{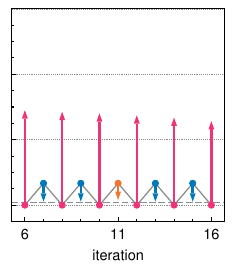}\panelt{C}{Gradient memory alone}{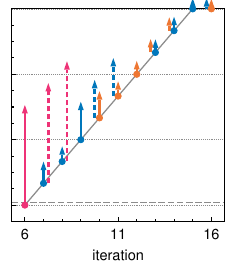}\panelt{D}{Both remedies (MAGE)}{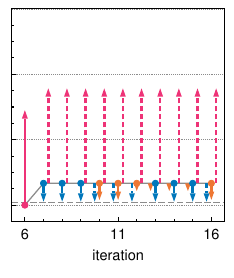}\\[1mm]
\includegraphics{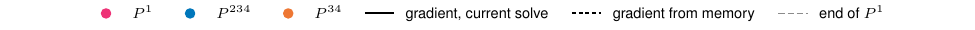}
\caption{On the network, only the run with both remedies stops next to the design of highest worst-case work of fracture, $\rho_1=0.73$. Each panel shows one run at iterations 6 to 16. A dot is the design $\rho_1$ of an iteration, colored by the crack pattern that its simulation returned. An arrow at a dot is a gradient that the optimizer received at that iteration, colored by the crack pattern of the simulation that supplied it: it points up if it predicts that the work of fracture grows with $\rho_1$ and down if it predicts that the work of fracture falls, and its length is the size of the gradient on one scale for all panels. Solid arrows come from the simulation of that iteration and dashed arrows from the gradient memory. A run with the memory moves the design only in a direction that every arrow at the dot predicts to raise the work of fracture, so the design stops where arrows point both ways. The dashed line (``end of \pat{1}'' in the legend) is $\rho_1=0.72$, above which bar 1 no longer breaks first; the dotted lines mark the values labeled in \textit{A}, and the top of each panel is the upper bound $\rho_1=0.9$. (\textit{A}) Every arrow points up, and the design climbs to the bound. (\textit{B}) The arrows of \pat{234} and \pat{34} point down, but each update follows the current arrow alone, and the design oscillates across 0.72. (\textit{C}) All arrows point up; the memory discards the record of \pat{1} once $\rho_1$ has moved by more than 0.05 from where it was taken. (\textit{D}) The recorded arrow of \pat{1} points up and those of \pat{234} and \pat{34} point down, and the design stays at 0.74. The runs shown use the first of two sequences of random perturbations; the second gives the same designs in all four runs (Supplementary Information, section~\ref{SI-app:solver:network}).}
\label{fig:runs}
\end{figure*}

We repeated the network run with each remedy alone and with both (Fig.~\ref{fig:runs}). With the memory alone, the gradients of \pat{234} and \pat{34} are still positive, and the design climbs to the bound as with the plain adjoint. With the enhanced gradient alone, these gradients are negative, but each design update follows the pattern of the current simulation, and the design oscillates across $\rho_1=0.72$. With both remedies, the recorded gradient of \pat{1} is positive and those of \pat{234} and \pat{34} are negative: no update is predicted to raise all three, and the design stays at $\rho_1=0.74$, next to the peak at $0.73$.

\subsection*{In two dimensions, MAGE delays force drops}
We optimized three benchmarks that fail in different ways (Supplementary Information, Fig.~\ref{SI-fig:benchmarks}): the corbel of Fig.~\ref{fig:intro}, whose crack pattern can switch; a perforated beam in three-point bending, which a single crack severs; and a half-size specimen with the geometry of the Sandia Fracture Challenge \cite{boyce2014sandia}, whose notch fixes where the first crack starts. For each benchmark, the plain adjoint runs for 600 iterations and gives the plain-adjoint design. The MAGE run continues with both remedies from iteration 300 of the plain-adjoint run, so the two runs share their first 300 iterations, and gives the MAGE design. Every design reported is a final iterate.

At uniform strength on the body-fitted mesh, each MAGE design delays a force drop. The MAGE corbel rounds off the re-entrant corner at which the plain-adjoint design cracks first. Its first crack forms at $u=\SI{0.69}{mm}$, that of the plain-adjoint design at \SI{0.49}{mm}, and the frame around its central opening then restores the force nearly to the first peak until $u=\SI{1.58}{mm}$ (Fig.~\ref{fig:corbel}). The first force drop of the MAGE beam occurs at \SI{1.935}{mm} and that of the plain-adjoint beam at \SI{1.560}{mm}. The MAGE Sandia design places a void about \SI{1.4}{mm} long beyond the hole that the first crack reaches. The next crack ends in this void, and the specimen reloads until a new crack nucleates on the far side at $u=\SI{0.72}{mm}$, whereas the plain-adjoint design is severed at \SI{0.535}{mm} (Supplementary Information, Fig.~\ref{SI-fig:sandia_arrest}).

\subsection*{Delayed fracture comes with competing crack patterns}
\begin{figure*}[t!]
\centering
\panelt{A}{Plain adjoint, body-fitted mesh}{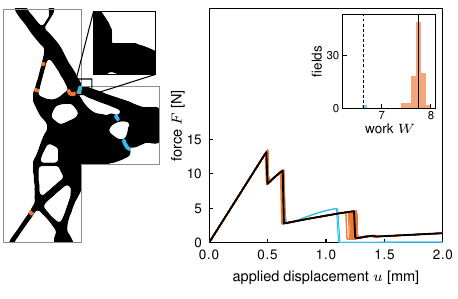}\hspace{4mm}\panelt{B}{MAGE, body-fitted mesh}{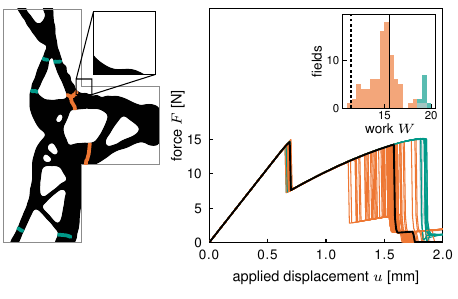}\\[0.5mm]
\includegraphics{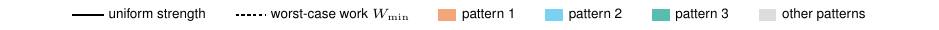}\\[2mm]
\begin{tabular}[t]{@{}l@{}}\makebox[0pt][l]{{\sffamily\small\itshape C}\enspace{\sffamily\footnotesize Uniform strength, body-fitted mesh: plain-adjoint design (blue) and MAGE design (magenta)}}\\[-0.3ex]\makebox[159mm][l]{\hspace*{-8.0mm}\includegraphics{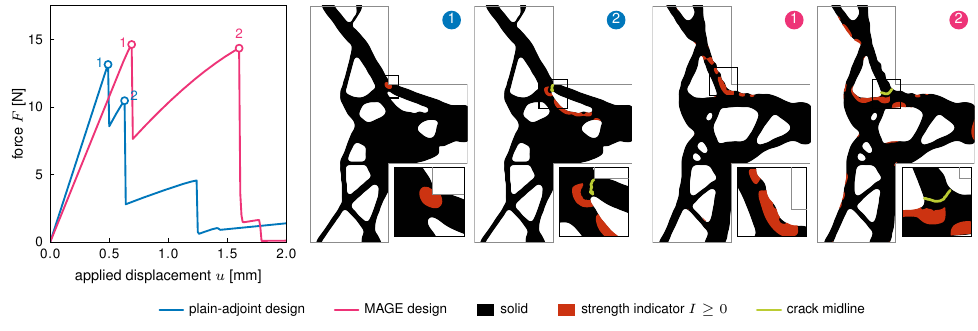}}\end{tabular}% force axes under the box of A, last panel ends with the axes of B; tick labels in the margin
\caption{The MAGE corbel cracks later than the plain-adjoint corbel and then regains its load. Before its first crack, its stress reaches the material strength at five sites; the plain-adjoint design reaches it at one. (\textit{A}) Plain-adjoint and (\textit{B}) MAGE design on the body-fitted mesh, with the crack midlines of the crack patterns that the strength fields select; the force as a function of the applied displacement for every field, with uniform strength in black; and, \textit{Inset}, the distribution of the work of fracture over the fields, with the work of fracture at uniform strength (solid) and the sampled worst-case work of fracture $\Wmin$ (dashed). One color is one crack pattern of that design; the patterns of the two designs are numbered separately. The magnified square shows the re-entrant corner, which the MAGE design rounds off. (\textit{C}) Simulations with uniform strength on the body-fitted mesh. (\textit{Left}) Force as a function of the applied displacement; numbered circles mark the last stored states before the first and the second force drop, which the two designs reach at different displacements. (\textit{Right}) At each of these states, the design (black) and the region in which the stress has reached the material strength (red), evaluated outside the crack bands; at state 2, the green line is the crack of the first drop.}
\label{fig:corbel}
\end{figure*}

At uniform strength on the body-fitted mesh, before the first force drop, the plain-adjoint corbel reaches the material strength at its re-entrant corner alone, and the MAGE corbel at five sites along its upper diagonal and its arm (Fig.~\ref{fig:corbel}\textit{C}). In the MAGE beam, the first crack can start at the fillet at mid-span or, about \SI{5}{mm} away, at the thinnest section of the bottom chord, and the peak forces of the two cases differ by less than 1\%. In the MAGE Sandia design, the last crack can start at either of two sites beyond the void.

The crack patterns of a two-dimensional design cannot be enumerated, so we sample them: we simulate each final design under 100 random strength fields \cite{zeng2025examining,hu2020phasefield}, with a coefficient of variation of 3\% and a correlation length of \SI{1.8}{mm}, that is $12\lscale$ with $\lscale$ the regularization length of the phase-field model, or three crack-band widths. The fields select among competing crack patterns; they are the same for every design, and the optimization never uses them. The sampled worst-case work of fracture $\Wmin$ is the lowest work of fracture among these simulations. Cracks nucleate at the boundary, which the fixed mesh of the optimization represents by a staircase of elements, some of intermediate density. The simulations therefore use a body-fitted mesh, which follows the boundary of the design and contains only solid material, as recommended for the evaluation of optimized designs \cite{sigmund2022benchmarking,dasilva2019stressconstrained}.

Under every strength field, the plain-adjoint corbel nucleates its first crack at the re-entrant corner, and 95 of the 97 fields then give it the same crack pattern. The MAGE corbel rounds off this corner and nucleates its first crack later under every field, and its most frequent crack pattern occurs under 87 of 99 fields. On the beam and the Sandia specimen, the most frequent pattern of the plain-adjoint design occurs under 97 of 99 and 90 of 99 fields, and that of the MAGE design under 64 of 100 and 66 of 98 (Supplementary Information, Tables~\ref{SI-tab:corbel_validation}, \ref{SI-tab:perforated_validation} and~\ref{SI-tab:sandia_validation}).

To separate the two remedies, we continued each benchmark from iteration 300 of the plain-adjoint run twice more, once with the enhanced gradient alone and once with the gradient memory alone. On the corbel, the runs with the enhanced gradient switch crack pattern often: the run with the enhanced gradient alone switched at 211 of its 300 design updates and the MAGE run at 161, against 20 for the plain-adjoint run and 28 for the run with the gradient memory alone. The run with 211 switches ended with a $\Wmin$ only 4\% above that of the plain-adjoint design. The MAGE run, which differs from it only by the memory, ended 72\% above (Table~\ref{tab:ablation}).

\subsection*{On the body-fitted mesh, the gain holds under every sampled strength field}
On the body-fitted mesh of all three benchmarks, every strength field gives the MAGE design a higher work of fracture than any field gives the plain-adjoint design (Fig.~\ref{fig:corbel}\textit{A} and \textit{B}; Supplementary Information, Figs.~\ref{SI-fig:perforated_validation} and~\ref{SI-fig:sandia_validation}). $\Wmin$ of the MAGE design exceeds that of the plain-adjoint design by 72\% on the corbel, 31\% on the perforated beam and 55\% on the Sandia specimen, and the median work of fracture by 95\%, 39\% and 55\% (Table~\ref{tab:ablation}).

Over iterations 300 to 600, the work of fracture of the MAGE run rises, whereas that of the plain-adjoint run falls or stays level. Both runs use the same projection, whose sharpness is 8 at iteration 300 and doubles at iterations 400 and 500, to 32. On the fixed mesh of the optimization, the work of fracture of the plain-adjoint run falls from 8.28 to \SI{6.67}{N\,mm} on the corbel, stays level on the beam, at 10.37 and \SI{10.25}{N\,mm}, and falls from 11.29 to \SI{8.59}{N\,mm} on the Sandia specimen. The work of fracture of the MAGE run rises to \SI{18.14}{N\,mm} on the corbel, \SI{13.66}{N\,mm} on the beam and \SI{15.02}{N\,mm} on the Sandia specimen (Supplementary Information, Figs.~\ref{SI-fig:corbel_objective} and~\ref{SI-fig:sandia_objective}). The plain-adjoint Sandia run shows the effect of the missing term of Eq.~\ref{eq:leibniz}: over iterations 337 to 391, at one sharpness and within one crack pattern, a force drop moves from \SI{0.68}{mm} to \SI{0.59}{mm} and the work of fracture falls by \SI{1.74}{N\,mm} (Supplementary Information, section~\ref{SI-sec:results:sandia}).

Neither remedy alone achieves the gain of both. On the corbel and the Sandia specimen, $\Wmin$ of a single-remedy design is at most 4\% above that of the plain-adjoint design, and for two of the four designs it is below. On the beam, whose work of fracture a single force drop decides, the enhanced gradient alone obtained a gain of 19\%.

\begin{table*}[t]
\centering
\caption{The MAGE design has the highest sampled worst-case work of fracture $\Wmin$ and the highest median work of fracture on every benchmark. $\Wmin$ and median work of fracture over the strength fields on the body-fitted mesh, in N\,mm; distributions over the fields are given in Supplementary Information, Fig.~\ref{SI-fig:ablation}.}
\label{tab:ablation}
\setlength{\tabcolsep}{3.2pt}
\begin{tabular}{@{}l*{3}{@{\hspace{1.5em}}S[table-format=2.2,detect-weight,mode=text]@{\,/\,}S[table-format=2.2,detect-weight,mode=text]}@{}}
 & \multicolumn{6}{c}{Work of fracture (worst case\,/\,median)} \\
\cmidrule(l){2-7}
Variant & \multicolumn{2}{c}{Corbel} & \multicolumn{2}{c}{Beam} & \multicolumn{2}{c}{Sandia} \\
\midrule
Plain adjoint           &  6.63 &  7.75 &  9.25 &  9.81 &  8.74 &  9.05 \\
Enhanced gradient alone &  6.88 &  8.59 & 11.01 & 11.76 &  6.89 & 12.48 \\
Gradient memory alone   &  5.06 & 10.31 &  8.99 &  9.70 &  8.93 &  9.09 \\
MAGE (both remedies)    & \bfseries 11.42 & \bfseries 15.11 & \bfseries 12.15 & \bfseries 13.61 & \bfseries 13.55 & \bfseries 13.99 \\
\bottomrule
\end{tabular}
\end{table*}

\section*{Discussion}

The plain adjoint holds every force drop in place, and it treats the crack pattern of each simulation as the only one. On the four-bar network, a minimal example with one design variable, the first error makes the work of fracture fall in small steps while the gradient predicts a gain, and the second lets the design pass the peak of the worst-case work of fracture. MAGE addresses the two errors without additional simulations. On three benchmarks, MAGE designs delay force drops and, on the body-fitted mesh, do more work of fracture under every strength field than the plain-adjoint designs do under any.

The designs that delay force drops have competing crack patterns. On the body-fitted mesh, the MAGE corbel reaches the material strength at five sites where the plain-adjoint corbel reaches it at one, and on this mesh, on every benchmark, the strength fields spread more evenly over the crack patterns of the MAGE design than over those of the plain-adjoint design. A buckling optimum with coincident modes is likewise sensitive to imperfections \cite{thompson1974dangers}, although buckling modes are eigenvectors of one linearized, reversible problem, whereas a crack pattern is a sequence of irreversible events. Such competition is what the gradient memory addresses, and why one simulation does not suffice to evaluate a design. The median work of fracture alone can mislead: two single-remedy designs, the corbel of the memory alone and the Sandia design of the enhanced gradient alone, exceeded the plain-adjoint design by 33\% and 38\% in median work of fracture yet fell below it in $\Wmin$ (Table~\ref{tab:ablation}). A design optimized for fracture resistance should therefore be evaluated under perturbations, by the lowest work of fracture that sampling finds as well as the median, and on a mesh that follows its boundary.

Four points define the scope of these results and the next steps. Each variant was run once per benchmark, and repeated runs will give the spread of the gains. The designs were evaluated on the body-fitted mesh; on the fixed mesh of the optimization the corbel and the beam keep their ranking, with gains in $\Wmin$ of 131\% and 29\%, and the Sandia ranking reverses, with \SI{7.53}{N\,mm} for the MAGE design against \SI{8.30}{N\,mm} for the plain-adjoint design (Supplementary Information, section~\ref{SI-sec:results:sandia}). Neither mesh was refined, and a convergence study of $\Wmin$ will follow. The shared design of iteration 300 was not evaluated under the strength fields; its $\Wmin$ will give the gains over the common start (Supplementary Information, section~\ref{SI-sec:limits}).

\matmethods{
\subsection*{Fracture model}
We use the phase-field model of fracture with material strength of Kumar, Francfort, Lopez-Pamies and coworkers \cite{kumar2018fracture,kumar2020revisiting}, with the explicit driving force of ref.~\citenum{kamarei2024pokerchip}. A crack nucleates under uniform stress where the stress reaches a strength surface, here of Drucker--Prager form, a large crack grows by Griffith's criterion, and at a corner or a notch strength and critical energy release rate $\Gc$ act together \cite{kumar2022revisited,lopez-pamies2025when}. We assume plane stress, with corotational kinematics \cite{dunning2020corotational}, and report forces and work of fracture per unit thickness. All examples use the material of ref.~\citenum{jia2023controlling}, with Young's modulus \SI{980}{MPa}, Poisson's ratio 0.13, tensile strength $\sts=\SI{27}{MPa}$, compressive strength $\scs=\SI{77}{MPa}$ and critical energy release rate $\Gc=\SI{0.91}{N/mm}$, at the regularization length $\lscale=\SI{0.15}{mm}$. A crack band is $4\lscale$ wide, about the width of the thinnest members. The loading is quasi-static: each increment is solved by staggered minimization \cite{farrell2017linear}, with irreversibility imposed by an active-set method \cite{heinzmann2025iterative}, and the state after a force drop is the state to which this iteration converges (Supplementary Information, section~\ref{SI-sec:model}).

\subsection*{Design, objective and optimizer}
The design has one density variable per element of the designable region of a fixed mesh with element size $\lscale/3$ (beam: mirror-symmetric about mid-span). The densities are filtered \cite{bourdin2001filters,lazarov2011filters} with a radius of $2\lscale$ (beam: $4\lscale$) and projected \cite{wang2011projection} at the threshold 0.5 with a sharpness that starts at 1 and doubles every 100 iterations up to 32. The void cannot crack, and a crack ends at a void as at a free surface \cite{han2026materiala,akerson2023optimal}. The work of fracture is computed as the external work $W$ of Eq.~\ref{eq:work}, by the trapezoidal rule at 200 displacement increments, and the adjoint gradient is its derivative along the simulated history \cite{michaleris1994tangent,alberdi2018unified}; our code, ADiTO, takes the tangents and the vector--Jacobian products of the residuals by automatic differentiation in JAX \cite{bradbury2018jax}. The method of moving asymptotes \cite{svanberg1987method,svanberg2002class} maximizes the work of fracture for 600 iterations from a uniform design, with a bound of 0.05 on the step of each variable and a volume fraction of 0.40 (beam: 0.45). This limit bounds the volume of a dilated design, projected at the threshold 0.4, and is rescaled every 20 iterations by the ratio of dilated to physical volume, to hold the physical volume at the target. The runs with remedies inherit the design and the optimizer state of iteration 300, and the memory is emptied whenever the sharpness changes. Cost and settings are given in Supplementary Information, sections~\ref{SI-sec:model}, \ref{SI-sec:results} and~\ref{SI-app:cost}.

\subsection*{Evaluation}
The tensile strength is a homogeneous random field with Gamma marginals and mean $\sts$; the compressive strength is scaled with it. The body-fitted mesh of a design follows the contour at which the projected density is 0.5, with elements of size $\lscale/6$ at the boundary. Simulations with an increment that does not converge are excluded, as is one that exceeded the time limit of its job; of the 100 fields per design, 97 to 100 enter the statistics. For the plain-adjoint and MAGE designs, interpolating over the failed increment gives each excluded simulation a work of fracture above $\Wmin$ (Supplementary Information, sections~\ref{SI-app:solver:forward} and~\ref{SI-app:fields}).

}

\acknow{This research was supported by the European Union's Horizon 2020 Research and Innovation programme through the Marie Sk\l{}odowska-Curie grant (Agreement No.~956547-LIGHTEN). M.A.B. acknowledges that this effort was undertaken in part with the support from the Department of the Navy, Office of Naval Research, award numbers N00014-23-1-2688 and N00014-26-1-2135. I.K. thanks Eric Stang and Marcello Gori for the useful discussions. ADiTO was started by G.K. and has been developed since 2024 mainly by G.K. and I.K., with contributions from a few other members of the Bessa Research Group. G.K. and I.K. used Claude (Anthropic; several versions of Claude Opus, up to Opus 5.5) in the later development of ADiTO, and I.K. also used it in editing the first draft of the manuscript. M.A.B. used Claude (Anthropic; Claude Fable 5.2 and Claude Opus 5.5) to rewrite and edit that draft, including a check of its consistency with the results of this work. The authors reviewed all content and take full responsibility for the published article.}

\bibliography{references}

\end{document}

\maketitle

This appendix holds what the main text does not carry: the model and the solver (\cref{sec:model}), the four-bar network in full (\cref{sec:network}), the sampling of the worst-case work of fracture (\cref{sec:remedies}), the derivation and implementation of the enhanced gradient (\cref{sec:remedies:term}) and of the gradient memory (\cref{sec:remedies:memory}), the network runs with both remedies (\cref{sec:remedies:together}), the setup and full results of the three benchmarks with the ablation (\cref{sec:results}; the distributions of the work of fracture for the four variants are in \cref{fig:ablation}), related work and an extended discussion with the limits of the evidence (\cref{sec:related}), and the implementation with its wall times (\cref{app:cost}). Figures and tables of the main text are cited as ``main text, Fig.~2''.

\paragraph{Terms used in this appendix only} The appendix needs a few names that the main text does without. The main text calls $\W$ the \emph{work of fracture} of a design; it is computed as the external work of the applied displacement. The \emph{computed work of fracture} $\W$ is this work evaluated by the trapezoidal rule at the displacement increments (\cref{eq:work}), and $\Wc$ is its value under continuous loading, to which $\W$ converges. The material constant $\Gc$ is always called the critical energy release rate. A \emph{nominal} solve has uniform strength. The \emph{computed history} of a design is the sequence of converged states of its forward solve. A \emph{moving force drop} is a force drop whose critical displacement moves with the design (\cref{sec:bar:movingdrop}), and a design has \emph{competing crack patterns} when several crack patterns coexist at it (\cref{sec:bar:multiplicity}). A \emph{branch} is the set of solutions of one crack pattern, followed as the design changes, and a \emph{jump} is the discontinuous change of the work of fracture where the solution passes from one branch to another. The two terms of Eq.~2 of the main text are the \emph{fixed-path term} and the \emph{critical-displacement term} (\cref{eq:lp-term}). The \emph{adjoint gradient} $g$ of the main text is the adjoint gradient of $\W$ along the computed history. \emph{The plain adjoint} is the baseline of the main text, one forward solve and one adjoint gradient per design (\cref{sec:model:pathwise}); its run is the \emph{plain-adjoint run} and its final design the \emph{plain-adjoint design}. The main text calls the enhanced gradient and the gradient memory the two \emph{remedies} and their combination \emph{MAGE}, Memory-Aware Gradient Enhancement; the \emph{MAGE run} uses both, and its final design is the \emph{MAGE design}.

\section{Model, discretization and solver}
\label{sec:model}\label{app:solver}

This section states the fracture model, the design parametrization, the objective, the forward solve and its adjoint.
Sections~\ref{sec:model:pf} to~\ref{sec:model:pathwise} give the formulation, and the sections that follow them give the equations and settings in full.

\subsection{Phase-field fracture with material strength}
\label{sec:model:pf}

We use the phase-field model of fracture with material strength introduced
by Kumar et~al.~\cite{kumar2018fracture} and revised by Kumar et~al.~\cite{kumar2020revisiting},
which we call the KFLP model after the authors of the former, with the
explicit driving force of Kamarei et~al.~\cite{kamarei2024pokerchip}. Since nucleation
decides which crack pattern a design fails with, the strength must enter the
model as a material property. Classical phase-field
models \cite{francfort1998revisiting,bourdin2000numerical} nucleate cracks
through the energy alone, so their strength is tied to the regularization
length and cannot be prescribed \cite{tanne2018crack,lopez-pamies2025classical}.
The KFLP model adds a driving force $\ce$ to the phase-field equation, so that
a crack nucleates where the stress reaches the strength surface of the
material and propagates according to Griffith's criterion.
Larsen et~al.~\cite{larsen2024variational} showed that the model can be written as
alternating minimization of two functionals, and the minimizer of the
fracture functional need not be unique.
Jia et~al.~\cite{jia2025stressconstrained} used the same model for topology
optimization under infinitesimal kinematics. We observed that the designs undergo large rotations at small strains,
which infinitesimal kinematics do not represent well
(\cref{app:solver:kinematics}). We therefore depart from their formulation in
the kinematics only and use the corotational method \cite{dunning2020corotational}. In this method, the stored energy of the intact material is the
linear elastic energy of the stretch that remains once the local rigid
rotation is removed, so rotations store no energy. The strength surface
is evaluated on the Biot stress, the stress conjugate to this stretch
\cite{kamarei2024pokerchip}. We assume plane stress and report
forces and energies per unit thickness.

Cracks are described by a phase field $\pf\in[0,1]$, with $\pf=1$ in intact
and $\pf=0$ in fully broken material, regularized over the length
$\lscale$. A fully developed crack band is $4\lscale$ wide
\cite{tanne2018crack}. The load is applied quasi-statically. An unstable event, dynamic in a real structure and a snap-back of the equilibrium path under displacement control, therefore appears as a force drop within one increment. The load is
parametrized by a pseudo-time $t\in[0,1]$: the displacement $u(t)=t\,\umax$ is
prescribed on the loaded segments, the supports are fixed, and the rest of
the boundary is traction-free (\cref{sec:results}). At every $t$, the
displacement field $\uu$ and the phase field satisfy
\begin{align}
  &\mathrm{Div}\Big[\big(\pf^{2}+\rstiff\big)\,\frac{\partial\psi}{\partial\mathbf{F}}(\mathbf{F})\Big]=\mathbf{0},
  \label{eq:equilibrium}\\
  &\lscale\,\delta\Gc\,\mathrm{Div}\,\nabla\pf=\tfrac{8}{3}\,\pf\,\psi(\mathbf{F})+\tfrac{4}{3}\,\ce(\mathbf{F},\pf)-\frac{\delta\Gc}{2\lscale}
  \qquad\text{where } \dot\pf<0,
  \label{eq:phasefield}
\end{align}
with $\dot\pf\le0$ everywhere, where $\mathbf{F}$ is the deformation gradient,
$\psi$ the stored-energy function of the solid, $\rstiff=\num{e-6}$ a
residual stiffness and a dot the derivative with respect to $t$.
\Cref{eq:equilibrium} is equilibrium with the degraded stress.
\Cref{eq:phasefield} governs the phase field where it decreases, and
elsewhere it holds as an inequality. Since the phase field never increases,
cracks are irreversible (\cref{app:solver:governing}).

Under a uniform stress, $\ce$ keeps the phase field intact until the stress
reaches a strength surface of Drucker--Prager form, set by the uniaxial
tensile and compressive strengths $\sts$ and $\scs$, and it treats tension
and compression differently through the sign of the first stress invariant.
The coefficient $\delta$ makes a fully developed crack dissipate the energy $\Gc$ per unit area. Both follow in closed form from the
material constants and $\lscale$ \cite{kumar2020revisiting,kamarei2024pokerchip}.
The model therefore has no free parameter beyond these (\cref{app:solver:model}).
All examples use the parameters of \cref{tab:material}, those of the material
that Jia et~al.~\cite{jia2023controlling} constructed for their examples. The strengths are uniform unless stated otherwise, and we
call a solve with uniform strengths \emph{nominal}. To evaluate a design, we
replace them by random fields with a small coefficient of variation
(\cref{sec:remedies:worst}), as Zeng et~al.~\cite{zeng2025examining} do to study crack
nucleation.

\begin{table}[tbp]
\centering\small
\caption{Material parameters of the solid, used in all examples.}
\label{tab:material}
\begin{tabular}{@{}llc@{}}
\toprule
Young's modulus & $E$ & \SI{980}{MPa} \\
Poisson's ratio & $\nu$ & 0.13 \\
tensile strength & $\sts$ & \SI{27}{MPa} \\
compressive strength & $\scs$ & \SI{77}{MPa} \\
critical energy release rate & $\Gc$ & \SI{0.91}{N/mm} \\
regularization length & $\lscale$ & \SI{0.15}{mm} \\
\bottomrule
\end{tabular}
\end{table}

\subsection{Design parametrization and objective}
\label{sec:model:to}

\paragraph{Design} The design is optimized on a \emph{fixed mesh}. The
displacement and the phase field are discretized with bilinear elements
on a uniform quadrilateral mesh for the corbel and the perforated beam, and
with linear triangles on an unstructured mesh for the Sandia specimen. In all three, the
element size is $h=\lscale/3=\SI{0.05}{mm}$, so that a crack band spans twelve
elements. The design is described by one variable
$\design_e\in[0,1]$ per element. To alleviate mesh dependency and avoid
checkerboard patterns, we apply a linear density filter of radius $\rmin$
\cite{bourdin2001filters}, chosen for each benchmark so that the thinnest
member is at least about as wide as a crack band (\cref{sec:results}). On the
quadrilateral meshes, we pad the domain with void elements across every outer
edge that carries no displacement condition, so that the filter treats the
edges of the domain as it treats the edges of a design
\cite{clausen2017filter}. Padding is not needed on the triangular
mesh of the Sandia specimen, which is filtered by solving the Helmholtz
equation with a zero-flux condition on every boundary
(\cref{app:solver:design}). To
promote solid--void designs, we further apply a smoothed Heaviside projection
of sharpness $\beta$ and threshold $\eta=0.5$
\cite{xu2010volume,wang2011projection} and obtain the physical density
$\designp$, with $\designp=0$ void and $\designp=1$ solid. The sharpness is
raised by continuation: $\beta$ starts at 1 and doubles every 100 iterations
up to 32 (\cref{app:solver:design}).

\paragraph{Material interpolation} We interpolate between solid and void with
an energy--strain interpolation inspired by the one proposed by
Han et~al.~\cite{han2026materiala}. Each element consists of a solid phase, which obeys
the KFLP model with the constants of the solid, and a void phase, which is
linear elastic and never degraded. A gate, a smoothed Heaviside function of
the density, scales the energy and the stress of the solid phase as if the
solid phase carried only a fraction of the strain of the element. Because
this fraction vanishes in the void, the void cannot crack, and a crack ends
at a void as at a free surface (\cref{app:solver:model}).
For near-solid elements, the interpolation is equivalent to SIMP with penalty
3 on $E$, $\Gc$, $\sts$ and $\scs$. We observed that without the gate,
near-void elements crack under low stresses and cracks bridge the void from
one solid region to another. The gate prevents both, and so meets the rules
that Akerson~\cite{akerson2023optimal} set out for interpolating fracture properties
between solid and void: the void acts as a free surface of the solid, and a
crack cannot cross it from one solid region to another.

\paragraph{Objective} We measure the fracture resistance of a design by its work of fracture, the work done by the applied displacement up to a final displacement well beyond the peak force. Under continuous loading, let $F(u)$
be the reaction force, the sum of the internal nodal forces on the loaded
degrees of freedom in the direction of their prescribed displacement. The work
done up to $u$ is
\begin{equation}
  W(u)=\int_0^{u}F(u')\,\mathrm{d}u' ,
  \label{eq:work_cont}
\end{equation}
and the work of fracture is $\Wc$, where the final displacement $\umax$
lies well beyond the peak force, so that $\Wc$ includes the work of crack growth after it.
The force is discontinuous in $u$: it drops suddenly where a crack nucleates
or extends unstably, at a displacement that moves with the design.
The forward solve computes the force $F_j$ only at the displacement increments
$u_j=j\,\Delta u$, $j=1,\dots,N$, with $\umax=N\Delta u$ and $N=200$ in the
2D benchmarks. The objective is
the computed work of fracture, by the trapezoidal rule,
\begin{equation}
  \W=\frac{\Delta u}{2}\sum_{j=1}^{N}\big(F_{j-1}+F_j\big),
  \qquad F_0=0,
  \label{eq:work}
\end{equation}
with $\W\to\Wc$ as $N\to\infty$. Since the force is computed only at the
increments, a force drop that occurs between two of them is snapped to the
next increment, so the drop can move anywhere between two increments without
changing $\W$ (\cref{sec:bar:movingdrop}). Throughout, a quantity written as a function
of $u$ belongs to continuous loading, and a quantity with the subscript $j$ is
computed at the $j$-th increment.

\paragraph{Constraint and optimizer} We maximize $\W$ by the method of moving
asymptotes (MMA) \cite{svanberg1987method}, subject to the box constraints
$\design\in[0,1]$ and to a volume constraint on the dilated design, which
projects the filtered density with $\eta=0.4$ in place of $0.5$. Constraining
the volume of the dilated design discourages the formation of thin members
\cite{singh2026designing}. Each
run starts from a uniform design at the target volume fraction and runs for
600 iterations, 100 at each value of $\beta$. The reported design is the
final iterate (\cref{app:solver:design,app:solver:mma}).

\subsection{Forward solve}
\label{sec:model:forward}

At each displacement increment $j$, we solve the discretized
\cref{eq:equilibrium,eq:phasefield} for the nodal displacements
$\uu_j$ and phase field $\vv_j$ by staggered minimization
\cite{farrell2017linear}, alternating between the displacement problem at
fixed phase field and the phase-field problem at fixed displacement, until
the displacement residual falls below a prescribed tolerance. The
irreversibility constraint $0\le\vv_j\le\vv_{j-1}$ is imposed on the
nodal values and treated exactly by a reduced-space active-set Newton method
\cite{benson2006flexible,heinzmann2025iterative}. The staggered iteration is
accelerated by the Anderson scheme of
Storvik et~al.~\cite{storvik2021accelerated}. The converged states of all increments form the
\emph{computed history} of the design. To avoid spurious cracks at the
supports and load patches, we impose local no-damage zones, $\pf=1$, as in
Heinzmann et~al.~\cite{heinzmann2024calibration}. The tolerances, the acceleration, and
the treatment of the tension--compression switch in $\ce$ and of increments
that do not converge are given in \cref{app:solver}.

\subsection{The adjoint gradient and the plain adjoint}
\label{sec:model:pathwise}

The plain adjoint, the baseline of the main text, computes one
nominal forward solve per design, differentiates the computed work of fracture $\W$
along the computed history by the adjoint method, and passes the resulting
gradient to MMA. Each increment depends on the earlier ones only through the
irreversibility bound. We therefore solve the adjoint problem by a backward
sweep over the increments, as in the path-dependent sensitivity analysis of
Michaleris et~al.~\cite{michaleris1994tangent} and Alberdi et~al.~\cite{alberdi2018unified}: one coupled
adjoint system per increment, at a cost independent of the number of design
variables.
The adjoint equations and their solution are given in
\cref{app:solver:adjoint}.

The resulting gradient $g$ of $\W$ is the \emph{adjoint gradient} of the main text. It differentiates the
objective along the one history that the forward solve computed, and it is the exact derivative of $\W$ under three conditions on every increment that enters $\W$.
First, the staggered iteration converges. Second, the coupled tangent is nonsingular. Third, a small change of the design changes neither the active set of the irreversibility
bound nor the sign of the first stress invariant in $\ce$. The
implicit function theorem then makes the computed history a smooth function of the
design, and $g$ is the derivative of a complementarity system with its active set frozen, one element of a generalized derivative in the sense of nonsmooth implicit differentiation \cite{bolte2022nonsmooth}. The second condition does not
follow from the first: the staggered iteration needs only the two diagonal
tangents to be nonsingular. The gradient $g$ contains, however, no information about any other solution that the
forward problem may admit at the same design
\cite{gerasimov2020stochastic,larsen2024variational}, nor about the designs at
which the computed history itself changes. The computed history changes in
two ways as the design changes: a force drop passes from one displacement
increment to the next, and the forward solve returns another crack pattern. A
finite-difference check with a step small enough to keep the computed history
unchanged verifies $g$ and detects neither. In a 2D design the
two cannot be isolated, since its crack patterns are not known in advance.

\subsection{Governing equations}
\label{app:solver:governing}

The body occupies $\Omega\subset\mathbb{R}^2$ and deforms with the
displacement field $\uu$, deformation gradient $\mathbf{F}=\mathbf{I}+\nabla\uu$
and polar decomposition $\mathbf{F}=\mathbf{R}\mathbf{U}$. The intact
material stores the energy
\begin{equation}
  \psi(\mathbf{F}) = \mu\,\mathrm{tr}\big[(\mathbf{U}-\mathbf{I})^2\big]
  + \frac{\Lambda}{2}\,\big[\mathrm{tr}(\mathbf{U}-\mathbf{I})\big]^2 ,
  \label{eq:psi}
\end{equation}
where $\mu=E/[2(1+\nu)]$ and $\Lambda=E\nu/(1-\nu^2)$ are the plane-stress
Lam\'e constants of Young's modulus $E$ and Poisson's ratio $\nu$. For small
deformations, \cref{eq:psi} reduces to the classical linear elastic energy in
the infinitesimal strain. Unlike the latter, it is unchanged by a rigid
rotation. The strength surface is of Drucker--Prager form,
\begin{equation}
  \mathcal{F}(\mathbf{T}) \equiv \sqrt{J_2}
  + \frac{\scs-\sts}{\sqrt3\,(\scs+\sts)}\,I_1
  - \frac{2\,\scs\sts}{\sqrt3\,(\scs+\sts)} = 0 ,
  \label{eq:DP}
\end{equation}
where $I_1$ and $J_2$ are the first invariant and the second deviatoric
invariant of the plane-stress Biot stress
$\mathbf{T}=\tfrac12(\mathbf{S}^{\top}\mathbf{R}+\mathbf{R}^{\top}\mathbf{S})$,
and $\mathbf{S}=\partial\psi/\partial\mathbf{F}$ is the undegraded first
Piola--Kirchhoff stress \cite{kamarei2024pokerchip}.

The displacement is prescribed on the part $\partial\Omega_u$ of the boundary,
$\uu=\bar{\uu}(\mathbf{X},t)$: zero on the supports, and the applied
displacement $u(t)$ in the loading direction on the loaded segments. In full,
the displacement field satisfies \cref{eq:equilibrium} in $\Omega$ with
\begin{equation}
  \uu=\bar{\uu}(\mathbf{X},t)\ \ \text{on }\partial\Omega_u,
  \qquad
  \Big[\big(\pf^{2}+\rstiff\big)\,\frac{\partial\psi}{\partial\mathbf{F}}(\mathbf{F})\Big]\mathbf{N}=\mathbf{0}
  \ \ \text{on }\partial\Omega\setminus\partial\Omega_u ,
  \label{eq:equilibrium-bc}
\end{equation}
where $\mathbf{N}$ is the outward unit normal, and the phase field satisfies
\cite{kumar2020revisiting,jia2023controlling,zhou2026abaqus}
\begin{equation}
  \begin{aligned}
  &\lscale\,\delta\Gc\,\mathrm{Div}\,\nabla\pf=\tfrac{8}{3}\,\pf\,\psi(\mathbf{F})+\tfrac{4}{3}\,\ce(\mathbf{F},\pf)-\frac{\delta\Gc}{2\lscale}
  &&\text{if } \dot\pf<0,\\
  &\lscale\,\delta\Gc\,\mathrm{Div}\,\nabla\pf\ge\tfrac{8}{3}\,\pf\,\psi(\mathbf{F})+\tfrac{4}{3}\,\ce(\mathbf{F},\pf)-\frac{\delta\Gc}{2\lscale}
  &&\text{if } \dot\pf=0 \text{ and } \pf>0,\\
  &\lscale\,\delta\Gc\,\mathrm{Div}\,\nabla\pf\le\tfrac{8}{3}\,\pf\,\psi(\mathbf{F})+\tfrac{4}{3}\,\ce(\mathbf{F},\pf)-\frac{\delta\Gc}{2\lscale}
  &&\text{if } \pf=0,
  \end{aligned}
  \qquad \mathbf{X}\in\Omega,
  \label{eq:phasefield-kkt}
\end{equation}
with $\dot\pf\le0$, $\nabla\pf\cdot\mathbf{N}=0$ on $\partial\Omega$, and
$\uu=\mathbf{0}$ and $\pf=1$ at $t=0$. As in the AT1 model, whose
crack-surface energy is linear in $1-\pf$, the material remains intact,
$\pf=1$, until the stress reaches the strength surface.

\subsection{Rotations under small strain}
\label{app:solver:kinematics}

\begin{figure}[tbp]
\centering
\begin{subfigure}[t]{62mm}\centering
\caption{}
\label{fig:rotation:field}
\includegraphics{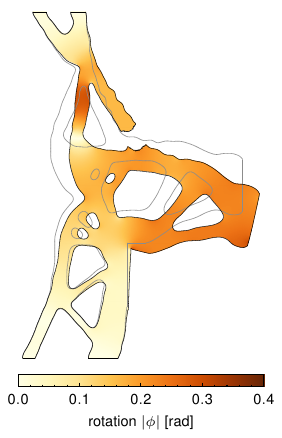}
\end{subfigure}\hspace{4mm}%
\begin{subfigure}[t]{60mm}\centering
\caption{}
\label{fig:rotation:curves}
\includegraphics{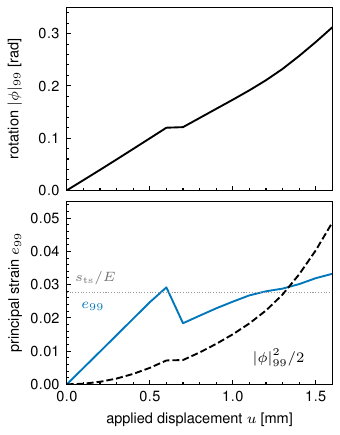}
\end{subfigure}
\caption{The MAGE corbel rotates by far more than it strains. Nominal
solve with corotational kinematics on the body-fitted mesh.
\textbf{(a)} Rotation of each element at $u=\SI{1.5}{mm}$ on the deformed
corbel, drawn to scale, with elements whose mean phase field
is below 0.1 removed; thin grey line: the undeformed design. \textbf{(b)} 99th
percentiles over the intact elements of the rotation, $|\phi|_{99}$ (top),
and of the largest principal Biot strain, $e_{99}$ (bottom, with
the neglected term $|\phi|_{99}^2/2$ dashed), against the applied
displacement up to the second force drop; dotted: $\sts/E$.}
\label{fig:rotation}
\end{figure}

The designs rotate by far more than they strain (\cref{fig:rotation}). In the
nominal solve of the MAGE corbel design (\cref{sec:results:corbel}) on its
body-fitted mesh, we take the polar decomposition of the deformation gradient
in every intact element. Before the second force drop, at
$u=\SI{1.5}{mm}$, the arm and the strut that carries it have turned the most
(\cref{fig:rotation:field}). Over the intact elements, the
99th percentile of the rotation reaches $|\phi|_{99}=\SI{0.28}{rad}$.
The 99th percentile of the largest principal Biot strain stays at
$e_{99}=0.032$ (\cref{fig:rotation:curves}). The rotation grows
throughout the loading and faster once the first crack has opened, while the
strain stays near the strain at which the material fails, $\sts/E\approx0.028$.
Infinitesimal kinematics neglect terms of the order of $\phi^2/2$ in the
rotation $\phi$. From $u\approx\SI{1.35}{mm}$, $|\phi|_{99}^2/2$ exceeds
$e_{99}$. The response after the first crack therefore requires kinematics that
represent large rotations at small strains \cite{dunning2020corotational}.

\subsection{Driving force, coefficient \texorpdfstring{$\delta$}{delta} and interpolation}
\label{app:solver:model}

\paragraph{Driving force} The driving force in \cref{eq:phasefield,eq:phasefield-kkt} is
\cite{kamarei2024pokerchip,kamarei2026nine}
\begin{equation}
  \ce(\mathbf{F},\pf) = \pf^2\big(\alpha_2\sqrt{J_2} + \alpha_1 I_1\big)
    - \pf\,\big(1-\mathrm{sign}\,I_1\big)\,\psi(\mathbf{F}) ,
  \label{eq:ce}
\end{equation}
with $I_1$ and $J_2$ the invariants of the Biot stress of \cref{eq:DP} and the
coefficients
\begin{equation}
  \alpha_1 = \frac{3\,\delta \Gc}{16\lscale}\,
             \frac{\scs-\sts}{\sts\scs}
           - \frac{\sts}{2E},
  \qquad
  \alpha_2 = \sqrt3\,\Big(\frac{3\,\delta \Gc}{16\lscale}\,
             \frac{\scs+\sts}{\sts\scs}
           - \frac{\sts}{2E}\Big).
  \label{eq:alphas}
\end{equation}
With these coefficients, the model reproduces the strength surface
\cref{eq:DP} exactly in uniaxial tension and compression, and elsewhere up to
corrections that vanish as $\lscale\to0$
\cite{kumar2020revisiting,jia2025stressconstrained}.

\paragraph{Coefficient $\delta$} The coefficient $\delta$ corrects the
fracture energy so that a localized phase field dissipates $\Gc$ per unit crack
area at finite $\lscale$ despite the added driving force. We use the closed
form of Kamarei et~al.~\cite{kamarei2024pokerchip} with the correction for an
element size $h$, in terms of the material length $\lch=E\Gc/\sts^2$,
\begin{equation}
  \delta = \Big(1+\frac{3h}{8\lscale}\Big)^{-2}
    \frac{(5+4\sqrt3)\,\scs - 3\sts}{2\,(8+3\sqrt3)\,\scs}\;
    \frac{3\lch}{8\lscale}
  \;+\; \Big(1+\frac{3h}{8\lscale}\Big)^{-1}\frac{2}{5} ,
  \label{eq:delta-h}
\end{equation}
which leaves the model without a free parameter beyond the material constants
and the regularization length. The fixed meshes have elements of size
$h=\lscale/3$; on a body-fitted mesh, whose element size varies, $h$ in
\cref{eq:delta-h} is the mean edge length of its elements. Where the strengths are random fields (\cref{sec:remedies:worst}),
$\delta$, $\alpha_1$ and $\alpha_2$ are evaluated at every quadrature point
from the local strengths. The regularization length must be smaller than the material
length; Larsen et~al.~\cite{larsen2024variational} give
the rule $\lscale<\tfrac38\lch$.

\begin{figure}[tbp]
\centering
\begin{subfigure}[t]{62mm}\centering
\caption{}
\label{fig:interp:linear}
\includegraphics{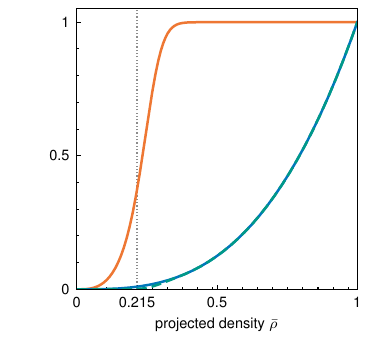}
\end{subfigure}\hspace{4mm}%
\begin{subfigure}[t]{62mm}\centering
\caption{}
\label{fig:interp:log}
\includegraphics{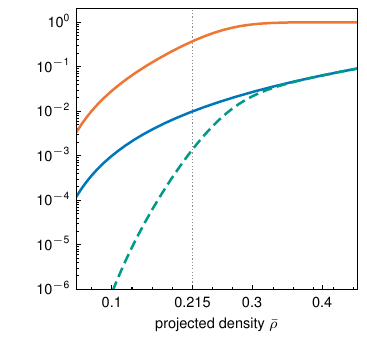}
\end{subfigure}\\[1mm]
\includegraphics{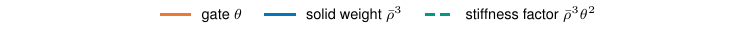}
\caption{The gate switches the solid phase off only in near-void material,
below the threshold of the projection. Gate $\theta$, solid weight
$\designp^{3}$ and stiffness factor $\designp^{3}\theta^{2}$ against the
projected density, \textbf{(a)} over the whole range and \textbf{(b)} on a
logarithmic ordinate over the transition; dotted: $\designp=0.215$, where
$\designp^{3}$ reaches the threshold $0.01$ of the gate.}
\label{fig:interp}
\end{figure}

\paragraph{Interpolated equations} In our interpolation, inspired by that of
Han et~al.~\cite{han2026materiala}, each element consists of a solid phase, weighted by
$\designp^{3}$, and a void phase, weighted by $1-\designp^{3}$. A gate
$\theta\in[0,1]$, the smoothed Heaviside function \cref{eq:projection} of $\designp^{3}$ with a steep step at a low threshold,
\begin{equation}
  \theta = H_{70,\,0.01}\big(\designp^{3}\big),
  \label{eq:gate}
\end{equation}
splits the strain of a linear elastic element between the two phases. The
solid phase is strained by $\theta$ times, and the void phase by
$1-\theta$ times, the strain of the element. Since the solid phase obeys the
KFLP model with the constants of the solid, its energy then carries the
factor $\theta^2$ and its stress invariants the factor $\theta$. Under the
corotational kinematics, we keep these factors and evaluate the solid phase at
the deformation of the element. The whole law of the solid phase carries the
weight $\designp^{3}$. The void phase is linear elastic in the infinitesimal strain
$\mathbf{E}(\mathbf{u})=\tfrac12(\nabla\mathbf{u}+\nabla\mathbf{u}^{\top})$,
with the stiffness $\rstiff\mathbb{C}$ of a fully broken solid, where
$\mathbb{C}$ is the plane-stress elasticity tensor of $\mu$ and $\Lambda$. The
void phase is never degraded. \Cref{eq:equilibrium,eq:phasefield} become
\begin{equation}
  \mathrm{Div}\Big[\designp^{3}\,\theta^{2}\big(\pf^{2}+\rstiff\big)\,
    \frac{\partial\psi}{\partial\mathbf{F}}(\mathbf{F})
  + (1-\designp^{3})(1-\theta)^{2}\,\rstiff\,\mathbb{C}:\mathbf{E}(\mathbf{u})\Big]=\mathbf{0} ,
  \label{eq:equilibrium-interp}
\end{equation}
\begin{equation}
\begin{aligned}
  \lscale\,\delta \Gc\,\mathrm{Div}\big(\designp^{3}\,\nabla\pf\big)
  ={}& \designp^{3}\,\Big[\tfrac{8}{3}\,\pf\,\theta^{2}\psi(\mathbf{F})
    + \tfrac{4}{3}\,\ce^{\theta}(\mathbf{F},\pf)
    - \tfrac{\delta \Gc}{2\lscale}\Big]\\
  &+ \zeta\,\frac{3\delta \Gc}{8\lscale}\,(1-\designp^{3})(1-\theta)\,\big(\pf-1\big),
\end{aligned}
  \label{eq:phasefield-interp}
\end{equation}
where $\ce^{\theta}$ is \cref{eq:ce} with $I_1$ and $\sqrt{J_2}$ scaled by
$\theta$ and $\psi$ by $\theta^2$; the weight $\designp^{3}$ stands outside the
bracket. The inequality cases are modified in the same way, and the boundary
condition is $\designp^{3}\,\nabla\pf\cdot\mathbf{N}=0$. With the law of the solid scaled
in this way, an element fractures only under deformations about $1/\theta$
times those that fracture the solid. The void, where $\theta=0$, does not
fracture. The last term of \cref{eq:phasefield-interp} holds the phase field
of the void at $\pf=1$. With $\zeta=\num{e-3}$ and $\delta$ at its nominal
value, this term is small enough not to constrain the phase field on the free
surfaces of the solid. The residual stiffness $\rstiff$ in the first term acts on the
solid only. Since the solid phase keeps the constants of the solid, $\delta$,
$\alpha_1$, $\alpha_2$ and $\lch$ do not depend on the design.
\Cref{fig:interp} shows the factors of the interpolation. The gate rises
from 0 to 1 between $\designp\approx0.07$ and $\designp\approx0.35$, below the
threshold of the projection. An element that is solid after
projection therefore carries the full strain. The stiffness factor
$\designp^{3}\theta^{2}$ falls below the solid weight $\designp^{3}$ only in the
near-void material, where the gate keeps the strain out of the solid phase.
The gate thus meets the two requirements that
Akerson~\cite{akerson2023optimal} places on the interpolation of the fracture
properties: the void acts as a free boundary of the solid, and a crack cannot
pass through the void from one solid region to another. Akerson~\cite{akerson2023optimal}
meets them by making the void much tougher than the solid. The gate meets them
by keeping the strain out of the solid phase in the void.

\subsection{Filter, projection and volume constraint}
\label{app:solver:design}

In the linear density filter of radius $\rmin$ \cite{bourdin2001filters},
element $e'$ contributes to element $e$ with the weight
$\max\big(0,\rmin-\|\mathbf{X}_e-\mathbf{X}_{e'}\|\big)$, where $\mathbf{X}_e$ is
the centroid of element $e$; the result is the filtered density $\designf$. We
pad the domain with void elements up to the distance $\rmin$ across every
outer edge that carries no displacement condition. The filter then treats
the edges of the domain as it treats the edges of a design
\cite{clausen2017filter}. On the Sandia specimen, whose fixed mesh
of triangles has the notch and holes cut out, the design is instead filtered
by the Helmholtz equation \cite{lazarov2011filters}
\begin{equation}
  -r_{\text{H}}^2\,\nabla^2\rho_{\text{H}}+\rho_{\text{H}}=\design
  \quad\text{in the domain},
  \qquad
  \nabla\rho_{\text{H}}\cdot\mathbf{N}=0
  \quad\text{on its boundary},
  \label{eq:helmholtz-filter}
\end{equation}
with the element densities as a piecewise-constant source, solved with linear
elements on the same mesh. The element value of $\designf$ is the mean of the
nodal values of $\rho_{\text{H}}$. The length $r_{\text{H}}=\rmin/(2\sqrt{3})$ gives
the filter the same second moment as the linear filter of radius $\rmin$
\cite{lazarov2011filters}, and $\rmin$ therefore keeps its meaning across the
two filters. The Neumann condition holds on every boundary, the edges of the
notch and of the holes included. No density is therefore carried across an
opening, and the domain is not padded.
Non-designable elements are set solid after filtering. The projected (physical) density is
$\designp_e=H_{\beta,\eta}(\designf_e)$, with
\begin{equation}
  H_{\beta,\eta}(x) = \frac{\tanh(\beta\eta) + \tanh\big(\beta(x-\eta)\big)}
                   {\tanh(\beta\eta) + \tanh\big(\beta(1-\eta)\big)} ,
  \label{eq:projection}
\end{equation}
where $\beta$ is the sharpness and $\eta=0.5$ the threshold
\cite{xu2010volume,wang2011projection}. The volume constraint is evaluated on
the dilated design $\designp_{\text{dil}}$, the filtered density projected
with the threshold $\eta=0.4$. Its bound is the target volume fraction times the
ratio of dilated to physical volume of the current design, recomputed every
20 iterations. MMA is not reset when $\beta$ changes.

\subsection{Staggered solve}
\label{app:solver:forward}

\paragraph{Discrete problem} After discretization, $\Ru$ and $\Rz$ denote the
nodal residuals of \cref{eq:equilibrium-interp} and
\cref{eq:phasefield-interp}. At increment $j$, the state
$(\uu_{j},\vv_{j})$ satisfies
\begin{equation}
  \begin{aligned}
  &\Ru\big(\uu_{j},\vv_{j};\designp\big) = \mathbf{0},\\
  &\Rz\big(\uu_{j},\vv_{j};\designp\big) = 0
  &&\text{where } 0<\vv_{j}<\vv_{j-1},\\
  &\Rz\big(\uu_{j},\vv_{j};\designp\big) \le 0
  &&\text{where } \vv_{j}=\vv_{j-1},\\
  &\Rz\big(\uu_{j},\vv_{j};\designp\big) \ge 0
  &&\text{where } \vv_{j}=0,
  \end{aligned}
  \label{eq:am}
\end{equation}
componentwise, with $0\le\vv_{j}\le\vv_{j-1}$, $\uu_{0}=\mathbf{0}$ and
$\vv_{0}=\mathbf{1}$. Here $\Rz$ is the gradient of the discrete phase-field
functional; a positive entry therefore drives the phase field down. The active-set method
\cite{benson2006flexible,heinzmann2025iterative} computes each Newton step on
the inactive degrees of freedom $\mathcal{I}$, the complement of the set
$\mathcal{A}=\mathcal{A}_{\text{lo}}\cup\mathcal{A}_{\text{up}}$ of those
held at the lower or the upper bound. A degree of freedom is upper-active
where $\vv\ge\vv_{j-1}-\num{e-8}$ and $\Rz<0$, and lower-active where
$\vv\le\num{e-8}$ and $\Rz>0$. Each reduced Newton step is followed by a
projection onto $[0,\vv_{j-1}]$. The solve has converged when the
modified residual meets the Newton tolerance below and the active set is
unchanged between consecutive iterates. The converged phase field is thus a
root of the modified residual $\hat{R}_v$, equal to
\begin{equation}
  \Rz(\uu,\vv;\designp) \text{ on } \mathcal{I},
  \qquad
  \vv \text{ on } \mathcal{A}_{\text{lo}},
  \qquad
  \vv - \vv_{j-1} \text{ on } \mathcal{A}_{\text{up}},
  \label{eq:pdas-residual}
\end{equation}
which is the form that \cref{app:solver:adjoint} differentiates. There,
$\Kvv$ and $\Kvu$ denote the tangents of $\hat{R}_v$.

\paragraph{Staggered iteration} Starting from the state of the previous
increment, each staggered iteration solves the displacement problem at fixed
phase field and then the phase-field problem at fixed displacement. This is a
nonlinear block Gauss--Seidel iteration on $(\uu,\vv)$
\cite{farrell2017linear}. Both field solves use Newton's method without line
search and the sparse direct solver cuDSS on the GPU \cite{viljoen2026scaling},
with relative and absolute tolerances \num{e-5} and \num{e-6} on the
residual norm and at most 50 steps for the displacement and 250 for the phase
field. We stop the staggered iteration $k=1,2,\dots$ of increment $j$
when the displacement residual at the updated phase field satisfies
$\|\Ru^{(k)}\|_2<\TOL_{\text{abs}}+\TOL_{\text{rel}}\|\Ru^{(0)}\|_2$ and both
field solves of the iteration have converged. Here $\|\Ru^{(k)}\|_2$ is the
Euclidean norm of the nodal force residual on the free degrees of freedom after
iteration $k$, per unit thickness in \si{N/mm}. $\Ru^{(0)}$ is the residual at
the state of the previous increment with the new boundary values applied, and
$\TOL_{\text{abs}}=\num{e-4}$~\si{N/mm} and $\TOL_{\text{rel}}=\num{e-6}$.
The iteration is capped at 500, and stopped earlier if its residual repeats
exactly over 50 iterations, which marks a cycle.

\paragraph{Tension--compression switch} The term $\mathrm{sign}\,I_1$ in
\cref{eq:ce} makes the phase-field update a discontinuous function of the
displacement. Where a set of quadrature points lies at $I_1\approx0$, the
staggered iteration can alternate between two states without converging. We
therefore evaluate the sign once per increment, at the converged state of the
previous increment, and hold it through the iterations of the increment. At
the first increment, where $I_1=0$, we take the sign as zero. The held sign
enters the residual of increment $j$ as data and carries no derivative. The
model is unchanged at every increment at which the sign of $I_1$ does not change
from the previous increment.

\paragraph{Acceleration} We accelerate the staggered iteration with the scheme
of Storvik et~al.~\cite{storvik2021accelerated}. The scheme applies Anderson
acceleration while the displacement residual
decreases, switches to over-relaxation of the displacement the first time the
residual increases, and returns to Anderson acceleration after five consecutive
decreases. We use the depth 1 and the relaxation factor 1.2. Two
modifications adapt the scheme to the bound-constrained problem. First, the
least-squares problem of Anderson acceleration is solved separately for the
displacement and the phase field, whose residuals differ by orders of
magnitude. Second, every extrapolated or relaxed phase field is projected
onto the bounds $[0,\vv_{j-1}]$. We check convergence on the plain
staggered update rather than on the extrapolated iterate. The accepted state
is therefore a fixed point of the unaccelerated iteration.

\paragraph{Increments that do not converge} Increments that do not converge
occur at force drops, where the quasi-static problem has no solution that the
iteration can follow. Such an increment is detached: its state is passed to the next
increment as data, and no adjoint is taken through it. In the trapezoidal sum
\cref{eq:work}, we replace the force of a detached increment by the linear
interpolant, in $u$, of the forces of the nearest converged increments before
and after it; the origin counts as converged. A run of detached
increments thus contributes one trapezoid between its converged neighbours.
Detached increments after the last converged one contribute nothing. In the
backward sweep, the cotangent from later increments is not propagated past a
detached increment, so earlier increments receive only the cotangents of the
objective. The cap and the
acceleration decide which increments converge. Every value of $\W$ compared in
\cref{sec:results} is therefore evaluated with the same settings.

\paragraph{Excluded solves} We exclude
solves with an increment that does not converge from the evaluation of a final
design. The sampled worst-case work of fracture and the median are taken over the remaining fields, whose number the tables of \cref{sec:results} list. The excluded fields differ from design to design, so two designs are compared over different subsets of the same 100 fields. Each excluded solve
of a plain-adjoint or MAGE design has a single detached increment, at a force
drop, and reaches $\umax$. Its work of fracture, with the force of that increment
interpolated, exceeds the sampled worst-case work of fracture of its design in every case,
so the exclusion does not raise $\Wmin$. One further solve, of the design of the run with the enhanced gradient alone
on the Sandia specimen (\cref{sec:results:ablation}), did not finish within the
time limit of its job and is excluded as well.

\subsection{Adjoint of one increment}
\label{app:solver:adjoint}

\paragraph{Adjoint system} The objective \cref{eq:work} depends on the
design directly and through the converged states $(\uu_j,\vv_j)$ of all
increments. Since the residual of increment $j$ depends differentiably on the
earlier states only through the bound $\vv_{j-1}$, the residuals of all
increments form a block lower-triangular system in the states. The adjoint
system, its transpose, is therefore block upper-triangular and is solved by a
backward sweep over the increments.
The adjoint gradient is
\begin{equation}
  g = \frac{\partial\W}{\partial\designp}
  - \sum_{j=1}^{N}\Big[\ua_j\cdot\frac{\partial R_{u,j}}{\partial\designp}
  + \va_j\cdot\frac{\partial \hat{R}_{v,j}}{\partial\designp}\Big],
  \label{eq:pathwise-gradient}
\end{equation}
where $\partial\W/\partial\designp$ is taken with the states held fixed and
$R_{u,j}$ and $\hat{R}_{v,j}$ are the displacement residual and the
modified phase-field residual of increment $j$. The gradient with
respect to the design variables follows by the chain rule through the
projection and the filter. The adjoint displacement $\ua_j$ and the adjoint
phase field $\va_j$ solve the transposed tangent system of increment $j$,
\begin{equation}
  \begin{bmatrix} \Kuu & \Kuv \\ \Kvu & \Kvv \end{bmatrix}^{\top}
  \begin{bmatrix} \ua_j \\ \va_j \end{bmatrix}
  =
  \begin{bmatrix} \big(\partial\W/\partial\uu_{j}\big)^{\top} \\[2pt] \big(\partial\W/\partial\vv_{j}\big)^{\top} - \big(\partial \hat{R}_{v,j+1}/\partial\vv_{j}\big)^{\top}\va_{j+1} \end{bmatrix},
  \label{eq:adjoint-system}
\end{equation}
in which the blocks $\Kuv=\partial\Ru/\partial\vv$, $\Kvv=\partial\hat{R}_v/\partial\vv$,
and likewise for the others, are evaluated at the converged state of increment $j$. The last term
passes the adjoint of increment $j+1$ back to increment $j$ and is absent for
$j=N$. Apart from the held sign of $I_1$, which carries no derivative, the
residual of increment $j+1$ depends on the state of increment $j$ only through
its upper-active rows, $\vv_{j+1}-\vv_{j}$ in \cref{eq:pdas-residual}. On
these rows, $\partial \hat{R}_{v,j+1}/\partial\vv_{j}$ is minus the identity. The
last term, minus sign included, therefore equals $+\va_{j+1}$ on the rows that are upper-active at increment
$j+1$ and vanishes on all other rows. We therefore solve the systems backwards,
for $j=N,\dots,1$, each with the adjoint of increment $j+1$ already known.

\paragraph{Frozen active set} We differentiate the active set as if it were
locally constant. This gives the derivative wherever the active set does not
change under the perturbation. The adjoint recomputes the active set from the
converged state, its residual and the bound, with the tolerance of the
forward solve. The tangent $\Kvv$ then has
identity rows on $\mathcal{A}$ but keeps its columns
$[\Kvv]_{\mathcal{I}\mathcal{A}}$, and is therefore not symmetric. In the
transposed system, these columns, together with those of $\Kuv$, couple the
active components of $\va_j$ to the inactive ones. On the upper-active rows,
$\va_j$ therefore carries the derivative of the objective with respect to the
bound $\vv_{j-1}$. These are the components that the last term of
\cref{eq:adjoint-system} passes to increment $j-1$. On the active rows
$\hat{R}_v$ depends neither on $\uu$ nor on $\designp$, so only the projection
$P_{\mathcal{I}}\va$ of $\va$ onto the inactive rows enters the
coupling and the last term of \cref{eq:pathwise-gradient}.

\paragraph{Solution} We solve \cref{eq:adjoint-system} by restarted GMRES
(30 Krylov vectors), preconditioned with one staggered iteration in the
reverse of the forward field order. This iteration maps a residual
$(\mathbf{r}_u,\mathbf{r}_v)$ of \cref{eq:adjoint-system} to the correction
$(\mathbf{z}_u,\mathbf{z}_v)$ given by
\begin{equation}
  \Kvv^\top\,\mathbf{z}_v = \mathbf{r}_v,
  \qquad
  \Kuu^\top\,\mathbf{z}_u = \mathbf{r}_u - \Kvu^\top\,P_{\mathcal{I}}\mathbf{z}_v ,
  \label{eq:bgs}
\end{equation}
which needs only the two diagonal tangents that the forward Newton solves
assemble and the transposed actions of the coupling blocks. These actions are
vector--Jacobian products of the residual routines. The staggered iterations
need not converge at the increments of crack propagation, a known limitation
of fixed-point iterations on adjoint systems \citep{zeng2026fast}. We
therefore accelerate them with GMRES, as is common for coupled adjoint systems
\citep{kenway2014scalable}. For linear problems, GMRES coincides with the
Anderson acceleration of the forward solve \citep{walker2011anderson}. Both
the transposed tangent and the staggered iteration are nonsymmetric, which
rules out conjugate gradients and MINRES. A direct solve would need the
coupling blocks assembled, and the forward solve forms them only as
vector--Jacobian products. The solve stops when the
residuals of the two rows of \cref{eq:adjoint-system}, each normalized by the
larger of the norms of its right-hand side and of its residual after the
first staggered iteration, fall below \num{e-6}. A single norm over both rows would be
dominated by the displacement row and could accept an unresolved phase-field
adjoint. An increment with a zero right-hand side has a zero adjoint. The
solve is capped at 14 restart cycles, and an adjoint that reaches the cap is
used as it is. The forward solve
stores the converged state, the bound and the held sign of every increment.
The backward sweep over the increments therefore re-solves nothing.

\subsection{Optimizer}
\label{app:solver:mma}

In the 2D benchmarks, MMA \cite{svanberg2002class} uses the move limit 0.05, the asymptote
initialization 0.5, increase 1.1 and decrease 0.7, the coefficient 1 on the
bound variable and the linear and quadratic penalties 1000 and 1 on the
artificial variables of the subproblem.

\section{Competing crack patterns on a four-bar network}
\label{sec:network}

On a network of four bars, every crack pattern can be traced for every
design. The work of fracture of each pattern is known without
sampling, and so is the lowest of them, the worst-case work of fracture of the design. The
network has one design variable and shows the two features of the computed
fracture response, moving force drops and competing crack patterns, that mislead the plain adjoint of \cref{sec:model:pathwise}. The plain adjoint goes past
the design of highest worst-case work of fracture and ends at one whose competing patterns
all have a lower work of fracture.

\subsection{Setup}
\label{sec:bar}

The network of Fig.~2\textit{A} of the main text consists of four bars and an
unbreakable linear spring. Bar 1, the pair formed by bar 2 and the spring,
and the pair formed by bars 3 and 4 are joined in series by rigid couplings;
within each pair, the two members act in parallel. All bars have
the length $L=\SI{5}{mm}$ and the section $A=\SI{0.5}{mm^2}$. Bar 1 is clamped
at its left end, and the displacement $u$ is applied to the right
coupling, up to $\umax=\SI{0.6}{mm}$ in increments
$\Delta u=\SI{0.001}{mm}$.

As in studies of damage localization in phase-field bars
\cite{vicentini2023phasefielda,yin20261d}, we fix the location of the crack by
weakening a thin section at the middle of each bar, the \emph{neck}. Each
neck has a density $\rho\in[0,1]$, which degrades its material properties, and
the bars differ only in their neck densities.

The bars obey the KFLP phase-field model in uniaxial stress. The neck has the
length of a crack band, $4\lscale$ (\cref{sec:model:pf}). Since the neck densities stay far
from the void, the network needs neither the void phase nor the gate of
\cref{sec:model:to}, and a plain SIMP interpolation \cite{bendsoe1989optimal}
gives a neck of density $\rho$ the
Young's modulus, strengths and critical energy release rate
\begin{equation}
  \rho^{3}E,\qquad
  \rho^{3}\sts,\qquad
  \rho^{3}\scs,\qquad
  \rho^{3}\Gc,
  \label{eq:bar_interp}
\end{equation}
respectively, where $E$, $\sts$, $\scs$ and $\Gc$ are described in
\cref{tab:material}. The spring matches the
elastic response of bar 4: its compliance $1/k$ is the sum of the
compliances of the solid part and of the neck of bar 4,
\begin{equation}
  \frac{1}{k}=\frac{L-4\lscale}{EA}+\frac{4\lscale}{\rho_4^{3}EA}.
  \label{eq:bar_spring}
\end{equation}

The network fails through a sequence of bar breaks, which takes one of three
forms (Fig.~2\textit{B} of the main text). We call the bars that break, in the order in which
they break, the \emph{crack pattern}, and denote it by $P$ with
this sequence of bar numbers as superscript. Each bar cracks only at its
neck, so the bars that break fix where the network cracks, and the sequence
adds the order in which the cracks form. In \pat{1}, bar
\barno{1} breaks first and thereby severs the structure. In \pat{234}, bar
\barno{2} breaks first, and bars \barno{3} and \barno{4} share the load up to a
second peak. In \pat{34}, bar \barno{3} breaks first, and bar \barno{4}, left
alone, breaks after a shorter second rise, whereas bar \barno{2} remains
intact.

We set up \pat{234} and \pat{34} as two competing crack patterns. Since the
spring makes bars 2 and 3 carry the same force and their necks are equal, the
two bars reach their strength in the same increment whenever bar 1 does not
break first. A small perturbation then decides which of them breaks. In two
dimensions, nothing sets up competing patterns, and round-off selects between
patterns whose force drops nearly coincide. Even on
the network, the design at which the competition begins is not prescribed;
$\rho_1$ sets it (\cref{sec:bar:multiplicity}).

We call the solutions of one crack pattern, followed as the design changes, a
\emph{branch}, and label it by its crack pattern. Under continuous loading,
the work of fracture $\Wc$ changes continuously with the design along a branch,
and discontinuously where the solution changes from one branch to another; we
call such a change a \emph{jump}.

\subsection{The plain adjoint on the network}
\label{sec:bar:run}

The objective is the computed work of fracture $\W$ of \cref{eq:work}, the area
under the force--displacement curve of the network up to $\umax$. We optimize
a single design variable, $\rho_1$, and keep the
other neck densities at the values shown in Fig.~2\textit{A} of the main text. We
bound $\rho_1$ between 0.6 and 0.9, so that bar 1 can crack only at its neck.
MMA updates $\rho_1$ with the adjoint gradient $g$ for 30 iterations,
starting at the lower bound with a move limit of 0.02.

The run of Fig.~2\textit{C} of the main text climbs \pat{1}, jumps where \pat{1} ends,
and then alternates between two branches on which its computed work of fracture
falls as $\rho_1$ rises to the bound. The fall follows from moving force drops,
and the jump and the alternation from competing crack patterns.

\subsection{Moving force drops}
\label{sec:bar:movingdrop}

\begin{figure}[tbp]
\centering
\begin{subfigure}[t]{54.4mm}\centering
\caption{}
\label{fig:bar_drop:strip}
\includegraphics{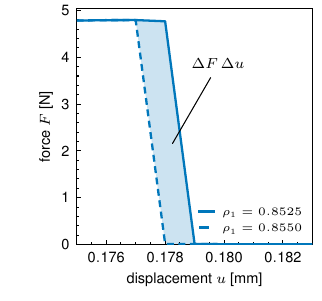}
\end{subfigure}\hfill
\begin{subfigure}[t]{54.4mm}\centering
\caption{}
\label{fig:bar_drop:sawtooth}
\includegraphics{bar_drop_sawtooth.pdf}
\end{subfigure}\hfill
\begin{subfigure}[t]{54.4mm}\centering
\caption{}
\label{fig:bar_drop:slopes}
\includegraphics{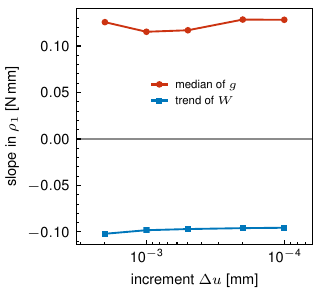}
\end{subfigure}
\caption{The moving force drop of bar \barno{4} makes the computed work of fracture on
\pat{234} a sawtooth whose trend falls while the adjoint gradient $g$
points up, at every displacement increment. The increment is
$\Delta u=\SI{0.001}{mm}$ unless stated. \textbf{(a)} Force against displacement of the two designs
that bound a fall of $\W$, zoomed on the force drop of bar
\barno{4}: the drop moves by one increment, and the work of fracture changes by the
shaded strip $\Delta F\,\Delta u$. \textbf{(b)} The computed work of fracture $\W$ against $\rho_1$ at two
increments, its trend (dotted), and the tangent of slope $g$ at the reference
design $\rho_1^*=0.84$, in the middle of a segment at both increments: each
segment rises with $g$, and each move of the drop lowers $\W$.
\textbf{(c)} Median of $g$ and slope of the trend of $\W$, which decreases as $\rho_1$ increases, for different displacement increments
$\Delta u$, finer to the right: refinement leaves $g$ with the
wrong sign.}
\label{fig:bar_drop}
\end{figure}

Except for the first break of bar 2 or bar 3, which is a bifurcation
(\cref{sec:bar:multiplicity}), each force drop of the network starts at a
\emph{limit point} of the equilibrium path. There, the tangent stiffness of
the softening neck becomes singular. Under displacement control, the solution
snaps to the lower part of the path, and the force drops discontinuously by
$\Delta F$. We call the
applied displacement at the limit point the \emph{critical displacement}
$\uc$. Since the computation finds equilibria only at the increments
$u_j=j\,\Delta u$, the force drop appears after the last increment before
$\uc$, $u_{\jc}$. The critical displacement moves with the design, whereas
the increments do not. Each time $\uc$ passes an increment, the
computed force drop moves by one increment, and the computed work of fracture
changes by about $\Delta F\,\Delta u$ (\cref{fig:bar_drop:strip}). We call such a
force drop a \emph{moving force drop}; it leaves the crack pattern, and hence the
branch, unchanged. Along one branch,
the computed work of fracture therefore forms a sawtooth: between two moves of a
force drop it follows $g$, and at each move it falls, or rises, by about
$\Delta F\,\Delta u$. These falls are not jumps, since they shrink with
$\Delta u$.

On \pat{234}, the largest force drop, that of bar 4, moves to an earlier
increment as $\rho_1$ grows, and each move lowers $\W$ by about
$\Delta F\,\Delta u$. We call the slope of the least-squares line through $\W$
over 65 designs between $\rho_1=0.74$ and $0.90$ the \emph{trend} of $\W$. The
trend is $-0.098$~N\,mm, whereas $g$ has a median of $+0.115$~N\,mm over the same designs
(\cref{fig:bar_drop:sawtooth}). With a single variable and no constraint, MMA moves
the design in the direction of $g$. The optimizer therefore climbs the rising
segments of the sawtooth while the trend descends. This is why $\W$ on
\pat{234} in Fig.~2\textit{C} of the main text decreases as $\rho_1$ rises to the bound.
Refining the displacement increment down to \SI{0.0001}{mm} does not repair
the gradient (\cref{fig:bar_drop:slopes}): the trend changes little, whereas the
median of $g$ remains positive. Hence $g$ does not approach the derivative
of $\Wc$ as $\Delta u\to0$, and the plain adjoint, which follows $g$, fails on \pat{234} at every increment size tested. The effect of the falls does not vanish with
refinement, because the number of moves per unit change of $\rho_1$ grows as
$1/\Delta u$, whereas each move changes $\W$ by about $\Delta F\,\Delta u$.
Together, the moves contribute the slope $\Delta F\,\mathrm{d}\uc/\mathrm{d}\rho_1$,
which is independent of $\Delta u$ and which $g$ omits (\cref{sec:remedies:term}).

\subsection{Competing crack patterns}
\label{sec:bar:multiplicity}
\label{sec:bar:birthdeath}

Below $\rho_1=0.720$, bar 1 reaches its strength before the necks of bars 2
and 3 do, and the network has a single branch, \pat{1}. Between
$\rho_1=0.720$ and $0.725$ (dotted in Fig.~2 of the main text), bar 1 becomes
strong enough for the necks of bars 2 and 3 to reach their strength first:
the branch of \pat{1} ends, and those of \pat{234} and \pat{34} begin.

Beyond the end of \pat{1}, \pat{234} and \pat{34} compete at every design,
as set up in \cref{sec:bar}. Consecutive iterations of the run return one or
the other, whereas the adjoint gradient describes the returned pattern
only. These are the \emph{competing crack patterns} of the network. We trace each branch by
slightly weakening the neck of bar 2 or bar 3. We model the round-off that
decides between competing patterns in a 2D computation by a
random perturbation of the strength, drawn anew at every iteration
(\cref{app:solver:network}). At
the upper bound, the perturbation alone decides which branch the solve
returns, and hence $\W$. One forward solve therefore reports the work of fracture
of one of the competing patterns, which differ here by 16 to
\SI{18}{\percent}. A
structure built to such a design can count only on the
work of fracture of the lower branch, \pat{34}. Its iterates, orange in
Fig.~2\textit{C} of the main text, carry the worst-case work of fracture of the design.

The worst-case work of fracture is highest where the crack patterns begin to compete
(Fig.~2\textit{D} of the main text). Raising $\rho_1$ strengthens the neck of bar 1
and thereby delays its break, the force drop of \pat{1}. As a result, the work of fracture of
\pat{1} rises steeply up to the end of its branch, whereas that of \pat{34}
beyond it falls slowly: a stiffer bar 1 passes more of the applied displacement
to the two pairs, whose bars then break at a smaller $u$. The worst-case work of fracture therefore peaks just beyond the
end of \pat{1}, at $\rho_1=0.73$, next to the design at which the necks of
bars 1, 2 and 3 reach their strength together. On the network, delaying the first break is
what brings the patterns into competition. In the 2D benchmarks of \cref{sec:results}, the designs that delay their first force drop likewise have competing crack patterns.

The plain adjoint passes this peak at iteration 7, at $\rho_1=0.74$, and
does not return, because the two features act together. On \pat{1} the gradient
points up, towards the end of the branch, which it cannot see. Beyond the end,
the gradients of \pat{234} and \pat{34} also point up, against the falling
trend, because of the moving force drop of bar 4, and the design rises to the
bound. A design update also perturbs the material, so the competition between crack patterns extends to neighbouring designs. A pattern that the current solve
does not return either competes at this design or has ended at a nearby one,
and one solve cannot tell the two apart. The end of a branch forces a jump,
which the adjoint gradient cannot anticipate. The jump at the end of
\pat{1} raises the computed work of fracture. The run therefore registers no loss there,
although the worst-case work of fracture peaks at this jump.

\subsection{Perturbations on the network}
\label{app:solver:network}

To trace one branch of the network over all designs, we lower the strength of
one element in the neck of bar 2 or bar 3 by a relative $10^{-6}$. This
perturbation decides between \pat{234} and \pat{34} at every design. To model floating-point round-off, we
scale the strength of every element by an independent random factor with
relative standard deviation $10^{-9}$, drawn anew at every iteration. We use
two sequences of such factors; the run of Fig.~2\textit{C} of the main text includes the
first. At the upper bound, which this run reaches at iteration 15, the solve
returns \pat{234} at 10 and \pat{34} at 5 of the remaining 15 iterations.
Under the second sequence, each of the four runs of
\cref{sec:remedies:together} visits the same designs as under the first, and
only the pattern that a solve returns beyond the end of \pat{1} differs.

\section{Worst-case work of fracture and strength fields}\label{sec:remedies}
\label{sec:remedies:worst}

On the network, the plain adjoint errs in evaluation and in optimization:
one solve reports the work of fracture of one of the competing
patterns, and its gradient points up on every branch, also beyond the end of
\pat{1}, where the worst-case work of fracture falls. We use the worst-case work of fracture for the
evaluation only and do not optimize it. Two remedies to the optimization, used together, raise
it. The enhanced gradient answers the moving force drops
(\cref{sec:remedies:term}), and the gradient memory answers the competing crack patterns
(\cref{sec:remedies:memory}).

A design is evaluated by its worst-case work of fracture, the lowest work of fracture over its
competing crack patterns. On the network we enumerate the patterns
(\cref{sec:bar:multiplicity}). Singh et~al.~\cite{singh2021material} used
the same device for delamination: they prescribed each crack path by assigning
tougher interfaces everywhere off it.

In 2D, the crack patterns of a design cannot be enumerated, since
they are not known a priori and the competing paths cannot be weakened
selectively. We instead sample the patterns: we solve the design with random
fields of material strength, adapting the random strength fields of
Zeng et~al.~\cite{zeng2025examining}, which build on the random-field model of
Hu et~al.~\cite{hu2020phasefield}.
In this model, the tensile strength is a homogeneous random
field with Gamma marginals, the nominal strength $\sts$ as its mean and a
squared-exponential correlation, and the compressive strength is scaled with
it. The \emph{sampled worst-case work of fracture} keeps the meaning of the worst-case
work of fracture, the work of fracture of the weakest pattern, with
the enumeration replaced by sampling: it is the lowest computed work of fracture
over $n$ realizations,
\begin{equation}
  \Wmin(\design)=\min_{r=1,\dots,n}\W(\design;\,\xi_r),
  \label{eq:worst}
\end{equation}
where $\xi_r$ identifies realization $r$. We take $n=100$, a coefficient of
variation $\mathrm{CoV}=0.03$ and a correlation length
$\ell_{\text{corr}}=\SI{1.8}{mm}$. With this coefficient of variation, the
tensile strength at any point lies within \SI{6}{\percent} of its nominal value with
probability 0.95, and the correlation length, $12\lscale$, keeps the strength nearly uniform
across one crack band \cite{wu2023phasefielda}.

The fields are a probe that selects among the crack
patterns that the design already has. They are not calibrated to the scatter of a real material, and $\mathrm{CoV}$, $\ell_{\text{corr}}$ and $n$ were not varied; $\Wmin$ depends on all three, and a design with more sites near the strength surface may lose more of its work of fracture as the scatter grows. As the lowest work of fracture over a finite
sample, $\Wmin$ is an empirical low quantile of the work of fracture under this field model. The sampling may miss
a pattern, and a pattern that few fields select can be absent from one set of 100 fields and present in another, so $\Wmin$ is not a bound, and we report the median beside it. $\Wmin$ also includes the variation of the work of fracture within one pattern: on the MAGE corbel the three lowest fields take the most frequent pattern (\cref{sec:results:corbel}). A bootstrap interval is not valid for a sample minimum, and we give none. The fields are held
out: they are drawn once, are the same for every design of a benchmark, and
never enter the optimization (\cref{app:fields}).

Optimizing $\Wmin$ itself would make the gradient follow whichever sampled
field is lowest at the current design. A statistic of the work of fracture over several
fields, such as those that Li et~al.~\cite{li2027topology} maximize, costs one forward
and one adjoint solve per field at every iteration, and its gradient has a
further difficulty that more samples do not remove (\cref{rem:sampled-gradient}).
We therefore optimize with the work of fracture of one solve per iteration and evaluate
the sampled worst-case work of fracture on the final designs only.

\begin{remark}[Gradient of a statistic over strength fields]
\label{rem:sampled-gradient}
Every objective of the form $\mathbb E_\xi[\phi(\W)]$, the expectation of a
function $\phi$ of the work of fracture over the strength fields $\xi$, has a gradient
that the average of the sampled gradients estimates only in part.
Let $A_p(\design)$ be the set of fields that select crack pattern $p$ at the
design $\design$, and $\phi_p$ the value of $\phi(\W)$ on pattern $p$. Then
\begin{equation}
  \mathbb E_\xi[\phi(\W)](\design)=\sum_p \int_{A_p(\design)}\phi_p(\design;\xi)\,\mathrm dP(\xi),
  \qquad
  \frac{\mathrm d\,\mathbb E_\xi[\phi(\W)]}{\mathrm d\design}
  =\sum_p \int_{A_p}\frac{\partial\phi_p}{\partial\design}\,\mathrm dP
  +\sum_{p<q}\int_{\Gamma_{pq}}\big[\phi_p-\phi_q\big]\,V_n\,\mathrm d\sigma ,
  \label{eq:expected-work}
\end{equation}
where $\Gamma_{pq}$ is the boundary between $A_p$ and $A_q$ in the space of
fields, $V_n$ the velocity with which a change of the design moves this boundary along its normal, counted positive into $A_q$, and $\mathrm d\sigma$ the surface measure on the boundary weighted by the density of the fields. Averaging the gradients of the sampled solves estimates the
first sum only, because each gradient is taken on the pattern that its solve
returned. The second sum is the jump of $\phi$ across a pattern boundary times
the motion of that boundary: through it the design shifts fields from one crack
pattern to another. It arises from the jumps of $\W(\design;\xi)$ between
patterns and not from the sampling variance, so the average remains biased
however many fields are drawn. If $\phi$ is constant within each pattern, the
second sum reduces to $\sum_p\bar\phi_p\,\mathrm d\pi_p/\mathrm d\design$, with
$\pi_p$ the probability of pattern $p$. Score-function estimators provide such a term from values alone, by differentiating a probability density rather than the response, but they require a density that depends on the design. The density of the strength fields does not, so for this objective they are available only after a random perturbation of the design itself, which defines a smoothed objective, as in Singh et~al.~\cite{singh2023robust}, who apply one to a nearest-neighbour
surrogate of the delamination response, smoothed over Gaussian perturbations
of at most 12 design variables. Each sampled gradient, finally, is an adjoint
gradient and also omits the critical-displacement term of \cref{eq:lp-term},
so the average is biased a second time.
\end{remark}

\begin{figure}[tbp]
\centering
\includegraphics{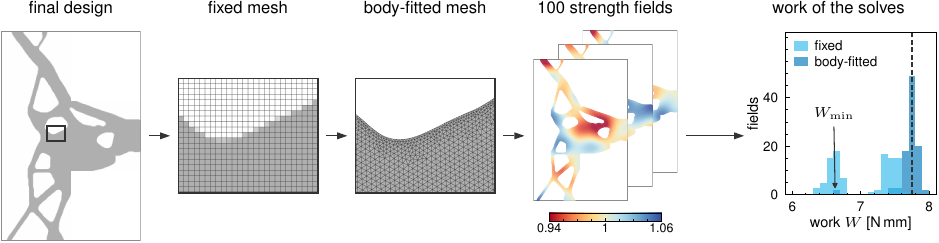}
\caption{A final design is evaluated on a body-fitted mesh under $n=100$
held-out strength fields, and its sampled worst-case work of fracture $\Wmin$ is the lowest
work of fracture of these solves. The plain-adjoint design of the corbel
(\cref{sec:results:corbel}); box: the region of the two meshes. On the fixed
mesh the boundary is a staircase of elements, shaded by their projected
density; the body-fitted mesh follows the contour $\designp=0.5$ and carries
only the solid material. The strength fields give the local tensile strength
relative to its nominal value $\sts$; three are drawn, and the one in front
returns the lowest work of fracture. The histogram collects the work of fracture of the solves that
converge on each mesh; dashed: uniform strength on the body-fitted mesh. The mesh changes how often each crack pattern occurs:
about half of the fields return the lower work of fracture on the fixed mesh and two on the
body-fitted mesh, where they set $\Wmin$ below the work of fracture of uniform strength.}
\label{fig:evaluation}
\end{figure}

The ersatz material and the grey elements of the density representation also
change the computed work of fracture, independently of the strength fields.
Sigmund~\cite{sigmund2022benchmarking} recommends the evaluation of optimized designs
on a body-fitted mesh as best practice, and
da Silva et~al.~\cite{dasilva2019stressconstrained} verify their stress-constrained designs
in this way, by comparing the maximum stress on the fixed mesh with that on a
body-fitted mesh. Their case is close to ours, since a stress constraint and
crack nucleation from the bulk both depend on the stress along the boundary of the
design, where the fixed mesh is least accurate. We therefore evaluate every
final design on a
body-fitted mesh of the contour $\designp=0.5$ with the solid material, both
with uniform strength and with each strength field (\cref{fig:evaluation}). Because the mesh is among the
numerical factors that select between competing crack patterns
\cite{gerasimov2020stochastic}, the body-fitted mesh can also change
which patterns the strength fields return and how often each of them
occurs. It differs from the fixed mesh in three respects at once: it has no staircase, it has no elements of intermediate density, and its elements at the boundary are half as large (\cref{app:fields}), which also changes the coefficient $\delta$ of the driving force there (\cref{app:solver:model}). We refined neither mesh, so neither is shown to be converged.

\subsection{Strength fields}
\label{app:fields}

We adapt the random strength fields that Zeng et~al.~\cite{zeng2025examining} used to
perturb crack nucleation in the same phase-field theory, which build on the
random-field model of Hu et~al.~\cite{hu2020phasefield}. The tensile strength
is a homogeneous random field with Gamma marginals, obtained by a pointwise
transformation of a latent Gaussian field \cite{hu2020phasefield,guilleminot2020modeling}. The latent
field $\Xi(\mathbf X)$ is centred, of unit variance, and has the
squared-exponential covariance
\begin{equation}
  C(\mathbf X,\mathbf X')=\exp\!\big(-\|\mathbf X-\mathbf X'\|^2/\ell_{\text{corr}}^2\big),
  \label{eq:covariance}
\end{equation}
under which it is mean-square differentiable; its realizations are therefore
smooth. It is sampled from its Karhunen--Lo\`eve expansion truncated at
$n_{\text{KL}}$ terms,
\begin{equation}
  \Xi_r(\mathbf X)=\sum_{m=1}^{n_{\text{KL}}}\sqrt{\lambda_m}\,\xi_{r,m}\,\varphi_m(\mathbf X),
  \label{eq:kl}
\end{equation}
where $(\lambda_m,\varphi_m)$ are the leading eigenpairs of the covariance
operator, and the coefficients $\xi_{r,m}$, collected in $\xi_r$, are
independent standard Gaussian variables. These coefficients identify the
realization.
The tensile strength of realization $r$ is
\begin{equation}
  \sts^{(r)}(\mathbf X)=F_\Gamma^{-1}\big(\Phi(\Xi_r(\mathbf X))\big),
  \label{eq:gamma_field}
\end{equation}
where $\Phi$ is the standard Gaussian distribution function and $F_\Gamma$ the
distribution function of the Gamma law with shape $1/\mathrm{CoV}^2$ and scale
$\sts\,\mathrm{CoV}^2$. At every point, $\sts^{(r)}$ therefore has the mean
$\sts$, the nominal strength, and the coefficient of variation
$\mathrm{CoV}$. The Gamma law follows from the principle of maximum entropy for a
positive quantity of prescribed mean whose logarithm has a finite mean. This
constraint ensures that the strength and its inverse have finite
variance \cite{hu2020phasefield,guilleminot2020modeling}. The compressive strength is scaled with the
tensile strength, $\scs^{(r)}=(\scs/\sts)\,\sts^{(r)}$, as
Zeng et~al.~\cite{zeng2025examining} do to complete the strength surface. The ratio of
the two strengths, and hence the shape of the Drucker--Prager surface, is the same
at every point, and the coefficient of variation is that of the tensile
strength. The elastic constants and $\Gc$ keep their nominal values.

We approximate the eigenpairs on the rectangle $[0,L_1]\times[0,L_2]$ that bounds
each domain by products of cosine modes,
$\varphi_m\propto\cos(k_m\pi X_1/L_1)\cos(l_m\pi X_2/L_2)$. The eigenvalues
$\lambda_m=\exp\!\big[-\tfrac{1}{4}\pi^2\ell_{\text{corr}}^2(k_m^2/L_1^2+l_m^2/L_2^2)\big]$
are given by the spectral density of \cref{eq:covariance} at the wavenumbers of
the modes, and we retain the $n_{\text{KL}}=110$ modes of largest eigenvalue. The truncated expansion is scaled so that the variance of $\Xi_r$,
averaged over the elements, is one; we do not report the fraction of the variance that the truncation retains before this scaling. We evaluate each realization at the
element centroids; the strength is thus constant within an element. The
body-fitted meshes evaluate the same expansion with the same scaling. The
fixed mesh and the body-fitted mesh therefore carry the same realization. We
draw the coefficient vectors $\xi_1,\dots,\xi_n$ once, from a fixed seed, and
use the same vectors for every design of a benchmark. Designs are thus compared
on identical fields.

The parameters of the fields, $\mathrm{CoV}=0.03$,
$\ell_{\text{corr}}=\SI{1.8}{mm}$ and $n=100$, are those of
\cref{sec:remedies:worst}. The body-fitted mesh of a design consists of linear
triangles, generated by Gmsh on the contour $\designp=0.5$, of size $\lscale/6$
on the boundary, growing to the size $\lscale/3$ of the fixed mesh within
$4\lscale/3$ of it. The area of the mesh differs from that enclosed by the
contour by less than \SI{0.2}{\percent}. We solve each field up to the same
$\umax$ as during the optimization, with the settings of \cref{app:solver}. A
solve with an increment that does not converge is excluded from $\Wmin$
(\cref{app:solver:forward}).

\section{The enhanced gradient}
\label{sec:remedies:term}

The adjoint gradient misses one part of the derivative of the work of fracture, the part through which the design affects when the force drops occur. This part
can be added at little cost. Under continuous
loading, the two effects of a change of the design can be separated exactly.
The design changes the force at every displacement along each piece of the
equilibrium path, and it moves the critical displacements $u_{\text{c},m}$ that
separate the pieces. Splitting \cref{eq:work_cont} at the critical
displacements and applying the Leibniz rule gives
\begin{equation}
  \frac{\mathrm{d}\Wc}{\mathrm{d}\design}
  =\underbrace{\int_0^{\umax}\frac{\partial F}{\partial\design}\,\mathrm{d}u}_{\text{fixed-path term}}
  +\underbrace{\sum_m\Delta F_m\,\frac{\mathrm{d}u_{\text{c},m}}{\mathrm{d}\design}}_{\text{critical-displacement term}} ,
  \label{eq:lp-term}
\end{equation}
since each moving limit of integration contributes the force just before the
drop minus the force just after it, which is the force drop $\Delta F_m$. This is the event-time sensitivity of a piecewise-smooth path, known from the sensitivity analysis of hybrid discrete/continuous systems \cite{galan1999parametric}. What is new here is the estimate of $\mathrm{d}u_{\text{c},m}/\mathrm{d}\design$ described below. It does not require locating the drop exactly, uses the convergence rate of the staggered iteration, and is carried by the existing backward sweep. The
fixed-path term is the change of the force with every force drop held where it
is. The critical-displacement term consists of one contribution per force drop, the drop
times the rate at which its critical displacement moves with the design. This
rate is the sensitivity of a limit point, known from buckling optimization
\cite{wu1988design}, with a
displacement in place of a load; we call it the critical-displacement gradient.

In the computed work of fracture, the critical-displacement term appears only as the falls of the
sawtooth of \cref{sec:bar:movingdrop}. The adjoint gradient, the
exact derivative of $\W$ between two falls, approximates the fixed-path term
alone. With the critical-displacement term added, the gradient approximates
the derivative of $\Wc$, the work of fracture to which $\W$ converges as the increments
are refined. It is this derivative that predicts the change of the work of fracture over a design step that moves the force drops by more than one increment, up to one tooth of the sawtooth per drop. The term
corrects the slope within a branch. It does not account for a jump
(\cref{sec:bar}), at which no derivative exists.

\begin{figure}[tbp]
\centering
\begin{subfigure}[t]{62.4mm}\centering
\caption{}
\label{fig:uc_estimate:fit}
\includegraphics{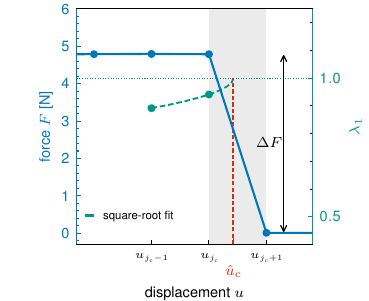}
\end{subfigure}\hspace{8mm}
\begin{subfigure}[t]{62.4mm}\centering
\caption{}
\label{fig:uc_estimate:scan}
\includegraphics{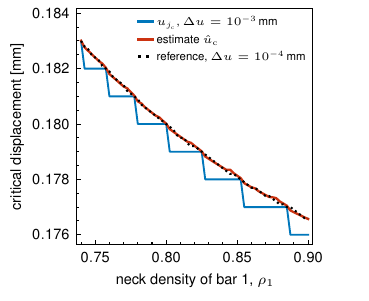}
\end{subfigure}
\caption{The estimate of the critical displacement moves smoothly with the
design, whereas the computed force drop moves in steps of one increment. Force
drop of bar \barno{4} on \pat{234}. \textbf{(a)} At the reference design
$\rho_1^*=0.84$: the computed force at $\Delta u=\SI{0.001}{mm}$, which falls by
$\Delta F$ within the increment from $u_{\jc}$ to $u_{\jc+1}$ (shaded), and, on
the right axis, the eigenvalue $\lambda_1$ of the critical mode at the last two
converged increments before the drop, with the square-root fit
through them (\cref{eq:uc-estimate}), which reaches $\lambda_1=1$ at the estimate
$\hat u_{\text{c}}$ (dashed). \textbf{(b)} Over the 65 designs of the scan of
\cref{fig:bar_drop}: the last increment before the drop, $u_{\jc}$ (blue), the
estimate $\hat u_{\text{c}}$ (red), and a reference for $\uc$ (dotted), the last
increment before the drop at a ten times finer increment. The estimate follows
the reference from the two increments before the drop alone, whereas $u_{\jc}$
lags it by up to one increment.}
\label{fig:uc_estimate}
\end{figure}

To add the critical-displacement term, each force drop of the computed history
needs its height $\Delta F_m$ and its critical-displacement gradient. The
forward solve provides the height but not the gradient, since the solver
passes the limit point within one increment and never visits it. We therefore estimate the
critical displacement from the last two converged increments before the drop,
at $u_{\jc-1}$ and $u_{\jc}$, and differentiate the estimate $\hat
u_{\text{c},m}$, as Lindgaard and Lund~\cite{lindgaard2010nonlineara} do for the critical load of
a buckling problem. The estimate extrapolates to one the largest eigenvalue
$\lambda_1$ of the matrix by which one staggered iteration
multiplies an error of the phase field. This eigenvalue governs the
convergence of staggered schemes \cite{zhao2025staggered}, and it reaches one
exactly at the limit point, where the coupled tangent becomes singular
(\cref{app:term:idea}). The derivative of the estimate is carried to the
design by the same backward sweep that computes the adjoint gradient,
and no forward solve is repeated. This derivative requires second directional
derivatives of the residuals, which we take by automatic differentiation of the
residual routines, without assembling a derivative of the tangent
(\cref{app:term:estimate}). The estimate varies smoothly with the design
even when the force drop moves from one increment to the next
(\cref{fig:uc_estimate}). Each drop receives a weight $w_m\in[0,1]$ that
vanishes where the increments do not resolve its limit point. Such a drop
then contributes nothing rather than a wrong rate (\cref{app:term:weight}).

The critical-displacement gradient is never formed explicitly; the optimizer
differentiates
\begin{equation}
  \Waug=\W+\sum_m \operatorname{sg}\big(w_m\,\Delta F_m\big)\,
  \big(\hat u_{\text{c},m}-\operatorname{sg}(\hat u_{\text{c},m})\big),
  \label{eq:W-augmented}
\end{equation}
where $\operatorname{sg}$ returns its argument with zero derivative. The added
terms vanish, and $\Waug$ has the value of $\W$. Its
gradient, which we call the \emph{enhanced gradient}, is the adjoint
gradient plus an estimate of the critical-displacement term.

On the network, the enhanced gradient has the sign of the trend of the
work of fracture at 61 of the 65 designs of the scan of \cref{sec:bar:movingdrop}
on \pat{234} and at every design of similar scans on \pat{34} and \pat{1}.
The adjoint gradient has this sign at 2 of the 65 designs on
\pat{234} and at none on \pat{34}. The median of the enhanced gradient
falls short of the slope of the trend, $-0.045$ against $-0.098$ on \pat{234}; the trend, a least-squares line, is a proxy for $\mathrm{d}\Wc/\mathrm{d}\design$ over the scan. The
estimate follows the motion of the largest drop, that of bar 4, to within a
tenth (\cref{fig:uc_estimate:scan}), but hardly that of the two smaller
drops. We attribute this to its assumption of a limit point resolved by at
least two increments (\cref{app:term:network}). The enhanced
gradient is therefore a correction of the adjoint gradient and not the
exact derivative of the work of fracture $\Wc$ under continuous loading. The optimizer thus evaluates $\W$, a sawtooth, and receives an estimate of the gradient of $\Wc$. In 2D, we show its effect through the motion of the force drops of the runs
(\cref{sec:results:perforated,sec:results:ablation}).

\label{app:term}

\subsection{Derivative of the work of fracture}
\label{app:term:leibniz}

Let the equilibrium path under continuous loading have $n_{\text{d}}$ force drops, at the
critical displacements $0<u_{\text{c},1}<\dots<u_{\text{c},n_{\text{d}}}<\umax$, and
write $u_{\text{c},0}=0$ and $u_{\text{c},n_{\text{d}}+1}=\umax$. Between two
consecutive critical displacements the path is smooth, and the force
$F(u)=F^{(m)}(u;\design)$ for $u_{\text{c},m-1}<u<u_{\text{c},m}$ is a
differentiable function of the displacement and the design. The work of fracture
\cref{eq:work_cont} is then the sum of the integrals over the pieces,
\begin{equation}
  \Wc=\sum_{m=1}^{n_{\text{d}}+1}\int_{u_{\text{c},m-1}}^{u_{\text{c},m}}F^{(m)}(u;\design)\,\mathrm{d}u .
  \label{eq:work-pieces}
\end{equation}
The lower limit of the first piece and the upper limit of the last do not
depend on the design. Every other limit is shared by two pieces, and the
Leibniz rule gives
\begin{equation}
  \frac{\mathrm{d}\Wc}{\mathrm{d}\design}
  =\int_0^{\umax}\frac{\partial F}{\partial\design}\,\mathrm{d}u
  +\sum_{m=1}^{n_{\text{d}}}\Big[F^{(m)}(u_{\text{c},m};\design)-F^{(m+1)}(u_{\text{c},m};\design)\Big]
  \frac{\mathrm{d}u_{\text{c},m}}{\mathrm{d}\design},
  \label{eq:leibniz}
\end{equation}
which is \cref{eq:lp-term} with the force drop
$\Delta F_m=F^{(m)}(u_{\text{c},m})-F^{(m+1)}(u_{\text{c},m})>0$, each piece
evaluated at its end.

\Cref{eq:leibniz} treats the force on the piece after a drop as a function of
the displacement and the design alone. Under displacement control, however,
the state after the snap is reached from the state at the limit point. This
state can therefore depend on the displacement $u_{\text{c},m}$ at which the snap
occurs, as when a crack arrests at a length set by the energy released. The
force on all later pieces then also depends on $u_{\text{c},m}$, and the
Leibniz rule adds to the contribution of drop $m$ the term
$\int_{u_{\text{c},m}}^{\umax}(\partial F/\partial u_{\text{c},m})\,\mathrm{d}u\;
\mathrm{d}u_{\text{c},m}/\mathrm{d}\design$. This term vanishes when the drop
ends in the complete failure of a member, and we neglect it throughout.

\subsection{Computed work of fracture and the adjoint gradient}
\label{app:term:sawtooth}

The following expansion shows that the derivative of the computed work of fracture misses
the critical-displacement term at every increment size. For drop $m$,
let $\jc$ be the last increment before $u_{\text{c},m}$ and
$\gamma_m=(u_{\text{c},m}-u_{\jc})/\Delta u\in(0,1]$ the position of the
critical displacement within the increment that follows. The trapezoid of
\cref{eq:work} over this increment combines $F_{\jc}=F^{(m)}(u_{\jc})$ with
$F_{\jc+1}=F^{(m+1)}(u_{\jc+1})$. In contrast, $\Wc$ integrates $F^{(m)}$ up to
$u_{\text{c},m}$ and $F^{(m+1)}$ beyond it. Expanding both pieces about
$u_{\text{c},m}$ shows that the trapezoid exceeds the integral by
$\Delta F_m\,\Delta u\,(\tfrac12-\gamma_m)+O(\Delta u^2)$. On the remaining
increments the trapezoidal rule integrates a smooth piece, with an error of
$O(\Delta u^3)$ per increment. Hence
\begin{equation}
  \W=\Wc+\Delta u\sum_{m=1}^{n_{\text{d}}}\Delta F_m\Big(\frac12-\gamma_m\Big)+O(\Delta u^2).
  \label{eq:sawtooth}
\end{equation}
The second term is the sawtooth of \cref{sec:bar:movingdrop}. It is bounded
by $\tfrac12\Delta u\sum_m\Delta F_m$. Each time a critical displacement
passes an increment, $\gamma_m$ switches between $0$ and $1$, and the term changes by
$\Delta F_m\,\Delta u$.

As long as no force drop changes its increment, $u_{\jc}$ is fixed and
$\mathrm{d}\gamma_m/\mathrm{d}\design=(\mathrm{d}u_{\text{c},m}/\mathrm{d}\design)/\Delta u$.
Differentiating \cref{eq:sawtooth} and inserting \cref{eq:leibniz} then
gives
\begin{equation}
  g=\frac{\mathrm{d}\W}{\mathrm{d}\design}
  =\frac{\mathrm{d}\Wc}{\mathrm{d}\design}
   -\sum_{m=1}^{n_{\text{d}}}\Delta F_m\,\frac{\mathrm{d}u_{\text{c},m}}{\mathrm{d}\design}+O(\Delta u)
  =\int_0^{\umax}\frac{\partial F}{\partial\design}\,\mathrm{d}u+O(\Delta u),
  \label{eq:sawtooth-gradient}
\end{equation}
where the remainder collects the derivative of the drop heights times
$\Delta u\,(\tfrac12-\gamma_m)$ and the derivative of the quadrature error. As
the increment is refined, the adjoint gradient thus converges to the
fixed-path term, not to the derivative of $\Wc$. The same bias is known for gradients taken through time-stepped simulations with discontinuities \cite{suh2022differentiable}. The motion of a drop enters
$\W$ only through the term $-\Delta F_m\,\Delta u\,\gamma_m$, and the
derivative of this term cancels the critical-displacement term. The enhanced
gradient adds the critical-displacement term back. It therefore approximates
the slope of the envelope of the sawtooth, $\mathrm{d}\Wc/\mathrm{d}\design$, rather than the slope of a tooth.

\subsection{Force drops in the computed history}
\label{app:term:drops}

A force drop in the computed history is a run of consecutive increments over
which the force decreases, from a peak to where it stops decreasing, by more
than a threshold $\Delta F_{\text{min}}$ in total. The threshold is \SI{0.1}{N}
on the network and \SI{1}{N} in the 2D benchmarks, in each case at
most about a tenth of the peak force. Within the run, a \emph{snap} is a single increment over which the
force decreases by more than $\Delta F_{\text{min}}$. The peak of the force is
not the limit point: under displacement control, the path can soften stably
past the peak, by less than $\Delta F_{\text{min}}$ per increment, until the
solution leaves the upper part of the path. The limit point lies in the first
snap, between its first increment $\jc$ and the next, $\jc+1$. Increment $\jc$
is the last converged state on the upper part of the path, and $\jc+1$ is the
first past the limit point. Hence $u_{\jc}<\uc\le u_{\jc+1}$, as in
\cref{sec:bar:movingdrop}. Later snaps of the same run lie on pieces of the
path shorter than one increment. These pieces offer no two converged increments
to extrapolate from, and their snaps move with the first snap. A run in which the force falls by more than $\Delta F_{\text{min}}$ in
total but by less in every increment is rated at its steepest increment. The
height of the drop is the decrease from $F_{\jc}$ to the end of the run; it
leaves out the stable softening before the snap. This height is the computed
counterpart of the force drop $\Delta F_m$ of \cref{eq:lp-term}, and we use
the same symbol for both.

A run of falling force that starts within one increment of the end of the
previous run is the next failure of a cascade, triggered by the load that the
first crack sheds. Its last state before the fall already lies on the piece
after the previous drop. This leaves no earlier converged increment on the same
piece. Such a run therefore receives no estimate of its own, and its height is
added to that of the drop it follows. The estimate below uses the
increments $\jc-1$ and $\jc$, so a drop with $\jc<2$ is not rated. At most the
first four drops of a history are rated.

\subsection{Critical eigenvalue and the estimate}
\label{app:term:idea}

The classical formula for
the design derivative of a limit point evaluates a null vector of the tangent
stiffness at the limit point. The computation never visits this point: the
solver passes it within one increment, and the force drop appears at the next one.
Path-following methods visit the limit point by controlling an arc length
instead of the displacement, and topology optimization of structures that snap
through uses them for this reason \cite{bruns2002numerical,lindgaard2013compliance}.
We retain displacement control with fixed increments
(\cref{sec:model:forward}) for two reasons. Path following adds to the cost of
every forward solve. Fixed increments also make the adjoint simple to compute:
the prescribed displacement of every increment does not depend on the
design, and the backward sweep needs no derivative of a load parameter. We therefore estimate the critical displacement from the converged increments
before the drop and differentiate the estimate, as Lindgaard and Lund~\cite{lindgaard2010nonlineara} do for the critical load of a buckling problem. The
estimate extrapolates a scalar that the computation can evaluate at every
converged increment and that reaches one exactly at the limit point.

For a single drop we omit the index $m$.

The scalar we extrapolate measures how close the coupled tangent is to
singular. At a converged state with the active set of the irreversibility
bound fixed, the tangent of the equilibrium and phase-field equations has the
blocks $\Kuu$, $\Kuv$, $\Kvu$ and $\Kvv$, with the phase-field blocks
restricted to the nodes off the bound. Since both diagonal blocks are
invertible, the tangent is singular exactly where its Schur complement is.
Factoring $\Kvv$ out of the Schur complement gives
\begin{equation}
  \Kvv-\Kvu\Kuu^{-1}\Kuv=\Kvv\,(I-M),
  \qquad
  M=\Kvv^{-1}\Kvu\,\Kuu^{-1}\Kuv .
  \label{eq:staggered-matrix}
\end{equation}
The limit point is therefore where the largest eigenvalue $\lambda_1$ of $M$
reaches one. The matrix $M$ also describes how an error of the solution evolves
in the computation. One staggered iteration solves for the
displacement at fixed phase field and then for the phase field at fixed
displacement, and it multiplies an error of the nodal phase field by $M$.
Zhao et~al.~\cite{zhao2025staggered} accordingly identify $\lambda_1$ as the rate that governs the
convergence of staggered schemes. As $\lambda_1$ approaches one, an error along
its eigenvector is barely reduced by a staggered iteration, and at the limit point it is not
reduced at all. We call this eigenvector at increment $\jc$ the
\emph{critical mode}.

Near a limit point, $1-\lambda_1$ vanishes like $\sqrt{\uc-u}$ \cite{bazant2010stability}, and $(1-\lambda_1)^2$
decreases linearly with the displacement. The last two converged increments
before the drop, $\jc$ and $\jc-1$, therefore give the estimate
\begin{equation}
  \hat u_{\text{c}}=u_{\jc}+\frac{(1-\lambda_1)^2}{a},
  \qquad
  a=\frac{(1-\lambda_1^-)^2-(1-\lambda_1)^2}{\Delta u},
  \label{eq:uc-estimate}
\end{equation}
where $\lambda_1$ is the eigenvalue of the critical mode at $\jc$ and
$\lambda_1^-$ its eigenvalue at $\jc-1$, identified by the overlap of the
eigenvectors, and $a>0$ is the rate at which $(1-\lambda_1)^2$ decreases per
unit displacement. We differentiate \cref{eq:uc-estimate} with $a$ held
fixed,
\begin{equation}
  \frac{\mathrm{d}\hat u_{\text{c}}}{\mathrm{d}\design}\approx
  -\frac{2\,(1-\lambda_1)}{a}\,\frac{\mathrm{d}\lambda_1}{\mathrm{d}\design},
  \label{eq:uc-gradient}
\end{equation}
an approximation whose error is bounded by
$\Delta u\,|\mathrm{d}\ln a/\mathrm{d}\design|$ (\cref{app:term:estimate}). The eigenvalue derivative
takes the standard form with the left and the right eigenvectors of $M$, both
computed by Arnoldi iterations at increment $\jc$. Its dependence on the
state of increment $\jc$ is carried to the design by the same backward sweep
that computes the adjoint gradient (\cref{app:term:estimate}).
The forward solve is not repeated, and the estimate uses no state beyond the
two converged increments before the drop.

\subsection{Critical mode}
\label{app:term:mode}

At increment $\jc$, we take the converged state, the bound $\vv_{\jc-1}$ and
the inactive set $\mathcal{I}$ of \cref{eq:pdas-residual}. The matrix $M$ of
\cref{eq:staggered-matrix} acts on the phase-field values of $\mathcal{I}$, with the
blocks of \cref{eq:adjoint-system} restricted to these rows. We
extract the critical mode from $M$ rather than from the coupled tangent,
although both become singular at the limit point. In broken material, the
degradation function has a vanishing derivative, and the coupling blocks
$\Kuv$ and $\Kvu$ vanish there. The residual stiffness, however, leaves
$\Kuu$ nearly singular. The smallest eigenvalues of the coupled tangent
therefore belong to displacement modes of the broken material, which carry no
coupling. These eigenvalues crowd the end of the spectrum where the critical mode is
sought. In $M$ the same modes are multiplied by the vanishing coupling and
have eigenvalues near zero, far from the critical one. Before the drops in a
preliminary optimization of the corbel, $\lambda_1$ was \numlist{0.895;0.975;0.985} at three designs, and
$1-\lambda_2$ was
\numlist{1.9;6.0;12.5} times $1-\lambda_1$.

Since $M$ involves the inverses of $\Kuu$ and $\Kvv$, it is never assembled.
Each application of $M$ or $M^\top$ costs one solve with $\Kuu$ and one with
$\Kvv$, both symmetric on the free rows. We compute the leading
eigenpairs by 40 Arnoldi steps with modified Gram--Schmidt
orthogonalization and one reorthogonalization. The Ritz values of largest
real part give $\lambda_1$ and $\lambda_2$. The run on $M^\top$ gives the
left eigenvector $\mathbf{y}$, with $\mathbf{y}^\top M=\lambda_1\mathbf{y}^\top$, and a
second run on $M$ the right eigenvector $\mathbf{r}_v$, with
$M\mathbf{r}_v=\lambda_1\mathbf{r}_v$. The two vectors differ because $M$ is not
symmetric. The eigenvalue $\lambda_1^-$ at increment $\jc-1$ is computed in the
same way, at the converged state of that increment with the bound
$\vv_{\jc-2}$. It is the Ritz value, among the four of largest real part,
whose vector has the largest absolute cosine with $\mathbf{y}$. The overlap,
not the size, selects it because the largest eigenvalue at $\jc-1$ can belong to another mode, such as one that
decays after an earlier drop.

\subsection{Estimate of the critical displacement and its derivative}
\label{app:term:estimate}

\paragraph{Square-root law} Since $I-M=\Kvv^{-1}(\Kvv-\Kvu\Kuu^{-1}\Kuv)$,
the quantity $1-\lambda_1$ is the eigenvalue of the Schur complement relative
to $\Kvv$ that vanishes at the limit point. At a fold, the state along the
path behaves like
$\mathbf{x}(u)=\mathbf{x}_{\text{c}}-b\,\boldsymbol{\varphi}\sqrt{\uc-u}+O(\uc-u)$,
with $\boldsymbol{\varphi}$ the null vector of the tangent at the limit point.
The vanishing eigenvalue is a smooth function of the state whose derivative
along $\boldsymbol{\varphi}$ is generically nonzero. Hence
$1-\lambda_1=b'\sqrt{\uc-u}+O(\uc-u)$ and
\begin{equation}
  (1-\lambda_1)^2=a\,(\uc-u)+O\big((\uc-u)^{3/2}\big),
  \qquad a=b'^2 .
  \label{eq:sqrt-law}
\end{equation}
The secant through increments $\jc$ and $\jc-1$, which lie at distances
$\gamma\Delta u$ and $(1+\gamma)\Delta u$ from the limit point, determines $a$
up to $O(\Delta u^{1/2})$. The estimate \cref{eq:uc-estimate} then lies
within $O(\Delta u^{3/2})$ of $\uc$.

\paragraph{Rate} At the fixed displacement $u_{\jc}$, the state slides along
the path as the limit point moves with the design. By \cref{eq:sqrt-law},
\begin{equation}
  \frac{\mathrm{d}(1-\lambda_1)}{\mathrm{d}\design}
  =\frac{b'}{2\sqrt{\uc-u_{\jc}}}\,\frac{\mathrm{d}\uc}{\mathrm{d}\design}+O(1),
  \label{eq:lambda-slide}
\end{equation}
which grows without bound as the increment approaches the limit point.
Inserted in \cref{eq:uc-gradient}, the factor $1-\lambda_1=b'\sqrt{\uc-u_{\jc}}$
cancels this singularity, and with $a=b'^2$
\begin{equation}
  -\frac{2\,(1-\lambda_1)}{a}\,\frac{\mathrm{d}\lambda_1}{\mathrm{d}\design}
  =\frac{\mathrm{d}\uc}{\mathrm{d}\design}+O\big(\Delta u^{1/2}\big).
  \label{eq:rate-consistency}
\end{equation}
The rate is therefore finite however close the last converged increment lies
to the limit point. It is the derivative that the implicit function
theorem gives for the root of the linearization of $(1-\lambda_1)^2$ about
$u_{\jc}$. Holding $a$ fixed in \cref{eq:uc-gradient} omits the term
$(\hat u_{\text{c}}-u_{\jc})\,\mathrm{d}\ln a/\mathrm{d}\design$ of the
derivative of the estimate. Where the estimate lies, as the limit point does,
within the increment after $u_{\jc}$, this term is bounded by
$\Delta u\,|\mathrm{d}\ln a/\mathrm{d}\design|$. Since $a$ is a difference quotient over one increment, its design derivative can grow as the increment shrinks; we expect the omitted term to vanish no faster than the error of \cref{eq:rate-consistency}, and we did not measure its rate. Including it would require the eigenvalue
derivative at increment $\jc-1$ as well.

\paragraph{Eigenvalue derivative} Differentiating
$\lambda_1=\mathbf{y}^\top M\mathbf{r}_v/\mathbf{y}^\top\mathbf{r}_v$ with the
eigenvectors held fixed, and expanding the derivative of $M$ through its four
blocks, gives
\begin{equation}
  \mathrm{d}\lambda_1=-\frac{\lambda_1\,\mathbf{l}^\top\,\mathrm{d}K\,\mathbf{r}
  +(1-\lambda_1)\,\mathbf{l}_u^\top\,\mathrm{d}\Kuv\,\mathbf{r}_v}
  {\mathbf{y}^\top\mathbf{r}_v},
  \qquad
  K=\begin{bmatrix}\Kuu&\Kuv\\ \Kvu&\Kvv\end{bmatrix},
  \label{eq:eigenvalue-derivative}
\end{equation}
with the extended vectors $\mathbf{r}=(\mathbf{r}_u,\mathbf{r}_v)$ and
$\mathbf{l}=(\mathbf{l}_u,\mathbf{l}_v)$, where
\begin{equation}
  \mathbf{r}_u=-\lambda_1^{-1}\Kuu^{-1}\Kuv\,\mathbf{r}_v,
  \qquad
  \mathbf{l}_v=\Kvv^{-\top}\mathbf{y},
  \qquad
  \mathbf{l}_u=-\Kuu^{-\top}\Kvu^\top\mathbf{l}_v .
  \label{eq:extended-vectors}
\end{equation}
The vector $\mathbf{r}_u$ is the displacement that one staggered iteration
attaches to the phase-field mode $\mathbf{r}_v$, and $\mathbf{l}$ is the
corresponding left vector. \Cref{eq:extended-vectors} costs three
further solves. Each product of the form $\mathbf{l}^\top\mathrm{d}K\,\mathbf{r}$ is
the differential of $\mathbf{l}^\top(\partial R/\partial\mathbf{x})\,\mathbf{r}$
with $\mathbf{l}$ and $\mathbf{r}$ fixed, that is, a second directional
derivative of the residuals. We take it by automatic differentiation of the
residual routines, without assembling a derivative of the tangent.

\paragraph{Dependence on the state} The differential in
\cref{eq:eigenvalue-derivative} is taken with respect to the design directly
and through the state of increment $\jc$, with the bound $\vv_{\jc-1}$ and the
active set held fixed, as in \cref{app:solver:adjoint}. The displacement
$\uu_{\jc}$ follows the phase field through equilibrium. Hence
$\mathrm{d}\uu_{\jc}=-\Kuu^{-1}\big(\Kuv\,\mathrm{d}\vv_{\jc}
+(\partial\Ru/\partial\designp)\,\mathrm{d}\designp\big)$. With
$\mathrm{d}\uu_{\jc}$ eliminated in this way, the total derivative
$\mathrm{d}\lambda_1$ splits into a part along $\mathrm{d}\vv_{\jc}$ and a
direct part along $\mathrm{d}\designp$. By \cref{eq:uc-gradient}, the added
term of drop $m$ in \cref{eq:W-augmented} has the derivative
$w_m\,\Delta F_m\,\mathrm{d}\hat u_{\text{c},m}
=-w_m\,\Delta F_m\,2(1-\lambda_1)\,a^{-1}\,\mathrm{d}\lambda_1$. Its part along
$\mathrm{d}\vv_{\jc}$ is added to the phase-field row of the right-hand side
of \cref{eq:adjoint-system} at increment $\jc$. The displacement row
receives nothing, since $\uu_{\jc}$ has been eliminated. Its direct part is
added to $\partial\W/\partial\designp$ in \cref{eq:pathwise-gradient}. The
backward sweep of \cref{app:solver:adjoint} then carries the phase-field
cotangent through the full computed history, together with the cotangents
of $\W$. The weight, the eigenvectors, $\lambda_1$ in the prefactor and $a$
are held fixed. The estimate thus needs no forward solve beyond the computed
history, and its derivative needs no backward sweep beyond the one that
computes the adjoint gradient.

\paragraph{Assumptions} The square-root law holds at a fold. Where two modes
reach one together, as at the failure of one of two identical members, the
critical mode is not separated from the next. The weight of
\cref{app:term:weight} then removes the critical-displacement term of that drop, and the other rated drops of the solve keep theirs; if every rated drop of a solve were tied, the gradient would be that of the run with the memory alone. At a bifurcation with a single
critical mode, $1-\lambda_1$ vanishes linearly rather than like a square
root, and the estimate is biased. We do not treat this case. The estimate
further assumes that $\lambda_1$ is real and simple, that the active set of
the irreversibility bound does not change between increments $\jc-1$ and
$\jc$, and that the state after the drop does not depend on where the drop
occurred, as when a member fails completely. A crack that arrests, as in the void of the MAGE Sandia design (\cref{sec:results:sandia}), violates this last assumption. With irreversibility, moreover, the loss of stability is governed by the second variation on the cone of admissible damage increments \cite{leonbaldelli2021numerical}, whereas the estimate uses the tangent with the active set fixed. The accuracy of the estimate was measured on the network only (\cref{app:term:network}). We did not record how often the leading eigenvalue was complex, the active set changed between the two increments, or a drop lost its term to a tie, and we did not examine whether several sites that reach the strength surface together in a two-dimensional design produce such a tie or quantify the effect of an arrested crack.

\subsection{Weight of a drop}
\label{app:term:weight}

Each drop receives the weight
\begin{equation}
  w=\operatorname{clip}\Big(\frac{\lambda_1-\lambda_2}{1-\lambda_1},\,0,\,1\Big)\,
  \operatorname{clip}\Big(2-\frac{\hat u_{\text{c}}-u_{\jc}}{\Delta u},\,0,\,1\Big),
  \label{eq:drop-weight}
\end{equation}
with $\lambda_2$ the second largest eigenvalue at increment $\jc$ and
$\operatorname{clip}(x,0,1)$ the value $x$ limited to $[0,1]$. The first
factor compares the gap between the two largest eigenvalues with the distance
of $\lambda_1$ from one. It vanishes when the critical mode is not separated from the next one; there the eigenvector, and with it
\cref{eq:eigenvalue-derivative}, is ill-conditioned. It reaches one when
$1-\lambda_2\ge2\,(1-\lambda_1)$. It thus judges a tie relative to the distance of the last converged increment from the fold, so the threshold depends on the increment, and a near-tie keeps part of the term. The second factor reflects that the force
drop appears in the increment after $u_{\jc}$; the estimate is therefore
expected within one increment of $u_{\jc}$. It equals one there, decreases
linearly beyond, and vanishes when the estimate lies more than two
increments beyond $u_{\jc}$. An estimate that far out means that $\lambda_1$
barely changed between the two increments and that $a$ is poorly determined. A drop further
receives $w=0$ when $\lambda_1<0.5$, where no limit point is within reach of
the extrapolation, or when $a\le0$, where $\lambda_1$ did not increase towards
the drop.

\subsection{The enhanced gradient on the network}
\label{app:term:network}

Beyond the scan of \pat{234} (\cref{sec:remedies:term}), the enhanced
gradient has the sign of the trend of the work of fracture at all 35 designs of
a scan of \pat{34} from $\rho_1=0.73$ to $0.90$ and at all 24 designs of
\pat{1} from $0.60$ to $0.715$. Its median falls short of the trend there as
well, $-0.061$ against $-0.102$ on \pat{34} and $1.57$ against $2.23$ on
\pat{1}. The critical-displacement
gradient of the drop of bar 4, which carries nine tenths of the force that
drops, is $-0.036$ against a motion of the drop of $-0.040$ per unit of
$\rho_1$ on \pat{234}, and $-0.035$ against $-0.042$ on \pat{34}. Most of the shortfall
comes from the two smaller drops of about \SI{0.5}{N}. The first is the break at
which the two competing patterns separate, a bifurcation rather than a limit point.
Its last converged state lies a hundredth of an increment from the
bifurcation, where the factor $1-\lambda_1$ of \cref{eq:uc-gradient} nearly
vanishes. Its critical-displacement gradient is $-0.005$ to $-0.010$ against a motion of
$-0.042$. The second, the break of bar 3 on \pat{234}, receives almost no
contribution either. We attribute both shortfalls to the estimate, which assumes a
limit point resolved by at least two increments before it.

\section{The gradient memory}
\label{sec:remedies:memory}

Each forward solve supplies the gradient of one crack pattern, whereas the
optimizer needs the gradients of every pattern that the current design can
fail with. Where the solve returns different patterns at consecutive designs,
as beyond the end of \pat{1} on the network (\cref{sec:bar:multiplicity}),
the plain adjoint takes each step for the pattern of the current design
alone. Under a volume constraint, such a step takes material from the regions
that the other patterns load. The work of fracture of a pattern can therefore fall on the
steps taken for the others (\cref{sec:results:corbel}).
Gradient sampling addresses this situation for objectives that are smooth
almost everywhere: it builds the step from gradients taken at several points
near the current iterate \cite{burke2005robust}. Berahas et~al.~\cite{berahas2026gradient}
extend it to gradients with bounded errors, including the error of returning
the gradient of a smooth piece adjacent to the one on which the point lies.
A solve of the fracture problem errs in this way, since it returns the
gradient of one of the patterns that coexist at nearby designs. The gradients
of the patterns returned at earlier designs have already been computed, and
the gradient memory uses them as the samples for as long as the design
remains close to where they were taken. It therefore adds no solve, and it
does not anticipate a pattern that no solve has yet returned. The analogy with gradient sampling is partial: the remembered gradients belong to different functions, one per crack pattern, the radius within which they are kept is not driven to zero, they are earlier iterates and not random draws, and no line search is made. The memory is a heuristic, and we give no convergence result for it.

The \emph{gradient memory} keeps one record per crack pattern $p$: the latest
iteration $i_p$ at which a forward solve returned $p$, its design
$\design^{[i_p]}$, and the gradient $g_p$ of $\W$ at that design. In runs
that use the enhanced gradient, $g_p$ is the enhanced gradient; otherwise it
is the adjoint gradient. An iteration $i$ proceeds in four steps (\cref{alg:remedies}).
(i)~The forward and adjoint solves at $\design^{[i]}$ return the work of fracture
$W^{[i]}$, its gradient and the crack set of the solve. (ii)~Every record
that has expired is removed. (iii)~The crack set is assigned to a pattern
$p$, known or new, and the record of $p$ is overwritten, so that $i_p=i$.
(iv)~MMA takes one step under one constraint per record (\cref{eq:memory}).

\begin{figure}[tbp]
\centering
\begin{subfigure}[t]{53.5mm}\centering
\caption{}
\label{fig:pattern_id:same}
\includegraphics{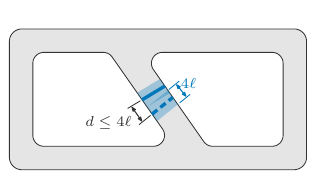}
\end{subfigure}\hspace{2.3mm}
\begin{subfigure}[t]{53.5mm}\centering
\caption{}
\label{fig:pattern_id:new}
\includegraphics{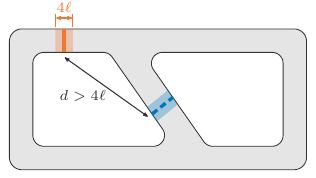}
\end{subfigure}\hspace{2.3mm}
\begin{subfigure}[t]{53.5mm}\centering
\caption{}
\label{fig:pattern_id:expiry}
\includegraphics{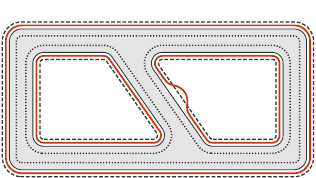}
\end{subfigure}\\[1mm]
\begin{minipage}[t]{109.3mm}\vspace{0pt}\centering
\includegraphics{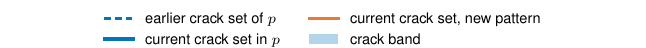}
\end{minipage}\hspace{2.3mm}
\begin{minipage}[t]{53.5mm}\vspace{0pt}\centering
\includegraphics{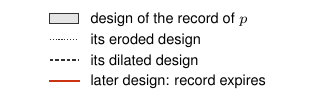}
\end{minipage}
\caption{The gradient memory identifies a pattern by where the structure
cracks, and keeps its record while the design stays between the eroded and the
dilated versions of the design at which the record was taken. Schematic
design; each crack set is drawn as its midline and its crack band, and $d$ is
the mean crack distance \eqref{eq:chamfer} between two crack sets. \textbf{(a)} A crack set within $4\lscale$ of
an earlier crack set of $p$ joins $p$. \textbf{(b)} A crack set farther than
$4\lscale$ from every earlier crack set starts a new pattern. \textbf{(c)}
The design at which the record of $p$ was taken, its eroded and dilated
versions, with the distance between them exaggerated, and a later design. A
later design that stays between the eroded and the dilated design keeps the
record, and one that leaves them, as this one does at the diagonal member,
expires it (\cref{eq:expiry}); the rule compares
projected densities element by element.}
\label{fig:pattern_id}
\end{figure}

Three rules, stated in full in \cref{app:memory}, govern the records
(\cref{fig:pattern_id}). A pattern is identified by where the structure cracks,
never by its work of fracture or its force drops. On the network, each neck fixes where
its bar can crack, so that the broken bars identify the pattern;
in 2D, a crack can form anywhere in the solid, and we locate it
from the phase field. The crack set of a solve consists of the elements of the
solid that the phase field marks as broken at the end of the history. A new crack set
joins a known pattern if its mean crack distance to any earlier crack set of
that pattern is at most one crack-band width, $4\lscale$; otherwise it starts
a new pattern. A record expires once the design leaves the manufacturing
tolerances of the design at which it was taken, the range between its eroded
and its dilated versions. These tolerances take the place of the sampling
radius of gradient sampling. All records are cleared when the projection
sharpness $\beta$ changes, since the remembered gradients belong to the
previous map from the design variables to the material. On the network, a
record expires once $\rho_1$ has moved by more than 0.05.

Let $\mathcal{P}$ be the set of patterns with an unexpired record, which
includes the pattern of the current solve, and let $\Delta\design$ be the
change of the design variables that MMA makes at iteration $i$, so that the
next design is $\design^{[i+1]}=\design^{[i]}+\Delta\design$. MMA chooses
$\Delta\design$ to maximize the smallest of the increases of work of fracture
$g_p\cdot\Delta\design$ that the remembered gradients predict, over
$p\in\mathcal{P}$, within the move limits and under the volume constraint. MMA solves this problem in its bound formulation
\cite{svanberg2002class},
\begin{equation}
  \max_{\Delta\design,\,z}\;z
  \quad\text{subject to}\quad
  \underbrace{W^{[i]}+g_p\cdot\Delta\design\ge z}_{\text{work-of-fracture constraint of }p}
  \quad\text{for all }p\in\mathcal{P},
  \qquad
  \frac{1}{|\Omega|}\int_\Omega\designp_{\text{dil}}\,\mathrm{d}\Omega\le V_{\text{max}} ,
  \label{eq:memory}
\end{equation}
in which $V_{\text{max}}$ is the target volume fraction and $\designp_{\text{dil}}$ is the dilated design of
$\design^{[i]}+\Delta\design$ (\cref{sec:model:to}). The work-of-fracture constraint of pattern $p$ requires the work of fracture that $g_p$ predicts for
$p$ after the step to be at least $z$. The auxiliary variable $z$ is a
common lower bound on these predictions that the maximization makes tight.
Every prediction starts from the current work of fracture $W^{[i]}$, although the current solve
returned only one of the patterns: the work of fracture of a remembered pattern at the
current design is unknown, and we do not extrapolate it from $\design^{[i_p]}$. A constant common to all predictions does not affect the step. With a single record, that of the current pattern, the problem is the update of the plain adjoint on the current gradient.

\Cref{eq:memory} therefore maximizes the smallest increase of work of fracture
predicted for the remembered patterns; it does not maximize their lowest
work of fracture, because that is not known. It is the common-ascent step of multiobjective optimization \cite{fliege2000steepest} with one objective per remembered pattern. A design at which it stops is stationary in the Pareto sense for the remembered gradients, which were taken at earlier designs, a weaker condition than stationarity of their lowest work of fracture, which involves only the patterns that attain it. MMA
replaces every work-of-fracture constraint by its convex approximation built from $W^{[i]}$ and $g_p$.
For every nonzero step, this approximation predicts a lower work of fracture than the linear
prediction, by an amount that grows with the step in every variable. Every step is taken,
without a line search, even when the computed work of fracture of the new design is
lower. The gradient memory adds no forward or adjoint solve; it stores one design
and one gradient per pattern and adds one work-of-fracture constraint per pattern to the MMA
subproblem.

The bound formulation itself is the standard treatment of the
lowest of several responses, most often of several eigenvalues
\cite{bendsoe1983variationala,olhoff1989multicriterion}.
There, the analysis of the current design supplies every response with its
gradient. In the gradient memory, the gradients of all patterns but the
current one come from earlier designs, as in adaptive gradient sampling
\cite{curtis2013adaptive}, which reuses the gradients of earlier iterates
that lie near the current one.

\begin{figure}[tbp]
\centering
\begin{subfigure}[t]{64mm}\centering
\caption{Two gradients with a common ascent direction}
\label{fig:memory_scheme:common}
\includegraphics{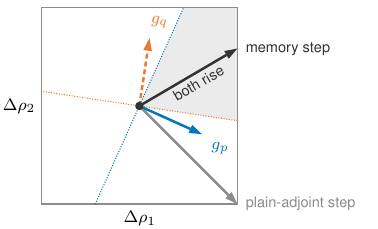}
\end{subfigure}\hspace{6mm}
\begin{subfigure}[t]{64mm}\centering
\caption{Three gradients that surround the design}
\label{fig:memory_scheme:surround}
\includegraphics{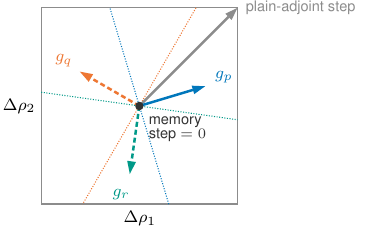}
\end{subfigure}
\caption{The memory step raises every remembered pattern where some step can,
and is zero where none can. Each panel is the plane of the changes $\Delta\rho_1$ and $\Delta\rho_2$ of a design with two variables. The dot at the centre is the current design, and the square is the largest change that the move limits allow, so every admissible design update is an arrow from the dot to a point of the square. A coloured arrow is the gradient of the work of fracture of one crack pattern: $g_p$ (solid) belongs to the pattern $p$ that the current solve returned, and $g_q$ and $g_r$ (dashed) are remembered gradients of patterns $q$ and $r$, taken at earlier designs. An update is predicted to raise the work of fracture of a pattern if it points to the side of that pattern's dotted line, drawn in the same colour, on which its gradient lies; along the dotted line the predicted work of fracture does not change. The grey arrow is the update of the plain adjoint: it follows $g_p$ alone, to a corner of the square. The black arrow is the memory step, the update that maximizes the smallest increase predicted over all coloured arrows (\cref{eq:memory}). The sketch leaves out the convex approximation of MMA
and the volume constraint.
\textbf{(a)} Two gradients that share a direction of ascent. The updates in the shaded region are predicted to raise both patterns. The memory step ends on the square where the increases
predicted for $p$ and $q$ are equal, whereas the update of the plain adjoint raises $p$ and lowers $q$. \textbf{(b)} Three gradients that
surround the current design. Every update is predicted to lower at least one pattern, so the memory step is zero and the design stays, whereas the update of the plain adjoint lowers $q$ and $r$.}
\label{fig:memory_scheme}
\end{figure}

The plain-adjoint step solves \cref{eq:memory} with the work-of-fracture constraint of the
current pattern alone, and so ignores every remembered pattern. The approximation of MMA is separable and monotone in each variable.
Without the volume constraint, the plain-adjoint step therefore moves every
variable to its move limit on the side of its derivative and ends at a corner
of the move limits (\cref{fig:memory_scheme}, drawn without the convex approximation of MMA and
without the volume constraint). Where the current design satisfies the volume
constraint, the zero step is admissible. The memory step therefore never
predicts a loss of work of fracture for a remembered pattern. Where the move limits admit
a direction along which every remembered gradient predicts an increase, the
memory step follows it to the boundary of the move limits, and all remembered
patterns are predicted to rise. The plain-adjoint step, in contrast, can lower
some of them (\cref{fig:memory_scheme}a). Where no
such direction exists, that is, where zero lies in the convex hull of the
remembered gradients (with the volume constraint and the bounds on the variables, in this hull plus the normal cone of the constraints), every nonzero step either lowers the predicted work of fracture of
some remembered pattern or changes none. With many design variables and few
records, nonzero steps that change no predicted work of fracture exist, and the linear
work-of-fracture constraints alone would admit them. The convex approximation of MMA, however,
rules them out. The step of MMA is then zero, the design does
not move, and no record expires (\cref{fig:memory_scheme}b). The memory thus refuses to
trade one remembered pattern against another. The cost of this choice is that
a step can raise a pattern that is already high as much as one that is low.

The memory step is the direction of gradient sampling in the norm of the move
limits. Without the volume constraint, and with the move limits as a box of
half-width $\Delta\design_{\text{max}}$, the linear problem \eqref{eq:memory} is dual to finding
the convex combination of the remembered gradients with the smallest $\ell_1$
norm. The optimal smallest increase is $\Delta\design_{\text{max}}$ times this norm, and the step
is the steepest-ascent direction of that combination in the $\ell_\infty$
norm. Gradient sampling \cite{burke2005robust,curtis2013adaptive} computes the
same direction for the combination of smallest Euclidean norm. In both, the
predicted smallest increase vanishes exactly when the convex hull of the
gradients contains zero, which is the case of \cref{fig:memory_scheme}b. Unlike
gradient sampling, the memory takes every step without a line search, and its
objective jumps between crack patterns. The convergence results of
gradient sampling therefore do not apply.

\subsection{Rules of the gradient memory}
\label{app:memory}

\Cref{alg:remedies} states the optimization with both remedies. The memory
holds two things for every crack pattern $p$ that a solve has returned: its
crack sets $\mathcal{C}_p$ and its record. The crack sets are kept for the
whole optimization and serve only to recognize the pattern. The record enters
the step of MMA and can expire. The record of $p$ consists of the latest
iteration $i_p$ at which a solve returned $p$, the design $\design^{[i_p]}$
and the gradient $g_p$ at that design. The design serves the test of expiry,
and the gradient gives the work-of-fracture constraint of $p$ in \cref{eq:memory}. Every
prediction starts from the current work of fracture $W^{[i]}$, and the memory therefore stores no work-of-fracture value. The set $\mathcal{P}$ consists of the patterns that hold a
record, and $\Delta\design=\design^{[i+1]}-\design^{[i]}$ is the step.

\begin{algorithm}[tbp]
\caption{Optimization with the enhanced gradient and the gradient memory}
\label{alg:remedies}
\begin{algorithmic}[1]
\Statex \textbf{Input:} initial design $\design^{[0]}$; number of iterations $i_{\text{max}}$; continuation schedule of $\beta$; iteration $i_{\text{a}}$ at which the two remedies start
\Statex \textbf{Memory}, used from iteration $i_{\text{a}}$ on: crack sets $\mathcal{C}_p$ of every pattern $p$ returned so far; set $\mathcal{P}$ of the patterns that hold a record $(i_p,\design^{[i_p]},g_p)$. Initially there is no pattern and $\mathcal{P}=\emptyset$.
\For{$i=0,1,\dots,i_{\text{max}}-1$}
  \State $\beta\gets$ value of the continuation schedule at iteration $i$
  \State Forward solve at $\design^{[i]}$ (\cref{sec:model:forward}): computed history, work of fracture $W^{[i]}$, crack set $\mathcal{C}^{[i]}$
  \If{$i<i_{\text{a}}$} \Comment{plain adjoint}
    \State $g^{[i]}\gets$ adjoint gradient \cref{eq:pathwise-gradient}
    \State $\design^{[i+1]}\gets$ step of MMA on \cref{eq:memory} with the single work-of-fracture constraint $W^{[i]}+g^{[i]}\cdot\Delta\design\ge z$
  \Else
    \Statex \hspace{\algorithmicindent}\hspace{\algorithmicindent}\emph{Enhanced gradient} (\cref{sec:remedies:term})
    \State For each force drop $m$ of the history: estimate $\hat u_{\text{c},m}$ \cref{eq:uc-estimate} and weight $w_m$ \cref{eq:drop-weight}
    \State $g^{[i]}\gets$ gradient of $\Waug$ \cref{eq:W-augmented}, by one backward sweep
    \Statex \hspace{\algorithmicindent}\hspace{\algorithmicindent}\emph{Gradient memory} (\cref{sec:remedies:memory})
    \State If $\beta$ differs from that of iteration $i-1$: $\mathcal{P}\gets\emptyset$ \Comment{clearing}
    \State Remove from $\mathcal{P}$ every pattern whose record has expired at $\design^{[i]}$ \cref{eq:expiry} \Comment{expiry}
    \State $p\gets$ a pattern, with or without a record, with any crack set within $4\lscale$ of $\mathcal{C}^{[i]}$ \cref{eq:chamfer}, the nearest if several qualify; else a new pattern
    \State Add $\mathcal{C}^{[i]}$ to $\mathcal{C}_p$ \Comment{identity}
    \State Record of $p$ $\gets(i,\design^{[i]},g^{[i]})$; add $p$ to $\mathcal{P}$ \Comment{overwrites an earlier record of $p$}
    \State $\design^{[i+1]}\gets$ step of MMA on \cref{eq:memory} with one work-of-fracture constraint $W^{[i]}+g_q\cdot\Delta\design\ge z$ per pattern $q\in\mathcal{P}$, at most 12
  \EndIf
\EndFor
\State \Return the final design $\design^{[i_{\text{max}}]}$
\end{algorithmic}
\end{algorithm}

\paragraph{Crack set}
The crack set of a design consists of the elements that are broken at the
end of the history: their mean phase field is below 0.1, and their projected density
exceeds 0.215, the density at which the gate of the material interpolation
switches. Damage in the void is thus not counted
(\cref{app:solver:model}). A pre-crack imposed as a boundary condition is
excluded. On the network, the crack set is the set of broken bars.

\paragraph{Identity of a pattern}
A pattern is identified by where the structure cracks, never by its work of fracture or
its force drops. Two crack sets $A$ and $B$ are compared by their mean crack
distance, the symmetric chamfer distance
\begin{equation}
  d(A,B)=\frac12\Bigl(\frac{1}{|A|}\sum_{e\in A}\min_{e'\in B}\lVert\mathbf{X}_e-\mathbf{X}_{e'}\rVert
  +\frac{1}{|B|}\sum_{e'\in B}\min_{e\in A}\lVert\mathbf{X}_e-\mathbf{X}_{e'}\rVert\Bigr),
  \label{eq:chamfer}
\end{equation}
where $\mathbf{X}_e$ is the centroid of element $e$. Every pattern keeps all crack
sets assigned to it, for the whole optimization and also after its record has
expired. A new crack set joins a known pattern if its mean crack distance to
any earlier crack set of that pattern is at most one crack-band width,
$4\lscale$; otherwise it starts a new pattern. If several patterns qualify, the
crack set joins the one whose closest crack set is nearest. A pattern can thus follow a crack that
moves with the design, and a pattern whose record has expired is recognized
when a solve returns it again. Two designs without a crack belong to one
pattern, and a design without a crack never joins a pattern with cracks. On
a design with an imposed mirror plane, $d$ is the smaller of the distances to
a crack set and to its mirror image. Mirror images are thus one pattern.
On the network, whose crack patterns are enumerated (\cref{sec:bar}),
two crack sets are one pattern when they are equal.

\paragraph{Expiry of a record}
A record is kept for as long as the current design lies within the
manufacturing tolerances of the design at which it was taken,
$\design^{[i_p]}$. The eroded and the dilated designs of
$\design^{[i_p]}$, $\designp^{[i_p]}_{\text{ero}}$ and
$\designp^{[i_p]}_{\text{dil}}$, are its filtered density projected with the
thresholds $\eta+0.1$ and $\eta-0.1$ \cite{wang2011projection}. The
dilated design is that of the volume constraint
(\cref{sec:model:to}). The record of $p$ expires at the first iteration $i$
at which the projected density of the current design violates
\begin{equation}
  \designp^{[i_p]}_{\text{ero},e}-0.05\;\le\;\designp^{[i]}_e\;\le\;\designp^{[i_p]}_{\text{dil},e}+0.05
  \label{eq:expiry}
\end{equation}
in some element $e$. Since the records are cleared when $\beta$ changes, all
three densities are projected with the same $\beta$. The interval narrows
as the projection sharpens, because a crisper design leaves less room between
its eroded and dilated versions. The network has no filter and no
projection. Both bounds there equal the design itself, and the record
expires once $|\rho_1-\rho_1^{[i_p]}|>0.05$.

\paragraph{Clearing of all records}
All records are cleared when the projection sharpness $\beta$ changes, since
the remembered gradients belong to the previous map from the design variables
to the material. The crack sets of the patterns are kept. At most 12 records
enter the MMA subproblem: that of the current pattern and those with the
latest $i_p$. No run reached this bound. The step is taken without a line
search, and neither the memory nor the enhanced gradient adds a forward or
an adjoint solve to the iteration.

\section{How the two remedies fit together on the network}
\label{sec:remedies:together}

The two remedies act at different places. The enhanced
gradient corrects the slope of each pattern: it follows the
trend of the work of fracture across the moving force drops rather than the rising
segments of the sawtooth. The gradient memory combines the gradients of
different patterns, and the optimizer thereby serves the patterns it cannot
see in the current solve.
Neither remedy replaces the other: a memory of
gradients that point along the rising segments makes the patterns rise
together on these segments only, and an enhanced gradient of the current pattern alone still
serves one pattern per step.

On the network, we repeated the run of \cref{sec:bar:run} with the
enhanced gradient, with the gradient memory and with both (Fig.~3 of the main text).
Only the two remedies together stop at the first iterate beyond the end of
\pat{1}, $\rho_1=0.74$, next to the peak of the worst-case work of fracture at
$\rho_1=0.73$, and stay there. Without the enhanced gradient, the
gradients of \pat{234} and \pat{34} still point up. The memory then changes
nothing, and the design overshoots the peak, as in the plain adjoint.
Without the memory, the enhanced gradient turns the gradients of \pat{234}
and \pat{34} downwards, but each step follows the gradient of the current
solve. The design keeps oscillating across the end of \pat{1} for the rest
of the run. With both remedies, the remembered gradient of \pat{1}, which points
up, opposes those of the patterns beyond, which point down; with one design
variable, the only step that lowers neither is zero, and the design remains
there.

The network tests the memory in a degenerate setting. With one design
variable, any two remembered gradients of opposite sign stop the design,
whatever their magnitudes. The gradients of \pat{234} and \pat{34} have
the same sign at every design, so the network exercises the memory only
through the pattern that has ended. It shows that the memory holds the design
where no step serves every pattern, but not that the memory raises competing
patterns together. With many design variables under a volume constraint, the
gradients of competing patterns can point in different directions without
opposing each other completely. A step can then serve every pattern, while
the step for one of them lowers the others (\cref{fig:memory_scheme}a). This
is the case of the 2D benchmarks of \cref{sec:results}. They test what the network cannot: whether the gradient memory raises
competing patterns together (\cref{sec:results:corbel}), and whether there, as on the network, the full gain needs both remedies
(\cref{sec:results:ablation}).

\section{Benchmarks: setup and full results}
\label{sec:results}

We compare the plain adjoint with MAGE, which adds the two
remedies to the optimization, the enhanced gradient (\cref{sec:remedies:term}) and
the gradient memory (\cref{sec:remedies:memory}). On each benchmark both runs
continue from the same design at iteration~300, the start of the stage of the
continuation at $\beta=8$. We switch on the two remedies there, because by
then the design has formed members and holes and its crack patterns are well
defined. We call their final iterates the
\emph{plain-adjoint design} and the \emph{MAGE design}. Two more runs, each
with one remedy alone, separate the contributions of the two remedies
(\cref{sec:results:ablation}). Neither remedy adds a forward or an adjoint
solve, and the wall times of all runs are given in \cref{app:cost}. We
evaluate each design by its sampled
worst-case work of fracture on the body-fitted mesh (\cref{sec:remedies:worst}) over the
same 100 held-out strength fields. Of these solves, 97 to 100 converge,
depending on the design and the mesh. A run itself sees one nominal solve on
the fixed mesh per design, and we refer to the work of fracture of this solve as the
computed work of fracture of the run.

Three benchmarks test MAGE beyond a single example, and each sets a
different expectation before any optimization. The corbel has a re-entrant
corner at which the first crack is expected, and room behind its arm for a
second load path. A design can therefore gain both by delaying its first crack
and by carrying load after it. The perforated beam is a single member in
bending, and a crack through its bottom chord severs it. Its designs can gain only by delaying the first crack, the gain that the
critical-displacement term of the enhanced gradient accounts for. The fixed
openings offer several sites for that crack. In the
specimen of the Sandia Fracture Challenge a notch fixes the first crack by its
geometry, so a design can gain only after this crack. The experiments of the
challenge showed two crack patterns in nominally identical specimens of a ductile steel; they suggest, but do not establish for our brittle material, that patterns compete from the start.

\subsection{Benchmarks}
\label{sec:results:benchmarks}

\begin{figure}[tbp]
\centering
\begin{subfigure}[t]{0.1886\textwidth}\centering
\caption{}\label{fig:benchmarks:corbel}
\includegraphics[width=\linewidth,trim=59.46bp 4.58bp 73.44bp 47.62bp,clip]{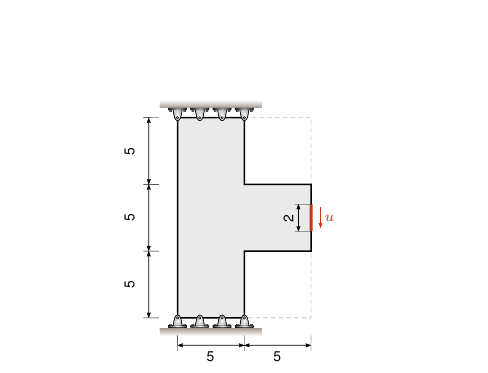}
\end{subfigure}\hfill
\begin{subfigure}[t]{0.5371\textwidth}\centering
\caption{}\label{fig:benchmarks:perforated}
\includegraphics[width=\linewidth,trim=66.82bp 4.58bp 78.49bp 31.47bp,clip]{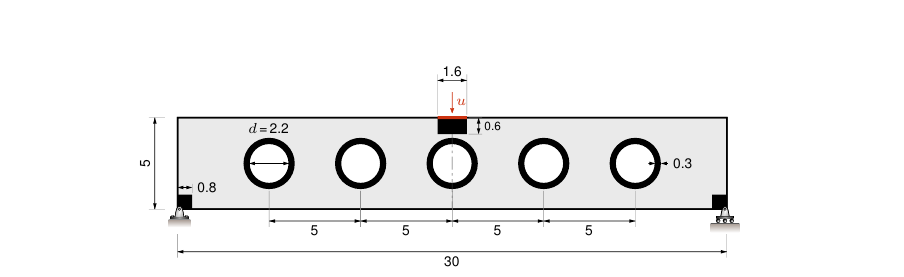}
\end{subfigure}\hfill
\begin{subfigure}[t]{0.2143\textwidth}\centering
\caption{}\label{fig:benchmarks:sandia}
\includegraphics[width=\linewidth,trim=55.05bp 4.58bp 84.19bp 43.71bp,clip]{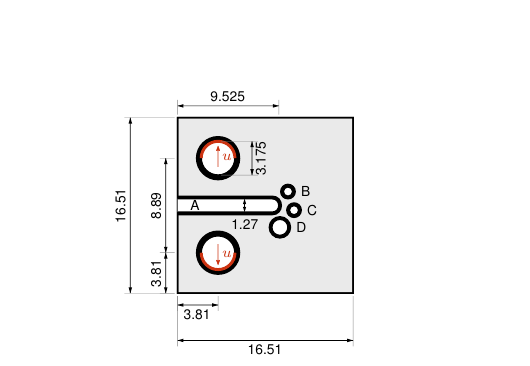}
\end{subfigure}
\caption{The three benchmarks place the first crack differently: at a
re-entrant corner of the corbel, at one of several sections of the bottom
chord of the perforated beam, and at the notch of the Sandia specimen.
\textbf{(a)}~Corbel. \textbf{(b)}~Perforated beam. \textbf{(c)}~Sandia
specimen, at half the size of Boyce et~al.~\cite{boyce2014sandia}. The displacement $u$ is
applied where drawn in red; the designable region is light grey,
non-designable solid black, and openings white.
Lengths are in \si{mm}.}
\label{fig:benchmarks}
\end{figure}

\Cref{fig:benchmarks} shows the three benchmarks, and \cref{tab:benchmarks}
lists their volume fraction, filter radius and final displacement $\umax$.
The notch and the holes of the Sandia specimen are cut out of its mesh.

\begin{table}[tbp]
\centering\small
\caption{Benchmark parameters.}
\label{tab:benchmarks}
\begin{tabular}{@{}lccc@{}}
\toprule
& corbel & perforated beam & Sandia specimen \\
\midrule
domain [\si{mm}] & $10\times15$, T-shaped & $30\times5$ & $16.51\times16.51$ \\
elements & \num{40000} & \num{60000} & \num{224233} \\
element type & bilinear quadrilateral & bilinear quadrilateral & linear triangle \\
design variables & \num{40000} & \num{23348} & \num{203916} \\
imposed mirror symmetry & none & mid-span & none \\
filter radius $\rmin$ [\si{mm}] & $0.3=2\lscale$ & $0.6=4\lscale$ & $0.3=2\lscale$ \\
volume fraction & 0.40 & 0.45\textsuperscript{a} & 0.40\textsuperscript{a} \\
$\umax$ [\si{mm}] & 2.0 & 3.0 & 1.0\textsuperscript{b} \\
\bottomrule
\end{tabular}

\smallskip
\footnotesize\textsuperscript{a}\,Of the designable region.
\textsuperscript{b}\,For each pin, in opposite directions.
\end{table}

\subsection{Corbel}
\label{sec:results:corbel}

The corbel (\cref{fig:benchmarks}a) is the T-shaped specimen of
Jia et~al.~\cite{jia2025stressconstrained}. Its top and bottom edges are clamped, and a
downward displacement $u$ is applied over a patch of \SI{2}{mm} in the middle
of the right edge, at the end of the arm; the phase field is held at $\pf=1$
on the clamped edges and on the load patch. The whole domain, including both
re-entrant corners, is designable.

\begin{figure}[tbp]
\centering
\begin{subfigure}[t]{77.5mm}\centering
\caption{Plain adjoint, fixed mesh}
\label{fig:corbel_validation:standard_fixed}
\includegraphics{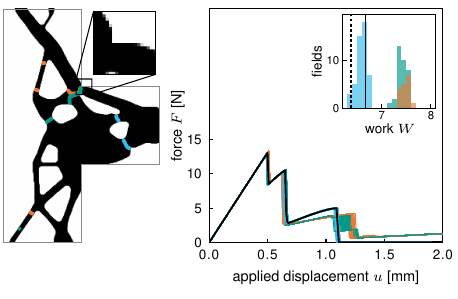}
\end{subfigure}\hspace{4mm}
\begin{subfigure}[t]{77.5mm}\centering
\caption{Plain adjoint, body-fitted mesh}
\label{fig:corbel_validation:standard_bodyfitted}
\includegraphics{corbel_validation_standard_bodyfitted.pdf}
\end{subfigure}\\[2mm]
\begin{subfigure}[t]{77.5mm}\centering
\caption{MAGE, fixed mesh}
\label{fig:corbel_validation:proposed_fixed}
\includegraphics{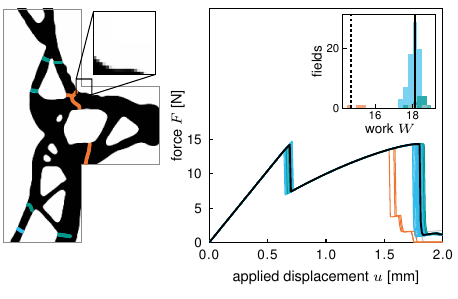}
\end{subfigure}\hspace{4mm}
\begin{subfigure}[t]{77.5mm}\centering
\caption{MAGE, body-fitted mesh}
\label{fig:corbel_validation:proposed_bodyfitted}
\includegraphics{corbel_validation_proposed_bodyfitted.pdf}
\end{subfigure}\\[1mm]
\includegraphics{corbel_validation_key.pdf}
\caption{Every strength field of the MAGE corbel design gives a higher work of fracture
than every field of the plain-adjoint design, on both meshes. \textbf{(a)},~\textbf{(b)} The plain-adjoint design and \textbf{(c)},~\textbf{(d)} the MAGE design, the final designs of the plain-adjoint run and of the run with both remedies, each on the fixed mesh of the optimization and on its body-fitted mesh. Each panel shows the
final design as the mesh represents it, with the crack midlines of the crack
patterns that its fields take; the force against applied displacement of
every field, the nominal solve (uniform strength) in black; and, inset, the distribution of the
work of fracture over the fields, with the nominal work of fracture (solid) and the sampled
worst-case work of fracture $\Wmin$ (dashed). One colour is one crack pattern of that
design on both meshes, numbered as in \cref{tab:corbel_validation}; the
patterns of the two designs are numbered separately. The magnified square
shows the re-entrant corner where the upper diagonal meets the arm, which the MAGE
design rounds off.}
\label{fig:corbel_validation}
\vspace{5mm}
\captionof{table}{Work of fracture of the final corbel designs, nominal and over the strength fields (sampled worst-case
and median), and the number of
fields that take each crack pattern of \cref{fig:corbel_validation}; fields: the number of strength
fields whose solve converged.}
\label{tab:corbel_validation}
\begin{tabular}{llrrrrrrrr}
\toprule
 & & & \multicolumn{3}{c}{work of fracture [\si{N\,mm}]} & \multicolumn{4}{c}{fields per pattern} \\
\cmidrule(lr){4-6}\cmidrule(lr){7-10}
design & mesh & fields & nominal & worst-case & median & \pc{pat1}{1} & \pc{pat2}{2} & \pc{pat3}{3} & \pc{patother}{other} \\
\midrule
plain adjoint & fixed       & 99  & 6.67  & 6.37  & 7.23  & \pc{pat1}{17} & \pc{pat2}{48} & \pc{pat3}{34} & \pc{patother}{0} \\
         & body-fitted & 97  & 7.75  & 6.63  & 7.75  & \pc{pat1}{95} & \pc{pat2}{2}  & \pc{pat3}{0}  & \pc{patother}{0} \\
MAGE & fixed       & 100 & 18.14 & 14.70 & 18.13 & \pc{pat1}{3}  & \pc{pat2}{81} & \pc{pat3}{13} & \pc{patother}{3} \\
         & body-fitted & 99  & 15.55 & 11.42 & 15.11 & \pc{pat1}{87} & \pc{pat2}{0}  & \pc{pat3}{10} & \pc{patother}{2} \\
\bottomrule
\end{tabular}
\end{figure}

\begin{figure}[tbp]
\centering
\includegraphics{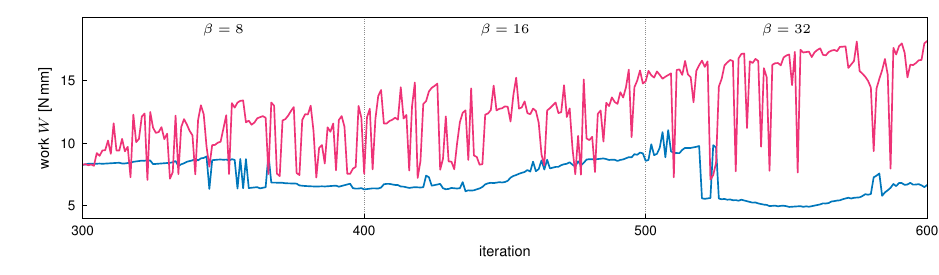}\\[1mm]
\includegraphics{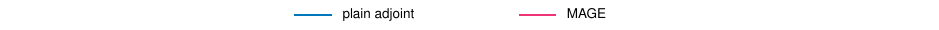}
\caption{The plain-adjoint run on the corbel ends below the work of fracture of the design at
iteration 300, whereas the MAGE run climbs although it changes its crack
pattern at more than half of its steps. Computed work of fracture $\W$ of every
iterate of both runs, which continue from the design at iteration 300; dotted
vertical lines: the changes of $\beta$.}
\label{fig:corbel_objective}
\end{figure}

On the body-fitted mesh,
the sampled worst-case work of fracture of the MAGE design over the strength fields is
\SI{11.42}{N\,mm}, \SI{72}{\percent} more than the \num{6.63} of the plain-adjoint
design, and even its lowest field gives a higher work of fracture than every field of the
plain-adjoint design (\cref{fig:corbel_validation}, \cref{tab:corbel_validation}).
The two designs differ in where and when their first crack forms and in what
carries the load after it.

Fig.~4\textit{C} of the main text compares the nominal solves of the two designs on the body-fitted mesh.
Its numbered moments are the last stored states before the first and before the second force drop.
The red region is where the stress has reached the strength surface \eqref{eq:DP}, that is, where the
strength indicator $I$ \cite{dahal2026adaptive} is zero or positive, evaluated outside the crack bands
($\pf\ge0.6$).

The plain-adjoint design reaches the strength surface first in one region, at the
re-entrant corner where the arm meets the upper diagonal, the member that runs
down to it from the top clamp (Fig.~4\textit{C} of the main text),
and its first crack cuts the top chord of the arm there at $u=\SI{0.49}{mm}$.
The upper diagonal then carries the load back up to about \SI{80}{\percent} of the first
peak until it breaks at the second drop, after which only the thin members
behind it carry the load, at about a third of the first peak. The MAGE
design rounds off this corner (close-ups in \cref{fig:corbel_validation}). Its
first crack therefore forms only at $u=\SI{0.69}{mm}$, and it cuts the upper
diagonal where the diagonal meets the arm. Once the diagonal has broken, the load passes to the frame around
the central opening, which carries it back up to nearly the first peak until
two cracks cut the frame at $u=\SI{1.58}{mm}$. The MAGE design thus delays
both the first force drop and the drop that ends the load-carrying capacity.
In the solves of the optimization, the first drop of the MAGE run moves
from $u=\SI{0.55}{mm}$ at iteration 300 to \SI{0.69}{mm} at iteration 600.
That of the plain-adjoint run moves to \SI{0.50}{mm}.

The plain adjoint does not find these features, because its gradient misses
how a design change moves a force drop (\cref{sec:bar:movingdrop}). The
plain-adjoint run therefore does not delay its drops, and it misses significant possible increases in work of fracture. It
also loses work of fracture: it gains on the steps that keep the crack pattern and loses more at the 20 steps
that change it. The computed work of fracture of the run thus ends at
\num{6.67}, below the \num{8.28} of iteration 300
(\cref{fig:corbel_objective}).

In our runs, the designs whose first force drop is delayed show more switching between crack patterns. On the network, likewise, the worst-case work of fracture peaks next
to the design at which three necks reach their strength together
(\cref{sec:bar:multiplicity}). The MAGE corbel delays its first crack by removing the stress
concentration that starts it, and in the more uniform stress that remains
several sites reach the strength surface together. Before the first drop, the
stress reaches the strength surface at one site in the plain-adjoint design and at
five sites along the upper diagonal and the arm in the MAGE design
(Fig.~4\textit{C} of the main text), and the strength fields select among several crack patterns. The runs show this competition (\cref{fig:corbel_objective}). The
MAGE run changes the crack pattern at 161 of its 300 steps, against 20 in
the plain-adjoint run. Nearly all of its changes of the work of fracture by more than
\SI{10}{\percent} are changes of the crack pattern, and on these steps the
design changes hardly more than on any other. A step that keeps the crack
pattern raises the work of fracture of that pattern. A step that changes the pattern
compares two patterns: when the run lands on a pattern whose work of fracture has fallen
since the solve last returned it, the fall appears at the change. What a run
does for a crack pattern is therefore measured between two visits.

For each
return of a run to a pattern, we take the work of fracture at the return minus the work of fracture at
the iteration at which the run last left this pattern, and we sum these
differences over all returns of the run; we refer to the sum as the change of
the work of fracture while away. It is \num{+50.4} in the MAGE run and \num{-5.7} in
the plain-adjoint run; \cref{sec:results:ablation} gives it for the two runs with one remedy. On balance, the returns of the MAGE run found a higher work of fracture, as the gradient memory is meant to achieve (\cref{sec:remedies:memory}), and those of the plain-adjoint run a lower one. The measure is descriptive. It is a sum, so it grows with the number of returns, which differs between the runs; it includes the overall drift of each run, and some returns span a change of $\beta$. It does not test, step by step, whether a step taken for one pattern raised another. The count of pattern changes, likewise, depends on the distance of $4\lscale$ that identifies a pattern, which we did not vary.

The mesh changes both the work of fracture of a crack pattern and the pattern that a
strength field selects. The worst-case work of fracture of
the MAGE design is \num{14.70} on the fixed mesh against \num{11.42} on the
body-fitted mesh, and on both meshes the three lowest fields are the same and
take the same pattern, cracks in the frame around the central opening
(pattern~1). In these fields the first crack forms at the same displacement on
both meshes. The frame, however, fails at $u\approx\SI{1.2}{mm}$ on the
body-fitted mesh against \SI{1.55}{mm} to \SI{1.6}{mm} on the fixed mesh, so
that the work of fracture of the same pattern is lower by \num{3.3} to \num{3.6} on the
body-fitted mesh. The pattern itself also depends on the mesh: 3 of 100 fields
take pattern~1 on the fixed mesh against 87 of 99 on the body-fitted mesh. We
attribute both differences to the representation of the boundary
(\cref{sec:remedies:worst}; close-ups in \cref{fig:corbel_validation}), which
acts in two ways.
First, the two meshes give different stress distributions along the boundary.
These change the displacement at which a member breaks and, where members are
nearly balanced, the order in which they break and hence the crack pattern.
Second, the solid--void transition of the fixed mesh
has a finite thickness, so that the boundary itself is modelled differently.
An element of intermediate density has the stiffness and the strength of
neither phase, and the transition therefore perturbs the material along every
boundary of the design. Where crack patterns compete
(\cref{sec:bar:multiplicity}), such a perturbation can decide, as a strength
field does, which of them the solve returns.
The body-fitted mesh removes the intermediate density and smooths the boundary
at once. The two effects are not separated here, neither in the
earlier failure of the frame nor in the change of pattern.

\subsection{Perforated beam}
\label{sec:results:perforated}

The perforated beam (\cref{fig:benchmarks}b) is a beam of
$30\times\SI{5}{mm}$ in three-point bending, with five fixed circular
openings of diameter \SI{2.2}{mm} at mid-depth, spaced \SI{5}{mm} apart, one of
them under the load. It rests on a pin and a roller, and $u$ is applied over a
patch of \SI{1.6}{mm} at mid-span of the top edge. The bottom chord carries
the tension of bending, and a crack through it ends most of the load-carrying
capacity of the beam. The openings leave several sections of the chord at
which this crack can start. A non-designable solid wall of \SI{0.3}{mm}
surrounds each opening. The optimizer can thus neither merge an opening with
a void of the design nor change its size. Square pads over the supports and a
block under the load patch are likewise solid. The phase field is held at
$\pf=1$ on the support patches, as in Jia et~al.~\cite{jia2023controlling}.

\begin{figure}[tbp]
\centering
\begin{subfigure}[t]{77.5mm}\centering
\caption{Plain adjoint, fixed mesh}
\label{fig:perforated_validation:standard_fixed}
\includegraphics{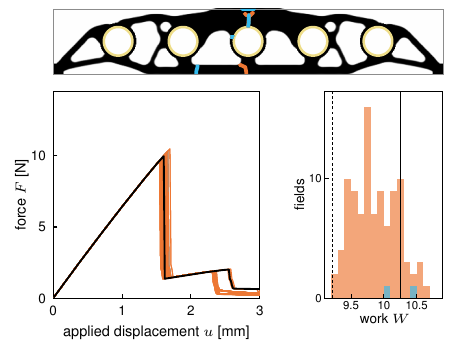}
\end{subfigure}\hspace{4mm}
\begin{subfigure}[t]{77.5mm}\centering
\caption{Plain adjoint, body-fitted mesh}
\label{fig:perforated_validation:standard_bodyfitted}
\includegraphics{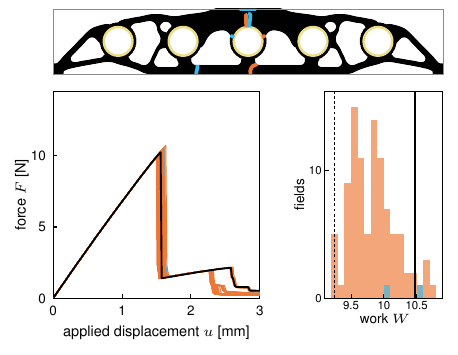}
\end{subfigure}\\[2mm]
\begin{subfigure}[t]{77.5mm}\centering
\caption{MAGE, fixed mesh}
\label{fig:perforated_validation:proposed_fixed}
\includegraphics{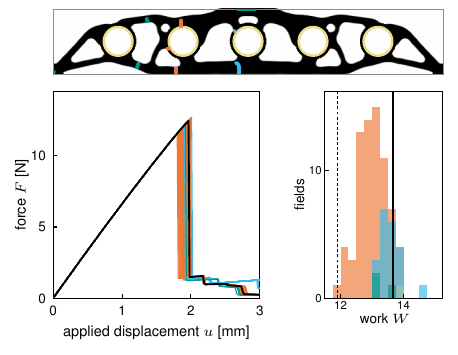}
\end{subfigure}\hspace{4mm}
\begin{subfigure}[t]{77.5mm}\centering
\caption{MAGE, body-fitted mesh}
\label{fig:perforated_validation:proposed_bodyfitted}
\includegraphics{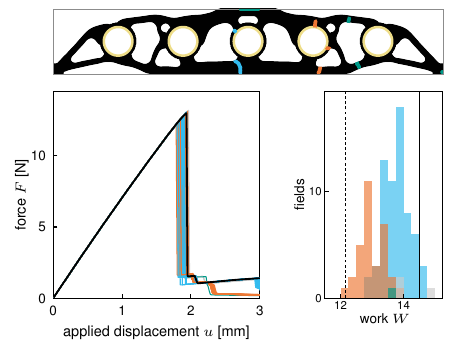}
\end{subfigure}\\[1mm]
\includegraphics{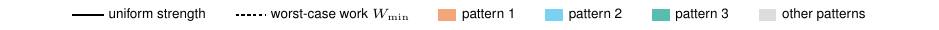}
\caption{Every strength field of the MAGE beam design gives a higher work of fracture than
every field of the plain-adjoint design, on both meshes, and its fields divide
between two sites on the bottom chord, whereas nearly all of those of the
plain-adjoint design crack at one. Panels and colours as in \cref{fig:corbel_validation}, numbered as in
\cref{tab:perforated_validation}; the fixed openings are outlined in yellow, and a crack
and its mirror image about mid-span are one crack pattern.}
\label{fig:perforated_validation}
\vspace{5mm}
\captionof{table}{Work of fracture of the final designs of the perforated beam, nominal and over the
strength fields (sampled worst-case and median), and the number of fields that take each crack pattern of \cref{fig:perforated_validation}.}
\label{tab:perforated_validation}
\begin{tabular}{llrrrrrrrr}
\toprule
 & & & \multicolumn{3}{c}{work of fracture [\si{N\,mm}]} & \multicolumn{4}{c}{fields per pattern} \\
\cmidrule(lr){4-6}\cmidrule(lr){7-10}
design & mesh & fields & nominal & worst-case & median & \pc{pat1}{1} & \pc{pat2}{2} & \pc{pat3}{3} & \pc{patother}{other} \\
\midrule
plain adjoint & fixed       & 100 & 10.25 & 9.22 & 9.85 & \pc{pat1}{98} & \pc{pat2}{2} & \pc{pat3}{0} & \pc{patother}{0} \\
         & body-fitted &  99 & 10.47 & 9.25 & 9.81 & \pc{pat1}{97} & \pc{pat2}{2} & \pc{pat3}{0} & \pc{patother}{0} \\
MAGE & fixed       &  98 & 13.66 & 11.90 & 13.16 & \pc{pat1}{72} & \pc{pat2}{21} & \pc{pat3}{4} & \pc{patother}{1} \\
         & body-fitted & 100 & 14.51 & 12.15 & 13.61 & \pc{pat1}{32} & \pc{pat2}{64} & \pc{pat3}{1} & \pc{patother}{3} \\
\bottomrule
\end{tabular}
\end{figure}

\begin{figure}[tbp]
\centering
\begin{subfigure}[t]{55.5mm}\centering
\caption{Plain adjoint, fixed mesh}
\label{fig:perforated_run:standard}
\includegraphics{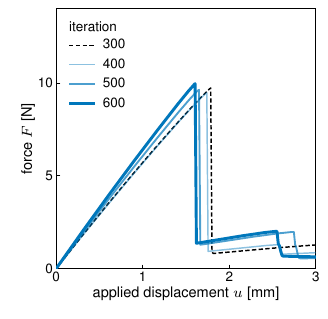}
\end{subfigure}%
\begin{subfigure}[t]{49mm}\centering
\caption{MAGE, fixed mesh}
\label{fig:perforated_run:proposed}
\includegraphics{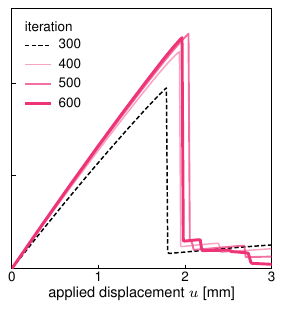}
\end{subfigure}%
\begin{subfigure}[t]{54.5mm}\centering
\caption{Final designs, body-fitted mesh}
\label{fig:perforated_run:designs}
\includegraphics{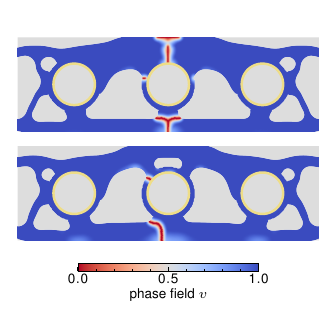}
\end{subfigure}
\caption{The plain-adjoint run stiffens the beam while its first force drop moves
to smaller displacements, whereas the MAGE run reaches nearly the same
stiffness and delays the drop. \textbf{(a)},~\textbf{(b)} Force against applied
displacement in the solves of the optimization on the fixed mesh, every 100
iterations, of \textbf{(a)} the plain-adjoint run and \textbf{(b)} the MAGE run, which uses both remedies; both
runs continue from the design at iteration 300 (dashed), and later iterations
are drawn darker and heavier. \textbf{(c)} Phase field $\pf$ of the final
plain-adjoint (top) and MAGE (bottom) designs in the nominal solve on the
body-fitted mesh at the end of loading, middle of the span; void light grey,
fixed openings outlined in yellow.
The first crack of the plain-adjoint design starts beneath the stub at mid-span,
that of the MAGE design beneath a fillet beside it.}
\label{fig:perforated_run}
\end{figure}

The sampled worst-case work of fracture of the MAGE design over the strength fields is
\SI{12.15}{N\,mm}, \SI{31}{\percent} more than that of the plain-adjoint design
(\cref{fig:perforated_validation}, \cref{tab:perforated_validation}). As
expected of a member without a second load path, the beam gains this work
before its first crack. In both designs the first crack severs the bottom
chord, and the force falls to about \SI{1.5}{N}. After this drop the MAGE
design does less work than the plain-adjoint design, about \SI{1.5}{N\,mm} against
\SI{2.2}{N\,mm}. The gain therefore comes from the
later first crack. In the nominal solve on the body-fitted mesh the first drop
moves from $u=\SI{1.560}{mm}$ to \SI{1.935}{mm}, while the stiffness of the
MAGE design exceeds that of the plain-adjoint design by only
\SI{3}{\percent}.

The MAGE design delays the first crack by moving material from the
compressed side of the beam to the bottom chord. Between the second and the
fourth opening the chord is \SI{0.95}{mm} thick, against \SI{0.70}{mm} in the
plain-adjoint design, and it merges with the wall of the central opening through
wide fillets. In the plain-adjoint design a short stub joins this wall to the chord
at mid-span, where the bending moment is largest. The first crack of the
plain-adjoint design starts on the bottom face beneath the stub and forks to both
corners at the foot of the stub. It starts there in 97 of 99 fields. In the nominal solve of the
MAGE design the first crack starts beneath one of the fillets and runs
into the void beside it.

The plain adjoint does not find this exchange. As on the corbel, its
gradient rewards the force carried before the first drop but not a later drop.
Over iterations 300 to 600 the plain-adjoint run accordingly moves material the
other way. It thins the bottom chord from \SI{0.80}{mm} to \SI{0.70}{mm}, and
its design thereby stiffens while its first drop moves from \SI{1.785}{mm} to
\SI{1.605}{mm} (\cref{fig:perforated_run}). All of its steps keep the crack
pattern, and the earlier drop is therefore the whole loss. The stiffer design
does no more work of fracture: the computed work of fracture of the run ends at \num{10.25}, against
the \num{10.37} of iteration 300, a difference smaller than the change of the
work of fracture when the drop moves by one increment, $\Delta F\,\Delta u\approx\num{0.13}$.
The MAGE run continues from the same design and reaches nearly
the same stiffness, but its first drop moves to a later increment.
Sharpening the projection brings the drop forward in both runs, by
\SI{0.075}{mm} and \SI{0.045}{mm} at iterations 400 and 500 in the plain-adjoint
run and by \SI{0.015}{mm} and \SI{0.045}{mm} in the MAGE run. The runs
differ between these changes. The plain-adjoint run never regains the shift, and
its drop moves a further \SI{0.06}{mm} forward. The MAGE run delays its
drop by \SI{0.165}{mm} at $\beta=8$ and by \SI{0.15}{mm} at $\beta=16$, loses
\SI{0.075}{mm} at $\beta=32$, and ends at \SI{1.965}{mm}. We
attribute the difference to the enhanced gradient, whose
critical-displacement term weighs the delay of the drop against the
stiffness. The run with the enhanced gradient alone delays the first drop as
well (\cref{sec:results:ablation}).

As on the corbel, several sites reach the strength surface together in the
design that delays the first crack. In the MAGE design two sites compete on each
half of the
chord, about \SI{5}{mm} apart: the fillet at mid-span and the thinnest section
of the chord, beneath the neighbouring opening. Their peak forces differ by
less than \SI{1}{\percent}, and on the body-fitted mesh the strength fields
divide between them: 64 fields crack at the fillet (pattern~2 of
\cref{tab:perforated_validation}) and 32 beneath the neighbouring opening
(pattern~1). The site beneath the neighbouring opening nevertheless yields
a lower work of fracture, because the top chord then cracks above that opening. The lowest
field cracks there. The MAGE run met these sites in turn. As
it strengthened the site that cracked, the first crack moved between them and
to other sites along the chord, and the solves of the run returned eleven
crack patterns in all.
The gradient memory is meant to raise every recorded pattern
(\cref{sec:remedies:memory}): summed
over the returns of the run to a crack pattern, the work of fracture of the pattern rose by
\num{4.5} while the run was away from it. The
run ends where the two sites are nearly balanced. There, a step that
strengthens either site alone is predicted to lower the work of fracture of the pattern
of the other site, and the memory takes no such step (\cref{sec:remedies:memory}).

The mesh shifts the balance between the two sites. For the reasons given for the corbel
(\cref{sec:results:corbel}), a small change of the stress suffices to change
which of two nearly balanced sites cracks first. On the fixed mesh the chord
cracks beneath the neighbouring opening in 72 of 98 fields, on the body-fitted
mesh in 32 of 100, and the median work of fracture is lower on the fixed mesh. The worst-case work of fracture,
however, differs by only \SI{2}{\percent}, \num{11.90} against \num{12.15},
for the same strength field and at the same site.

\subsection{Sandia specimen}
\label{sec:results:sandia}

The Sandia specimen (\cref{fig:benchmarks}c) \citep{boyce2014sandia} is a square plate loaded through two pins, with a
blunt notch A and, ahead of its tip, three holes B, C and D.
In the experiments, 12 of 16 specimens failed along a path from the notch
through D and C to the opposite edge, and 4 along a path through C alone. The
second path was taken by the specimens closest to the nominal geometry.
Boyce et~al.~\cite{boyce2014sandia} trace the choice to deviations of a few per cent in the
ratio of the ligaments from the notch to D and to C; these deviations make the
two paths two solutions in close proximity rather than a bifurcation.
A crack that runs into a hole stops there, and the specimen can reload
before a new crack starts on the far side of the hole. We take only the
geometry from the challenge: its specimens were of a ductile stainless steel
and failed by tearing, whereas our material is the brittle solid of
\cref{tab:material}. We use the geometry at
half size, a plate of \SI{16.51}{mm}, with the notch and the holes cut out of
the mesh. The pins bear on the half of their hole facing away from the notch
and move in opposite directions, each by $u$. The notch and the three holes are
surrounded by a solid wall of \SI{0.3}{mm}, and each pin hole by a solid ring
of \SI{0.5}{mm}, none of them designable. We hold the phase field at $\pf=1$ in
the rings so that no crack starts at a pin. At the notch, which is geometric,
the phase field carries no condition: the first crack nucleates at its root by
the strength surface.

\begin{figure}[tbp]
\centering
\begin{subfigure}[t]{77.5mm}\centering
\caption{Plain adjoint, fixed mesh}
\label{fig:sandia_validation:standard_fixed}
\includegraphics{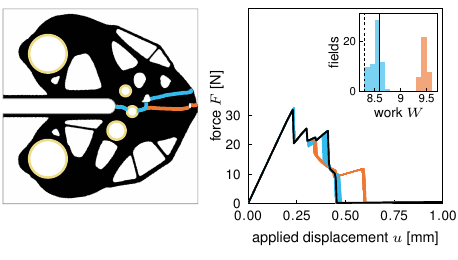}
\end{subfigure}\hspace{4mm}
\begin{subfigure}[t]{77.5mm}\centering
\caption{Plain adjoint, body-fitted mesh}
\label{fig:sandia_validation:standard_bodyfitted}
\includegraphics{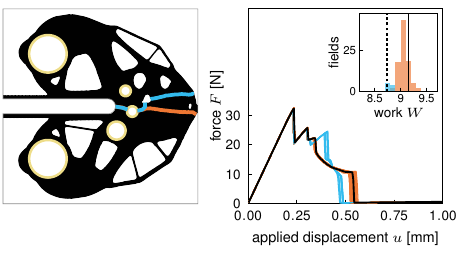}
\end{subfigure}\\[2mm]
\begin{subfigure}[t]{77.5mm}\centering
\caption{MAGE, fixed mesh}
\label{fig:sandia_validation:proposed_fixed}
\includegraphics{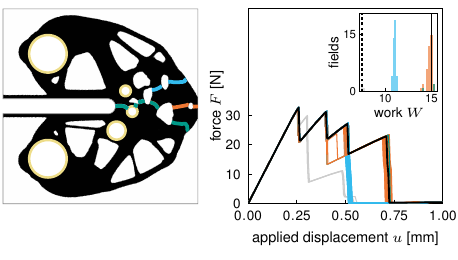}
\end{subfigure}\hspace{4mm}
\begin{subfigure}[t]{77.5mm}\centering
\caption{MAGE, body-fitted mesh}
\label{fig:sandia_validation:proposed_bodyfitted}
\includegraphics{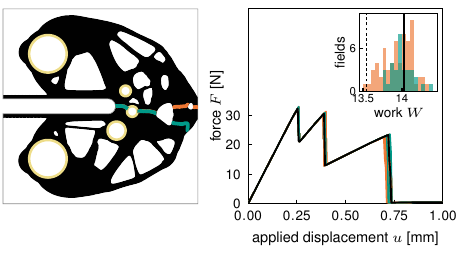}
\end{subfigure}\\[1mm]
\includegraphics{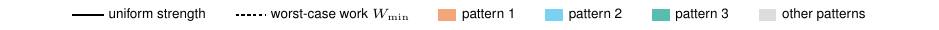}
\caption{On the body-fitted mesh every strength field of the MAGE Sandia
design gives a higher work of fracture than every field of the plain-adjoint design, whereas on the
fixed mesh the fields also select two crack patterns of low work of fracture that its run
had met.
Panels and colours as in
\cref{fig:corbel_validation}, numbered as in \cref{tab:sandia_validation}; the
pin holes and holes B, C and D are outlined in yellow.}
\label{fig:sandia_validation}
\vspace{5mm}
\captionof{table}{Work of fracture of the final designs of the Sandia specimen, nominal and over the
strength fields (sampled worst-case and median), and the number of fields that take each crack pattern of \cref{fig:sandia_validation}.}
\label{tab:sandia_validation}
\begin{tabular}{llrrrrrrrr}
\toprule
 & & & \multicolumn{3}{c}{work of fracture [\si{N\,mm}]} & \multicolumn{4}{c}{fields per pattern} \\
\cmidrule(lr){4-6}\cmidrule(lr){7-10}
design & mesh & fields & nominal & worst-case & median & \pc{pat1}{1} & \pc{pat2}{2} & \pc{pat3}{3} & \pc{patother}{other} \\
\midrule
plain adjoint & fixed       &  99 & 8.59 & 8.30 & 8.60 & \pc{pat1}{36} & \pc{pat2}{63} & \pc{pat3}{0} & \pc{patother}{0} \\
         & body-fitted &  99 & 9.15 & 8.74 & 9.05 & \pc{pat1}{90} & \pc{pat2}{9} & \pc{pat3}{0} & \pc{patother}{0} \\
MAGE & fixed       & 100 & 15.02 & 7.53 & 14.51 & \pc{pat1}{53} & \pc{pat2}{41} & \pc{pat3}{3} & \pc{patother}{3} \\
         & body-fitted &  98 & 14.03 & 13.55 & 13.99 & \pc{pat1}{66} & \pc{pat2}{0} & \pc{pat3}{32} & \pc{patother}{0} \\
\bottomrule
\end{tabular}
\end{figure}

\begin{figure}[tbp]
\centering
\includegraphics{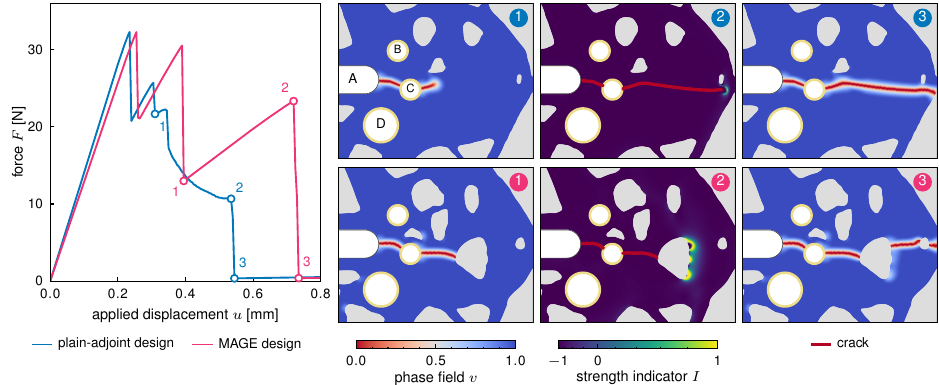}
\caption{The MAGE Sandia design arrests the crack from hole~C in a void
and reloads until a new crack starts beyond it, whereas in the plain-adjoint
design the crack grows through solid material without reloading. Nominal
solves on the body-fitted mesh. \textbf{Left:} force against applied
displacement; the numbered
circles mark the moments shown on the right. \textbf{Right:} the plain-adjoint
design (top) and the MAGE design (bottom) in the region ahead of notch~A,
just after the second force drop (1), just before the last force drop (2) and
just after it (3). At moments 1 and 3 the panels show the phase field $\pf$,
at moment 2 the strength indicator $I$ of Fig.~4\textit{C} of the main text,
with the crack drawn over it. Design
void is grey; notch~A and the holes B, C and D are white, the holes outlined in yellow.}
\label{fig:sandia_arrest}
\end{figure}

\begin{figure}[tbp]
\centering
\includegraphics{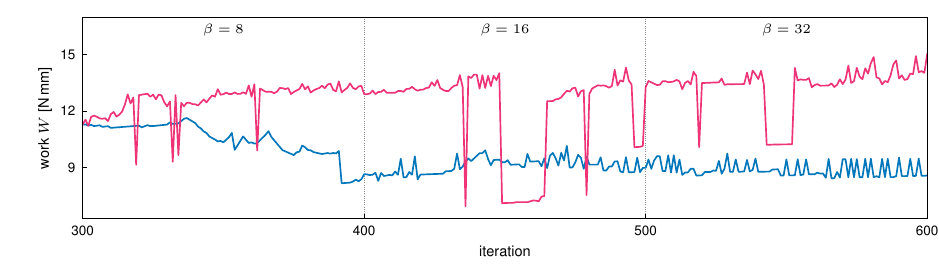}\\[1mm]
\includegraphics{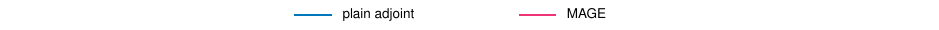}
\caption{The plain-adjoint run on the Sandia specimen loses work of fracture after iteration
300, whereas the MAGE run rises, interrupted by returns to two
crack patterns of low work of fracture. Computed work of fracture $\W$ of every iterate of
both runs, which continue from the design at iteration 300; dotted vertical
lines: the changes of $\beta$.}
\label{fig:sandia_objective}
\end{figure}

On the body-fitted mesh, the sampled worst-case work of fracture of the MAGE design over the
strength fields is \SI{13.55}{N\,mm}, \SI{55}{\percent} more than that of the
plain-adjoint design. The median rises by the same fraction
(\cref{fig:sandia_validation}, \cref{tab:sandia_validation}). As expected
of a specimen whose notch fixes the first crack, the MAGE design gains this
work after that crack. In the
nominal solves of both designs, the first crack runs from the root of notch~A
to hole~C at the same force, \SI{32}{N}. The MAGE design does
\SI{70}{\percent} of its work after this crack, against \SI{58}{\percent} for
the plain-adjoint design.

The MAGE design gains this work by arresting the crack beyond hole~C. It
places a large void, about \SI{1.4}{mm} long, between C and the edge of the
specimen, and the crack that leaves C at the second force drop ends in this
void (\cref{fig:sandia_arrest}). The void replaces the tip of the crack by a
rounded boundary. The specimen therefore reloads until the stress at the far
side of the void reaches the strength surface. This happens at three sites, one
of which starts the last crack at $u=\SI{0.72}{mm}$. In the plain-adjoint design the
crack meets solid material beyond C. After two small force drops it grows
through this material while the force declines, without reloading, and severs
the specimen at $u=\SI{0.535}{mm}$.

The plain-adjoint run had such a void and removed it. At iteration 300, from which
both runs continue, a void lies ahead of hole~C. In the solve of the
optimization, on the fixed mesh, this void holds off the last force drop until
$u=\SI{0.68}{mm}$. The plain-adjoint run fills it, because solid material ahead of
the crack raises the force carried between the drops. As on the corbel, the
gradient of the plain-adjoint run misses that the last drop, which the
void had delayed, moves earlier as the void fills. Over iterations 337 to 391, none of which changes the crack pattern or the sharpness $\beta$ (the bound on the dilated volume is rescaled every 20 iterations as throughout, and the asymptotes of the optimizer adapt as usual), the drop moves from \SI{0.68}{mm} to
\SI{0.59}{mm} and the work of fracture falls by \num{1.74}. The
next step changes the crack
pattern, moves the drop to \SI{0.43}{mm} and loses another \num{1.71}. The
computed work of fracture of the plain-adjoint run ends at \num{8.59}, below the \num{11.29} of
iteration 300 (\cref{fig:sandia_objective}). The MAGE run keeps
the void and delays the crack that leads into it, from $u=\SI{0.31}{mm}$ at
\SI{24}{N} to \SI{0.40}{mm} at \SI{31}{N}. The difference comes from the
critical-displacement term of the enhanced gradient. This term registers the
displacement of every force drop and not only the force between the drops. A
run with this term alone also keeps the void and delays the crack from C to
$u=\SI{0.39}{mm}$ (\cref{sec:results:ablation}).

The MAGE design has competing crack patterns. Its run met two patterns of much
lower work of fracture than that of its nominal solve: one in which the crack
turns towards the upper edge of the specimen (pattern~2 of
\cref{fig:sandia_validation}), and one in which it leaves the notch through
hole~D. Each of the ten falls of the work of fracture of the MAGE run by more than
\SI{10}{\percent} is a return of one of these two patterns
(\cref{fig:sandia_objective}). At each return the gradient memory recorded the
pattern. The pattern towards the upper edge returned with a higher work of fracture at 5
of its 6 returns, from \num{9.16} at its first iteration to \num{10.25} at its
last. The pattern through hole~D had a work of fracture of \num{6.96} at its first
iteration and \num{7.56} at its last; most of this rise came over iterations 449 to 464, while the run stayed on the pattern. The records of both patterns, however, expired
several times (\cref{eq:expiry}), and at the last iteration the memory held only the
record of the current pattern. Both patterns belong to the fixed mesh, on which the run solves: the memory can meet, record and lose only patterns of that mesh. On the fixed mesh the strength fields select both patterns again: 41 fields turn towards the upper edge, with a work of fracture of
about \num{11}, and the 3 fields counted as other patterns in
\cref{tab:sandia_validation} leave the notch through D, with a work of fracture of
\num{7.5}.
The worst-case work of fracture of the MAGE design on the fixed mesh is therefore
\num{7.53}, below the \num{8.30} of the plain-adjoint design. This is the cost of a
memory whose records must expire. A record protects the design against its
pattern only while the design remains close to the design at which the record
was taken. A pattern that the run has left behind can return when a strength field selects it.

On the body-fitted mesh, by contrast, every field arrests the crack at hole~C
and at the large void, as the nominal solve does. The fields differ only in
which of two of the three sites beyond the void starts the last crack (patterns~1 and~3
of \cref{tab:sandia_validation}), and their work of fracture lies
between \num{13.55} and \num{14.38}. On the fixed mesh, the crack that leaves C
in the nominal solve runs instead into the small void beside it. The
fields divide mainly between two patterns: in pattern~1 the crack reaches the
edge through the large void, and in pattern~2 it turns at the small void
towards the upper edge.
The two meshes represent the boundaries of the voids differently, with the
consequences described for the corbel (\cref{sec:results:corbel}). On the
body-fitted mesh no field takes the pattern towards the upper edge or the
pattern through~D.

\subsection{Ablation}
\label{sec:results:ablation}

\begin{figure}[tbp]
\centering
\includegraphics{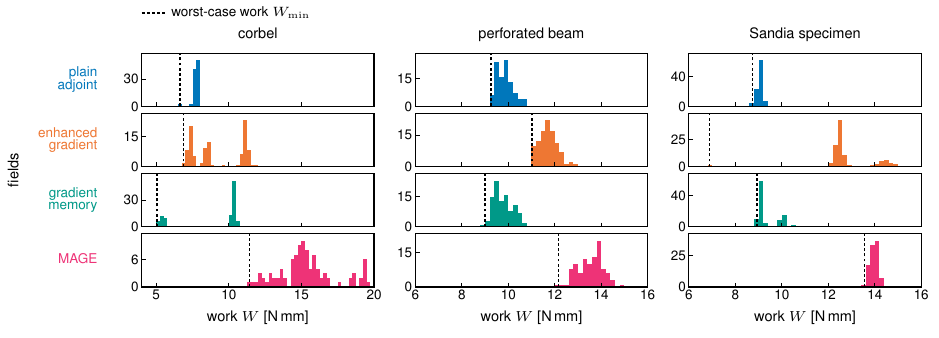}
\caption{In these runs, neither remedy alone raises the sampled worst-case work of fracture as far as both together. Distribution of the work of fracture over the strength fields that enter the statistics, 97 to 100 of 100 per panel, on the body-fitted mesh, for the four variants, all continued from the same design at iteration 300; dashed, the sampled worst-case work of fracture $\Wmin$. Bins are \SI{0.25}{N\,mm} wide for the corbel and \SI{0.2}{N\,mm} for the perforated beam and the Sandia specimen; each benchmark has one work-of-fracture axis, and each panel its own count scale, so a single field can appear as a tall bar. The row labels ``standard'', ``augmented gradient'' and ``both changes'' mean the plain adjoint, the enhanced gradient alone and MAGE.}
\label{fig:ablation}
\end{figure}

On none of the benchmarks does either remedy alone raise the sampled worst-case
work of fracture as far as both together (\cref{fig:ablation} and Table~1 of the main text). Each variant was run once, so these comparisons describe single runs; one of the worst-case values of the single-remedy designs, that of the Sandia design with the enhanced gradient alone, is set by a single field of 98, which another set of 100 fields might not contain. On the corbel and on the
Sandia specimen neither raises it by more than \SI{4}{\percent}, and each
lowers it on one of the two. On
the perforated beam the enhanced gradient alone achieves three fifths of the
gain.

On the corbel, the enhanced gradient alone delays the first force drop, from
$u=\SI{0.55}{mm}$ at iteration 300 to \SI{0.63}{mm} at iteration 600, in the
solves of the optimization and in every strength field of its final design.
What the structure carries after this drop, however, between \num{0.2} and
\num{0.7} of the first peak, depends on the member that the strength field
selects. The worst-case work of fracture of this design therefore hardly exceeds that of the
plain-adjoint design. Its run changes the crack pattern at 211 of its 300 steps.
The change of the work of fracture while away (\cref{sec:results:corbel}) is
\num{+8.3}, against \num{+50.4} with both remedies, which is consistent with the purpose of the memory: without it, the
steps taken for one pattern do little for the others. The two runs with the enhanced gradient are thus the two that delay the first drop and the two that change the crack pattern most often, at 211 and 161 steps; changes of pattern accompany the delay and not the gain. The gradient memory
alone keeps the early first drop of the plain-adjoint run. Its run changes the
crack pattern at 28 steps, and its change of the work of fracture while away, \num{-7.8},
is negative like that of the plain-adjoint run, \num{-5.7}. After the second drop its design carries two
thirds of the first peak in 71 of 99 fields but a third in the other 28. Its
worst-case work of fracture therefore lies \SI{24}{\percent} below that of the
plain-adjoint design, although its median is higher. Only together do the two
remedies delay the first drop and keep the reloading in every field.

On the perforated beam the enhanced gradient alone achieves most of the gain:
its design raises the worst-case work of fracture \SI{19}{\percent} above
that of the plain-adjoint design, against \SI{31}{\percent} with both remedies.
Because the beam has no second load path, a single force drop decides its work of fracture
(\cref{sec:results:perforated}). The delay of this drop is what the
critical-displacement term rewards. In the nominal solve on the body-fitted
mesh the first drop moves from $u=\SI{1.560}{mm}$ in the plain-adjoint design to
\SI{1.740}{mm}. At this delay the chord still cracks at mid-span in every
strength field, and the design has no crack pattern of low work of fracture for the
fields to select. The further delay to \SI{1.935}{mm} is that of the MAGE
design, in which the fillet and the thinnest section of the chord compete. A
run reaches this delay only with the memory. The gradient memory alone ends where
the plain-adjoint run ends.

On the Sandia specimen, the run with the enhanced gradient alone climbs at
least as high as the run with both remedies and raises the median work of fracture over
the fields by more than a third. Its design, however, keeps a crack pattern of
low work of fracture. One of its 98 converged strength fields selects this pattern,
whereas the work of fracture exceeds \num{12} in the other 97, and the worst-case work of fracture of
the design lies below that of the plain-adjoint design. The gradient memory alone ends where the plain-adjoint run ends
and fills the void
ahead of C as the plain-adjoint run does. Added to the enhanced gradient, however,
the memory removes the low pattern from the body-fitted fields and leaves it in
3 instead of 8 of the fields on the fixed mesh. These 3 fields are the cost of
expiry (\cref{sec:results:sandia}).

The results on the corbel and the Sandia specimen repeat what the network
shows (\cref{sec:remedies:together}). The enhanced gradient alone delays the
force drops but leaves crack patterns of low work of fracture for the strength fields to
select.
Its run on the corbel changes the crack pattern at most of its steps, as
its run on the network oscillates across the end of \pat{1}
(Fig.~3\textit{B} of the main text). The gradient memory alone keeps the early force
drops of the plain-adjoint run, because the adjoint gradients that it combines
do not register their delay. On the network, likewise, the memory without the
enhanced gradient changes nothing (Fig.~3\textit{C} of the main text).

\section{Related work and extended discussion}
\label{sec:related}

\subsection{Related work}
Force drops that move with the design and competing crack patterns have both left traces in the literature on topology optimization
for fracture resistance. Objective histories frequently oscillate, which
authors have attributed to discontinuities in the objective \cite{russ2020novel},
to cracks appearing or shifting position \cite{desai2022topology,qu2026topology},
or to the continuation of the Heaviside projection \cite{jia2023controlling}.
Desai et~al.~\cite{desai2022topology} note that their shape derivative lacks justification
once the solution jumps in time and question the use of gradient methods;
Noii et~al.~\cite{noii2023levelset} stabilize convergence by averaging gradients across
iterations; and Qu et~al.~\cite{qu2026topology} identify abrupt fracture between load
steps as an open issue for the gradient. We trace the crack-related
oscillations directly to moving force drops crossing increments and to switches
between competing crack patterns (\cref{sec:network}). To account for uncertain
crack paths, Li et~al.~\cite{li2027topology} maximize the mean work of fracture, or an aggregate
emphasizing the weakest samples, over randomly placed damaged patches. Solving
every sample at each iteration, however, multiplies the computational cost, and
assembling the aggregate gradient from individual sample gradients still
neglects that a design change can switch a sample to another crack pattern
(\cref{rem:sampled-gradient}).

Gradient-free optimization avoids the gradient altogether. Ku\'s and Bessa~\cite{kus2025gradientfreea}
apply an evolution strategy in the latent space of a generative model to brittle phase-field fracture.
Such an optimizer is unaffected by the critical-displacement term that the adjoint gradient omits (\cref{eq:lp-term}),
but it still credits each trial design with the crack pattern that its one solve returns, so the competing crack patterns
mislead it as they mislead the plain adjoint. We did not compare the remedies with a gradient-free optimizer.

Our work is closest to Singh et~al.~\cite{singh2021material,singh2023robust} on
delamination-resistant composites. They identify both effects in the fracture response,
discontinuous responses from unstable crack growth and competing crack states
at one design, and show that viscous regularization smooths the response only
by stabilizing unstable cracks and overstating fracture resistance. They
optimize orthotropic inclusion orientations for the worst case over
predefined interface crack paths \cite{singh2021material}, and later use a
derivative-free surrogate to optimize inclusion shapes under small design
perturbations \cite{singh2023robust}. Both strategies suit delamination, where
cracks follow predefined paths and the design has few variables, but neither
path enumeration nor design-space surrogates carry over to density-based
topology optimization, where crack paths are not known a priori and designs
have thousands or millions of variables.

\subsection{Extended discussion}
\label{sec:limits}

\paragraph{Delayed force drops and competing crack patterns}
\label{sec:results:summary}
On all three benchmarks, in these single runs, the MAGE design has the higher sampled worst-case work of fracture on the body-fitted mesh, and it delays force drops. The adjoint
gradient does not register such a delay. The perforated beam and the corbel
delay their first drop, and the corbel and the Sandia specimen delay the later
ones, by reloading through a second load path and by arresting the crack in a
void. The plain-adjoint runs do not delay their force drops. Each continues from the
same design at iteration 300 as its MAGE counterpart, and none of them
ends above the computed work of fracture of that design: the runs on the corbel and the
Sandia specimen lose \SI{19}{\percent} and \SI{24}{\percent} of it, and the
run on the beam stays level. The MAGE runs all end above it.

In all three MAGE designs, several sites reach the strength surface together. The MAGE corbel design has five such sites, along the upper diagonal and
the arm, against one at the corner of the plain-adjoint design. The beam has two on
each half of its chord, and the Sandia specimen three on the far side of its
void. The plain-adjoint designs have
competing crack patterns as well, among which the strength fields select
(\cref{tab:corbel_validation,tab:sandia_validation}). The counts of sites for the plain-adjoint and MAGE designs were compared on the corbel only. We link the competition at the sites where the delayed cracks start to the delay; in our runs, these are the competing crack patterns for which the enhanced gradient needs the gradient memory
(\cref{sec:results:ablation}).

The competition of crack patterns at an optimized design has a counterpart in
the optimization of buckling loads. As the lowest buckling load of a structure
is maximized, the next eigenvalues can approach it and coalesce with it, and
the optimal clamped column, for instance, has a double buckling load. A
multiple eigenvalue lacks the usual differentiability, and a formulation that
assumes a single mode gives a design that is not optimal
\cite{seyranian1994multiple}. In our runs, similarly, the designs that delay the first crack have several sites at the strength surface together. Fracture differs in several respects (Limits of the evidence, below). For the optimization, the one that matters is that all buckling modes of a design follow from one eigenvalue problem, whereas a solve of the fracture problem returns a single crack pattern, and the others must be collected from the solves of the optimization.

\paragraph{Oscillations of the objective}
MAGE does not seek to remove the oscillations of the objective, nor the competition between crack patterns that underlies them in our runs. Whether they belong to the fracture model, to the sensitivity of a nearly tied design or to the mesh and the solver is not separated here (see Limits of the evidence below). Earlier topology optimizations for fracture resistance report
objective histories that oscillate
\cite{russ2020novel,desai2022topology,qu2026topology}, and in the MAGE runs on the corbel and the Sandia specimen the large changes of the work of fracture between consecutive iterations are changes of the crack pattern that the solve returns
(\cref{sec:results:corbel,sec:results:sandia}). We read this as linked to the delay. A possible mechanism is that, as the optimization raises the work of fracture of the patterns that it knows, it delays their force drops, and other sites then reach the strength surface. On the corbel, the two runs with the enhanced gradient, which delay the first drop, change the crack pattern at 211 and 161 of their 300 steps, and the two runs without it at 20 and 28. In these four runs, changes of pattern thus accompany the enhanced gradient and the delay of the first drop, and the runs cannot separate the two: on the network the enhanced gradient alone already oscillates across a change of pattern (Fig.~3\textit{B} of the main text). Frequent changes did not go with a large gain: the run with 211 changes ends with a sampled worst-case work of fracture \SI{4}{\percent} above that of the plain-adjoint design.

The gradient memory learns of a new pattern only when a solve of the
optimization returns it. Gradient sampling proper draws its samples at random
designs near the current one (\cref{sec:remedies:memory}). Such solves would
return crack patterns that the design updates have not yet met and add their
gradients to the memory, at the cost of one forward and one adjoint solve per
sample.

\paragraph{Evaluation by the worst-case work of fracture}
The work of fracture of one solve says little about the weakest crack pattern of a design.
On the body-fitted mesh, the nominal solve of the MAGE corbel design gives
a work of fracture of \num{15.55} and its sampled worst-case work of fracture is \num{11.42}
(\cref{tab:corbel_validation}). The median over the strength fields does not
replace the worst case either, since the two rank the designs differently. On
the Sandia specimen, the design optimized with the enhanced gradient alone
has a median work of fracture of \num{12.48}, against \num{9.05} for the plain-adjoint design,
and a work of fracture above \num{12} in 97 of its 98 converged fields. The remaining
field selects a crack pattern with a work of fracture of \num{6.89}, below the worst-case
work of fracture of the plain-adjoint design, \num{8.74} (Table~1 of the main text). On the corbel,
the design optimized with the gradient memory alone raises the median from
\num{7.75} to \num{10.31} and lowers the worst-case work of fracture from \num{6.63} to
\num{5.06}. By the median, both designs improve on the plain-adjoint design by
about a third. By the worst-case work of fracture, both are inferior to it. The MAGE
designs, in turn, do not pay for their worst-case work of fracture with their median work of fracture:
on every benchmark, the design with the highest sampled worst-case work of fracture among
the four variants also has the highest median.

\paragraph{Error of the adjoint gradient and its correction}
The error of the adjoint gradient is a bias, not a scatter. This
gradient registers the force carried between the force drops but not the
displacements at which the drops occur. It therefore favours changes of the
design that raise the force, even where they move a drop to a smaller
displacement. The plain-adjoint run on the Sandia specimen fills the void that had
delayed its last force drop, because solid material ahead of the crack raises
the force between the drops, and on the perforated beam the first drop moves
to a smaller displacement while the crack pattern stays the same
(\cref{sec:results:sandia,sec:results:perforated}). On the corbel, too, the first drop of the plain-adjoint run moves to a smaller
displacement (\cref{sec:results:corbel}). Since the error is systematic, we expect that more
iterations would not remove it; the runs do not test this. The decline of the plain-adjoint runs between iterations 300 and 600 also spans two doublings of $\beta$, which bring the drops forward by themselves (\cref{sec:results:perforated}); the motion of the drop over iterations 337 to 391 on the Sandia specimen, at one value of $\beta$ and without a change of crack pattern, is the observation free of this effect. The
enhanced gradient adds an estimate of the missing term. On the network, the
estimate has the sign of the trend of the work of fracture at 61 of 65 designs but only
about half of its magnitude
(\cref{sec:remedies:term}).

\paragraph{Scope of the gradient memory}
We evaluate the designs by their worst-case work of fracture, but the optimizer does
not maximize it. A solve returns one crack pattern, and
the work of fracture of the other recorded patterns at the current design is unknown
(\cref{sec:remedies:memory}). The memory therefore raises the known patterns
together and does not equalize their work of fracture. It also serves only the patterns that a forward solve of the optimization has returned, and only while
their records are held. A pattern that no solve returns never receives a work-of-fracture constraint,
however low its work of fracture, and only the evaluation of the final design can find it.
The expiry of a record (\cref{eq:expiry}) is geometric and does not consider
the work of fracture of the pattern that it releases. On the Sandia specimen it released
the records of two patterns that the run had met, and one of them decides the
worst case on the fixed mesh (\cref{sec:results:sandia}). A record held for
longer protects the design against its pattern for longer, but its gradient
was taken at a design that is no longer close to the current one. Near the end of a pattern, the work-of-fracture constraints of this pattern and of the pattern
beyond it can admit no common step and hold the design, as at the end of \pat{1} on
the network (\cref{sec:remedies:together}). The memory cannot tell whether the
ending pattern has the higher work of fracture, in which case holding the design is
the intended outcome, or the lower, in which case it forgoes a gain.

\paragraph{Fixed and body-fitted meshes}
The mesh on which the designs are evaluated can decide their comparison. On
the fixed mesh, the sampled worst-case work of fracture of the MAGE Sandia design,
\num{7.53}, lies below that of the plain-adjoint design, \num{8.30}, whereas on the
body-fitted mesh it lies above it, \num{13.55} against \num{8.74}. The
reversal comes from the pattern through hole~D, whose record had expired.
Three fields select it on the fixed mesh and none on the body-fitted mesh,
where every field arrests the crack as the nominal solve does
(\cref{sec:results:sandia}). The solid--void transition of the fixed mesh
perturbs the material along every boundary of the design. We therefore rank the designs on the body-fitted mesh, which has no elements of intermediate density (\cref{sec:remedies:worst}), and note that neither mesh was refined, so neither value is shown to be converged. The optimizer, however, sees the work of fracture on the
fixed mesh, and the memory records the crack patterns of that mesh.

\paragraph{Limits of the evidence}
The main text states the limits of the evidence; we collect them here with those it leaves out. Each variant was run once per benchmark, from one starting design, and every reported design is the final iterate of a run whose consecutive iterates can crack differently; the spread between repeated runs and between late iterates is unknown. The baseline is the final design of the plain-adjoint run. The design of iteration 300, from which all variants continue, was not evaluated under the strength fields, although the computed work of fracture of the plain-adjoint runs ends below that of iteration 300 on the corbel and the Sandia specimen. The volume constraint acts on the dilated design (\cref{sec:model:to}), and the solid areas of the final designs were not compared. The parameters of the remedies were set once and not varied: the distance $4\lscale$ that identifies a pattern, the thresholds of expiry, the weight of a drop (\cref{eq:drop-weight}) and the iteration at which the remedies start. The strength fields have one amplitude, one correlation length and one seed. Neither mesh was refined. We compared the remedies with the plain adjoint only. The robust formulation \cite{wang2011projection}, which optimizes the worst of an eroded, an intermediate and a dilated design at three solves per iteration, the averaging of gradients over iterations \cite{noii2023levelset} and objectives over sampled defects \cite{li2027topology} were not run as baselines. The model has one brittle material in two dimensions at one regularization length, with members about as wide as a crack band, so that the results are those of a model with finite $\lscale$ and not of the sharp-crack limit; the loading is quasi-static, and whether the crack of the MAGE Sandia design would arrest under dynamic growth \cite{liu2024effects} was not simulated. Nothing was run in three dimensions. There the remedies would add no solve; we expect, but did not test, that the identification of a pattern by crack distance carries over and that the evaluation, with a body-fitted mesh and 100 solves per design, would be the costly part. The numbers of sites at the strength surface in the plain-adjoint and MAGE designs, and the numbers of changes of crack pattern in the runs, were compared on the corbel only; for the beam and the Sandia specimen the comparison between the plain-adjoint and MAGE designs rests on how the strength fields divide among the crack patterns (\cref{tab:perforated_validation,tab:sandia_validation}). How often a rated drop kept a nonzero weight in the two-dimensional runs was not recorded, so the share of the design steps that used the full critical-displacement term is unknown.

The competition of crack patterns can have three origins that this work does not separate: the regularized model may admit several solutions at one design \cite{larsen2024variational,gerasimov2020stochastic}, a unique solution near a tie is sensitive to imperfections, and the mesh, the round-off and the solver select among nearly tied patterns. The evidence, perturbations of the strength by \SI{3}{\percent}, of the mesh and of the design, concerns the second and the third. The analogy with buckling optimization, in which the coincident optimum is sensitive to imperfections \cite{thompson1974dangers}, is likewise partial: buckling modes are eigenvectors of one linearized, reversible problem, whereas a crack pattern is a sequence of irreversible events that depends on the loading path and on how each unstable event is resolved. At the maximizer of the worst-case work of fracture on the network, the active pattern switches and no single-pattern gradient vanishes, as at a multiple eigenvalue \cite{seyranian1994multiple,rodrigues1995necessary}.

\paragraph{Outlook}
Two directions follow from these limits. The first is to optimize on the
representation on which the designs are evaluated. Forward
solves on body-fitted meshes within the optimization would make the patterns
recorded and the patterns evaluated those of one representation, at the cost
of a mesh that follows the boundary at every iteration. Adaptive mesh
refinement offers an intermediate route: Zhang et~al.~\cite{zhang2024adaptive} refine the
mesh of the analysis and that of the design together, so that both the crack
and the boundary of the design are resolved. The second direction concerns the
starting design. Jia et~al.~\cite{jia2025stressconstrained} propose to start a
fracture-based optimization from the design of a stress-constrained one. Since
such a design is optimized against stress concentrations, we expect several of
its sites to reach the strength surface together and its crack patterns to
compete from the first iteration. The enhanced gradient and the memory could
then act throughout the fracture-based optimization rather than over its
second half.

\section{Implementation and wall time}
\label{app:cost}
\label{sec:cost}
All computations use ADiTO,
our code for topology optimization with phase-field fracture models. ADiTO is built on JAX
\cite{bradbury2018jax} and Equinox \cite{kidger2021equinox} and runs in double
precision. We take the tangents and the vector--Jacobian products of the
residuals by automatic differentiation. The sparse systems are factorized on
the GPU by the direct solver cuDSS \cite{viljoen2026scaling}, by $LDL^\top$ for
the displacement and by $LU$ for the phase field. Every job runs on one NVIDIA
H100 NVL GPU with one CPU core and \SI{32}{GB} of host memory. The fixed meshes of the
corbel, the perforated beam and the Sandia specimen have \num{40501},
\num{60701} and \num{113264} nodes, that is \num{121503}, \num{182103} and
\num{339792} nodal unknowns of displacement and phase field. Every forward
solve takes $N=200$ increments. A forward solve of a final design on the fixed
mesh needs a median of \num{1165} to \num{1555} staggered iterations over the
strength fields, depending on the design. The median increment needs one to
five iterations, and the hardest increment of a solve a median of 53 to 155.
On the Sandia specimen, one staggered iteration, a Newton solve for the
displacement followed by an active-set Newton solve for the phase field, takes
a median of \SI{0.047}{s}.

On the corbel, Jia et~al.~\cite{jia2025stressconstrained} report the cost of their
phase-field formulation on the same fixed mesh of \num{40000} elements of size
\SI{0.05}{mm}. For two strength settings, an iteration takes \SI{216.0}{s} and
\SI{74.2}{s} on 12 and 16 cores of a 64-core CPU, and 600 iterations take
\SI{36.0}{h} and \SI{12.4}{h}. In our computations, an iteration of the plain adjoint on
the corbel, with 200 increments per forward solve and corotational kinematics,
takes a median of \SI{55.8}{s} over iterations 1 to 300 and \SI{47.7}{s} over
iterations 301 to 600. The 600 iterations take \SI{8.64}{h}. Since
Jia et~al.~\cite{jia2025stressconstrained} do not state the number of increments of
their forward solve, the comparison holds per iteration and per run, not per
increment.

\Cref{tab:cost} lists the wall times of all runs. The time of an iteration
varies within a run with the number of staggered iterations that its forward
solve needs, and we therefore report the median. An iteration of the plain adjoint on the Sandia specimen consists of one forward solve,
the backward sweep of the adjoint over the 200 increments and the update of
MMA. It takes a median of \SI{63.8}{s} over iterations 301 to 600, and the 600
iterations of the run take \SI{13.3}{h}. The first iteration, which includes
the compilation, takes \SI{290.5}{s}. The slowest iterations are those with
increments at the cap of 500 staggered iterations (\cref{app:solver:forward}).
In the MAGE run of the perforated beam, iterations 509 and 510, with three
and four such increments, took \SI{1907}{s} and \SI{2459}{s} against a median
of \SI{46.5}{s}, together a quarter of the \SI{4.88}{h} of the job.

On the perforated beam, an iteration of the MAGE run takes longer than one
of the plain-adjoint run, although neither remedy adds a forward or an adjoint
solve. The enhanced gradient adds, for each rated drop, Arnoldi iterations and a few linear solves (\cref{app:term:estimate}); we did not separate their share of the iteration time. The MAGE design is also harder to solve. Its stress is more
uniform, and several sites reach the strength surface together
(\cref{sec:results:summary}). The hardest increment of a forward solve needs a
median of 116 staggered iterations in the MAGE run, against 56 in the
plain-adjoint run.

Each benchmark starts from one plain-adjoint run of 300 iterations. From its
iterate 300, the plain-adjoint run continues, and each variant restarts with the
design and the state of MMA as a job of its own. The continuations thus run
at the same time on separate GPUs. The evaluation of a final design is a
further job. It computes 101 forward solves on the fixed mesh, the nominal
one and one per strength field, and 101 on the body-fitted mesh, which is
generated once per design.

\begin{table}[tbp]
\centering\small
\caption{Wall times of the optimization runs. Iteration: median over the
iterations, without the first, which includes the compilation. Run: wall time
of these iterations.}
\label{tab:cost}
\begin{tabular}{@{}llcc@{}}
\toprule
benchmark & iterations & iteration [\si{s}] & run [\si{h}] \\
\midrule
corbel          & plain adjoint, 1--300   & 55.8  & 4.67 \\
                & plain adjoint, 301--600 & 47.7  & 3.97 \\
                & MAGE, 301--600 & 47.0  & 4.02 \\
\addlinespace
perforated beam & plain adjoint, 1--300   & 41.8  & 3.53 \\
                & plain adjoint, 301--600 & 27.1  & 2.47 \\
                & MAGE, 301--600 & 46.5  & 4.88 \\
\addlinespace
Sandia specimen & plain adjoint, 1--300   & 87.7  & 7.48 \\
                & plain adjoint, 301--600 & 63.8  & 5.84 \\
                & MAGE, 301--600 & 75.1  & 6.60 \\
\bottomrule
\end{tabular}

\end{table}

\FloatBarrier
\bibliography{references}